\documentclass[fleqn,usenatbib]{mnras}

\usepackage{newtxtext,newtxmath}
\usepackage[T1]{fontenc}
\usepackage{graphicx}
\usepackage{amsmath}
\usepackage{orcidlink}
\usepackage{booktabs}
\usepackage{xcolor}

\DeclareRobustCommand{\VAN}[3]{#2}
\let\VANthebibliography\thebibliography
\def\thebibliography{\DeclareRobustCommand{\VAN}[3]{##3}\VANthebibliography}

\graphicspath{{./}}

\defcitealias{burba_2023}{B23}

\title[A Karhunen-Lo\`eve Latent Space in BayesEoR]{A Latent Space for Amortised Bayesian Uncertainty Quantification and Evidence Evaluation in Interferometric Visibilities}

\author[J. L. Tutt et al.]{
Jacob L. Tutt\textsuperscript{\orcidlink{0009-0002-5358-4292}},$^{1,2}$\thanks{E-mail: jlt67@cam.ac.uk}
Peter H. Sims\textsuperscript{\orcidlink{0000-0002-2871-0413}},$^{1,2}$
Jacob Burba\textsuperscript{\orcidlink{0000-0002-8465-9341}}
and Eloy de Lera Acedo\textsuperscript{\orcidlink{0000-0001-8530-6989}},$^{1,2}$
\\
$^{1}$Astrophysics Group, Cavendish Laboratory, J.\ J.\ Thomson Avenue, Cambridge, CB3 0HE, UK\\
$^{2}$Kavli Institute for Cosmology, Madingley Road, Cambridge, CB3 0HA, UK
}

\date{Accepted XXX. Received YYY; in original form ZZZ}
\pubyear{\the\year{}}

\begin{document}
\label{firstpage}
\pagerange{\pageref{firstpage}--\pageref{lastpage}}
\maketitle

\begin{abstract}
Recovering the 21-cm power spectrum from interferometric visibilities requires a faint cosmological signal to be distinguished from foreground emission many orders of magnitude brighter, after the chromatic instrumental response has mapped both into degenerate structures, particularly on the largest spectral scales. Physically motivated Bayesian forward models provide a principled framework for joint inference and rigorous uncertainty quantification, but can require $10^4$--$10^6$ parameters, rendering posterior exploration and Bayesian-evidence evaluation computationally prohibitive. We first extend \textsc{BayesEoR} beyond its existing tangent-plane foreground treatment by parameterising wide-field emission directly in the spherical image domain. We then derive a Karhunen--Lo\`eve basis that preserves the noise-relevant prior-predictive foreground uncertainty by construction, reducing the dense system required for each marginal-likelihood evaluation. The retained rank therefore directly quantifies the noise-relevant dimensionality of foreground uncertainty in visibility space. Extending the model across the final $10^\circ$ in zenith angle to the horizon increases this dimensionality by a factor of 4.63, demonstrating the disproportionate contribution of near-horizon emission and the need to propagate its uncertainty in cosmological inference. For the full-field analysis, under the instrumental configuration considered here, the method reduces the joint coefficient space from $306,163$ to just $9,551$, enabling accurate power-spectrum recovery and Bayesian-evidence evaluation in just $0.32$ GPU-hours, giving an estimated computational saving of $\sim830$ relative to the unreduced GPU-resident implementation. Throughout, we highlight the importance of Bayesian validation, allowing robust cosmological recovery to be distinguished from apparently plausible but spurious detections caused by model misspecification.
\end{abstract}


\section{Introduction}
\label{sec:introduction}

Between the emission of the Cosmic Microwave Background (CMB, $z\sim1100$; \citealt{Planck2020}) and the earliest observed galaxies ($z\sim14.4$; \citealt{Naidu2026}), $\sim$280\,Myr of cosmic history remain largely unconstrained by direct observations. The evolution of the Universe across this interval encompassed some of its most dramatic transformations and is conventionally described in terms of three overlapping epochs: the Cosmic Dark Ages (DA, $z\sim1100$--$30$), during which the first structures formed through the gravitational collapse of primordial density perturbations \citep{perturbation}; the Cosmic Dawn (CD, $z\sim30$--$10$), when the first stars, galaxies and black holes emerged and began to heat the surrounding gas \citep{BarkanaLoeb2001}; and finally the Epoch of Reionisation (EoR, $z\sim10$--$6$), during which radiation from these early sources progressively ionised the neutral intergalactic medium (IGM; \citealt{McQuinn2016}). Although the James Webb Space Telescope (JWST) has begun to reveal the brightest individual galaxies emerging towards the end of this interval, inferring their population-level properties and the physics governing their evolution from this sparse sample remains statistically challenging \citep[for a review, see][]{Stark2025}.

For nearly half a century, the redshifted 21-cm hyperfine transition of neutral hydrogen has promised precisely such a probe \citep{Hogan1979,Scott1990,Madau1997}. Through its sensitivity to the density, ionisation state and thermal history of the IGM, the 21-cm signal probes a uniquely broad range of physics, from its matter content and expansion history during the Dark Ages \citep{Bevins_2026} to the Ly$\alpha$ coupling, X-ray heating and reionisation driven by the first luminous sources \citep[for reviews, see][]{Furlanetto_2006,Pritchard_2012,Barkana_2016}.

Radio interferometry aims to provide access to the three-dimensional fluctuations in the 21-cm brightness-temperature field, initially through statistical summaries and eventually through tomographic imaging with the Square Kilometre Array (SKA; \citealt{Koopmans2015}). Towards this goal, current-generation experiments such as HERA \citep{HERA}, LOFAR \citep{LOFAR}, the MWA \citep{MWA} and NenuFAR \citep{nenufar} continue to advance towards a statistical detection, with recent observations placing increasingly stringent upper limits on the 21-cm power spectrum across a broad range of redshifts and spatial scales \citep{HERA2026,Mertens2025,Trott2025,Munshi2025NenuFAR}. Even in the absence of a detection, these limits already constrain the thermal and ionisation state of the IGM and the radiative properties of the galaxies that heated and ionised it \citep{HERA2023,Greig2021}. Combining them with complementary probes, including global 21-cm experiments \citep[see][]{Bowman_2018,Singh_2022,Acedo_2022,Bull_2025,Bye2026} and observations across the electromagnetic spectrum, further sharpens our picture of the characteristic host halo masses, star-formation efficiencies and emission properties of the first galaxies \citep{Bevins2024,Pochinda2024,Dhandha2025,Sims2025EoR}.

Direct detection nevertheless remains a formidable challenge, primarily due to the presence of astrophysical foregrounds that are approximately $10^4$--$10^5$ times brighter than the expected cosmological signal \citep{Shaver_1999}. In an idealised case, component separation could simply be achieved through a Fourier decomposition along the line-of-sight (frequency) axis, in which spectrally smooth foreground emission would be concentrated within a small number of low-$k_\parallel$ modes, whereas the more rapidly decorrelating 21-cm signal would be distributed over a broader range of spectral modes \citep[for a review, see][]{LiuShaw2020}. In practice, however, chromaticity in both the baseline response and the primary beam redistributes angular structure in the foreground sky into spectral structure within the measured visibilities \citep{Morales2012,Shaw2014,Liu_2014a}, resulting in a characteristic wedge-shaped region of foreground contamination in cylindrical Fourier space, $(k_\perp,k_\parallel)$ \citep{Datta2010,Parsons2012,Liu_2014b}. This idealised separation is further eroded by wide-field sensitivity to diffuse emission near the horizon \citep{Thyagarajan2015}, signal-chain reflections \citep{Kern2019,O_Hara_2024} and mutual coupling between array elements \citep{Rath2025,O_Hara_2025}.

Traditionally, methods developed to mitigate this contamination can be broadly divided into two approaches \citep{Chapman2016}. The first, foreground avoidance, restricts the analysis to combinations of the data expected to contain a comparatively small foreground contribution. This can be achieved through hard cuts or filters informed by the expected sky and instrumental response \citep{Parsons2012,Thyagarajan2015,Rath2025}, or through statistically optimised decompositions that retain modes with high expected signal-to-foreground ratios \citep{Shaw2014}. Because the contaminated subspace is imperfectly known, these methods often adopt conservative selection thresholds, discarding cosmological information and reducing sensitivity \citep{Pober2014,Chapman2016}.

The second, foreground removal, seeks to recover cosmological information from contaminated modes by explicitly modelling the foreground contribution. Approaches range from smooth parametric functions fitted along individual lines of sight \citep{Liu2009Foreground} to Gaussian Process Regression (GPR). Rather than explicitly modelling their physical origin, GPR, a non-parametric Bayesian framework, separates the components using phenomenological covariance kernels chosen to represent their expected spectral coherence \citep{Mertens2018}. The recovery therefore depends on those adopted kernels, whose misspecification can cause signal loss or bias the recovered power spectrum \citep{KernLiu2021,Liu2026GPR}.

Given the challenges of cosmological signal extraction, physically motivated Bayesian forward modelling is emerging as one of the most statistically rigorous approaches across the field \citep{Anstey_2021,TuttBeam2026}. By propagating parameterised sky and instrument models through the signal chain to the measured data, these approaches capture component uncertainties and degeneracies within a joint posterior. For interferometers, such models now encompass inference of the 21-cm signal and foregrounds \citep{Sims_2016,sims_2019a,sims_2019b,burba_2023}, calibration \citep{Sims2022BayesCal,sims_2022b}, primary-beam \citep{Glasscock2024,wilensky_2024,Wilensky_2025,kern_2025}, and signal-chain systematics \citep{Murphy2024,Dutta2026}.

Combining these components into unified end-to-end frameworks faces two scaling problems: large data volumes and high-dimensional models make likelihood evaluation expensive, while the dimensionality and degeneracy of the resulting posterior impede its exploration. Efforts across the field therefore tackle these challenges from two complementary directions: reducing model dimensionality and accelerating likelihood evaluation and posterior sampling.

On the modelling side, \citet{kern_2025} developed a mathematical framework in which adapted angular and spectral bases, together with delay filtering, provide a compact representation of the sky-to-visibility mapping, with the corresponding trade-off that cosmological information in the filtered low-$k_\parallel$ modes is not retained. Alternatively, \citet{Kennedy2023} derived compact bases from simulated visibility-frequency covariances, although the resulting coefficients lack direct physical interpretation and the basis, conditioned on a single sky realisation and beam model, is not guaranteed to span the full range of plausible foreground responses \citep{Burba2024}.

On the computational side, radio-interferometric inference is particularly well matched to high-throughput hardware accelerators such as graphics processing units (GPUs), with forward models dominated by repeated linear-algebra operations that can be evaluated concurrently across baselines, frequencies and observing times. \citet{sims_2019a} and \citet{kern_2025} have already demonstrated these computational gains in interferometric 21-cm inference, and \citet{Tutt_2026} in global 21-cm inference. These hardware gains are complemented by modern programming frameworks \citep{jax2018github,Paszke2019}, which enable automatic differentiation through the forward model, allowing its direct integration with gradient-informed samplers such as Hamiltonian Monte Carlo \citep{Duane_1987,Neal2011,kern_2025}. Alternatively, Gibbs sampling enables efficient exploration of high-dimensional posteriors by successively sampling from simpler conditional distributions \citep{Kennedy2023,Burba2024,Dutta2026}.

Beyond exploring the joint posterior, such frameworks can, in principle, provide access to the Bayesian evidence, an often underutilised measure of the overall support afforded to a model by the observed data. Evidence ratios between competing models allow the statistical preference for a signal detection to be quantified and structure attributed to the signal to be tested against alternative foreground or instrumental models \citep{Sims_2019}, while Bayesian validation frameworks rigorously assess susceptibility to biased recovery or spurious detections \citep{Sims_2025}.

Access to the Bayesian evidence nevertheless comes at a substantial additional computational cost. For Nested Sampling \citep{Skilling_2006}, a commonly employed evidence-evaluation algorithm, this cost scales as $\mathcal{O}(N_{\rm Dim}^3)$ with sampled dimensionality \citep{polychord}, making its implementation impractical beyond $\sim10^2$--$10^3$ parameters \citep{lovick_2026}. One route around this limitation is analytical marginalisation, through which linear model components can be integrated out exactly, reducing the space explored numerically while propagating their uncertainty into the marginal likelihood for the remaining parameters \citep{Sims_2016,sims_2019a,Luger2017,Greengard2022}. Although highly effective, applying analytical marginalisation to such large-scale Bayesian linear inverse problems shifts the computational bottleneck from posterior exploration to likelihood evaluation, which requires a dense linear solve scaling as $\mathcal{O}(N_{\rm Marg}^3)$, with $N_{\rm Marg}$ set by either the marginalised parameter dimension or the data dimension.

In this work, motivated by the wide-field foreground-modelling requirements identified by \citet[][hereafter B23]{burba_2023}, we present an extension of \textsc{BayesEoR} \citep{Sims2024} that renders cosmological posterior sampling and evidence evaluation with physically motivated, wide-field forward models computationally tractable. Propagating the foreground prior through the physical sky-to-visibility mapping defines its prior-predictive visibility covariance, whose noise-informed Karhunen--Lo\`eve decomposition yields a statistically optimal, observation-specific latent representation. The truncation retains orthogonal modes anchored to their physical sky and instrumental origins while discarding those whose visibility-space contributions fall below the thermal-noise level. Distributed GPU acceleration with \textsc{JAXMG} \citep{Wiersema_2026} enables this basis to be constructed once before inference, with its cost amortised over all subsequent likelihood evaluations, after which analytical marginalisation propagates the same noise-relevant foreground uncertainty as the original physical representation, but at substantially reduced computational cost. Together, in reducing dimensionality of full-sky inference by orders of magnitude, these developments render joint posterior and Bayesian-evidence evaluation practical.

We demonstrate the framework using simulated HERA-like measurements, performing joint foreground and 21-cm analyses to verify that the reduced representation preserves the information required for accurate power-spectrum recovery. The resulting posterior and Bayesian-evidence calculations provide an end-to-end validation of the theoretical construction and enable direct tests of foreground-model completeness.

Section 2 describes the simulated HERA-like observations, introducing the instrumental configuration, sky components and their mapping into interferometric visibilities. Section 3 develops the joint foreground and cosmological forward model, introducing the mathematical formalism underpinning the KL latent representation and its incorporation into analytical marginalisation. Section 4 examines how foreground and cosmological model extent affect power-spectrum recovery, demonstrates the role of Bayesian validation in identifying misspecification, and quantifies the computational gains. We then discuss extensions to instrumental uncertainty, learned compression and real observations, before concluding in Section 5.

\section{Interferometric Observations}
\label{sec:simulated_observations}

\begin{figure}
    \centering
    \includegraphics[width=\columnwidth]{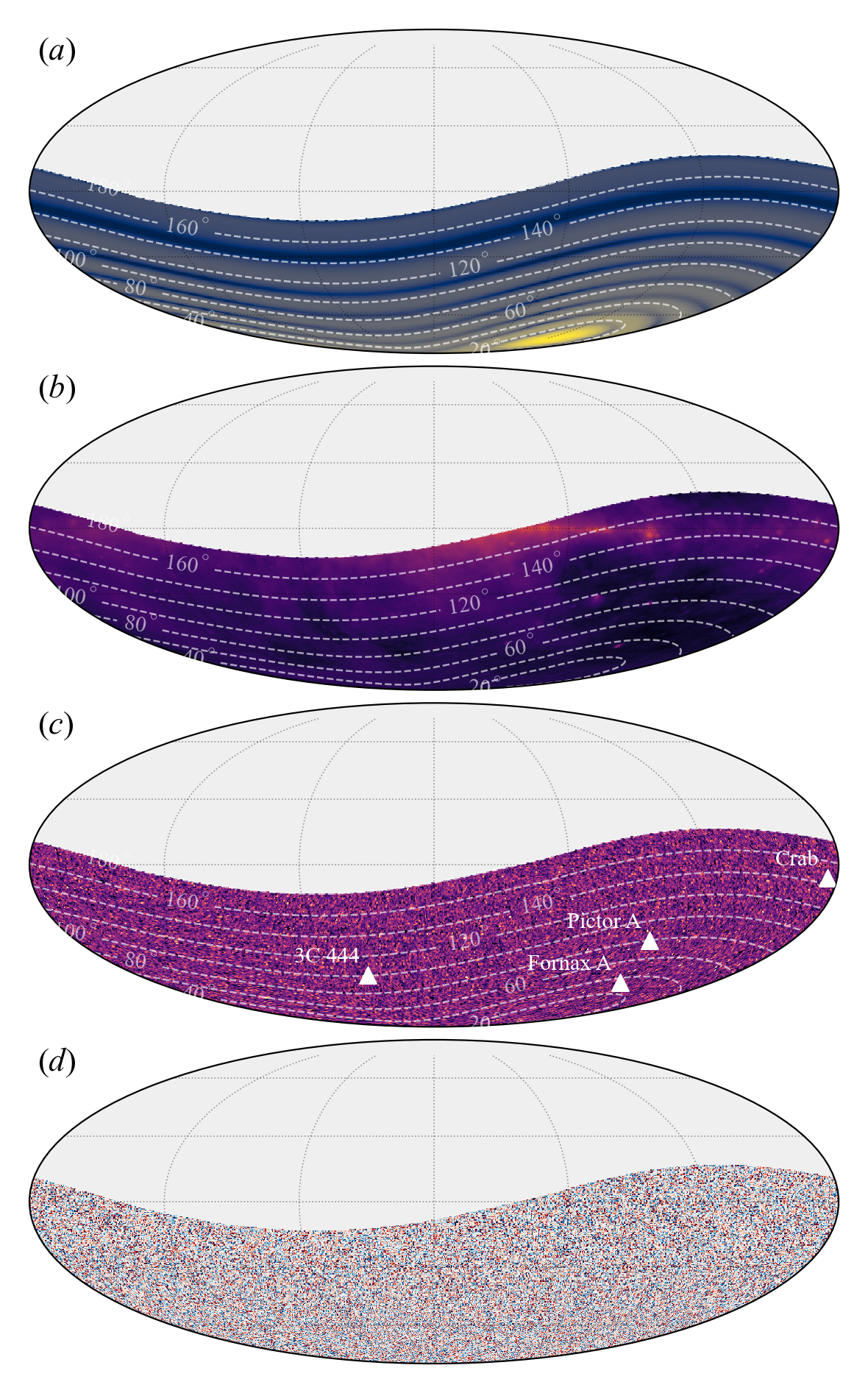}
    \caption{Overview of the components of the full-fidelity simulated drift-scan visibilities, shown in Galactic coordinates $(l,b)$ at the central frequency of 159.082 MHz: (a) the time-integrated response of the 14.2-m HERA-like Airy beam, (b) diffuse foreground emission modelled using GSM2008, (c) the statistically generated extragalactic source population and catalogued A-team sources (labelled white triangles), and (d) the injected cosmological 21-cm realisation. White dashed contours in panels (a)--(c) mark the discrete foreground extents, $\theta_{\rm FG}=20^\circ,40^\circ,\ldots,180^\circ$, adopted for the suite of simulations and forward models to assess the effect of sky extent on model dimensionality and susceptibility to misspecification.}
    \label{fig:sky_model_overview}
\end{figure}

We first outline the simulated HERA-like observations used to validate the framework, summarised in Figure~\ref{fig:sky_model_overview}. Sections~\ref{sec:instrument_model} and \ref{sec:sky_model} describe the instrumental configuration and adopted sky realisation, before Section~\ref{sec:measurement_equation} introduces the full-fidelity mapping of the sky through the instrument into simulated visibilities. We adopt an observational configuration closely matched to \citetalias{burba_2023}, enabling a controlled comparison with that study.

\subsection{Instrument Model}
\label{sec:instrument_model}

The adopted instrumental response comprises two components: the array and observing configuration (Section~\ref{sec:antenna_layout}), which sets the baseline, time and frequency sampling, and the primary beam (Section~\ref{sec:beam_model}), which determines the directional, frequency-dependent weighting of the sky.

\subsubsection{Array and Observational Setup}
\label{sec:antenna_layout}

We adopt a HERA-like array in the Karoo Desert, South Africa \citep{HERA}, comprising 37 antennas arranged on a perfectly redundant hexagonal grid with a centre-to-centre spacing of 14.6 m. We hereafter work in the topocentric frame of the instrument, in which antennas at positions $\boldsymbol{r}_i$ and $\boldsymbol{r}_j$ define the physical baseline $\boldsymbol{b}_{ij}$ and its corresponding interferometric $(u,v,w)$ coordinate, $\boldsymbol{u}_{ij}(\nu)$, as
\begin{equation}
    \boldsymbol{b}_{ij}=\boldsymbol{r}_i-\boldsymbol{r}_j,
    \qquad
    \boldsymbol{u}_{ij}(\nu)
    =\frac{\nu}{c}\boldsymbol{b}_{ij}
    =\left(u_{ij},v_{ij},w_{ij}\right),
\end{equation}
Longer baselines therefore probe progressively finer angular structure and those sharing the same separation and orientation sample the same angular Fourier mode on the sky and are hence termed redundant. Under the idealised instrumental assumptions adopted here, they therefore differ only through independent thermal-noise realisations and can consequently be coherently averaged. We retain the same 30 unique cross-correlation groups satisfying $|\boldsymbol{b}_{ij}|\leq40$ m adopted by \citetalias{burba_2023} to limit computational cost, although overcoming the dimensionality bottleneck that necessitated this restriction is a central motivation of the framework developed here.

We consider an unphased zenith drift scan observation comprising 47 integrations of 21.5 s, corresponding to a total duration of $\sim$ 16.9 min. The observation contains 39 frequency channels spanning 157.2--160.9 MHz, each with a width of 97.7 kHz. Together with the 30 unique baseline groups, this produces 54,990 complex visibilities.

We additionally inject thermal noise at the level expected after 1,000 h of integration on the same field, modelled as a homogeneous, zero-mean Gaussian noise with covariance
\begin{equation}
    \mathbf{N} \equiv \left\langle \boldsymbol{n}\boldsymbol{n}^{\dagger} \right\rangle
    = \sigma_N^2\mathbf{I},
\end{equation}
where $\sigma_N$ is the per-visibility noise standard deviation, given by the radiometer equation
\begin{equation}
    \sigma_N
    = \frac{\lambda_{\rm c}^{2}T_{\rm sys}}{A_{\rm eff}\,g_{\rm red}\sqrt{\Delta\nu\,t_{\rm eff}}}
    = 6.464\times10^{-3}\ \mathrm{mK\,sr},
\end{equation}
where $\lambda_{\rm c}$ is the central observing wavelength and $t_{\rm eff}\approx21.3$\,h is the integration time accumulated by each of the 47 time samples over the total 1,000 h. Following \citet{sims_2019b}, we adopt $T_{\rm sys}=425$\,K, $A_{\rm eff}=150\,\mathrm{m}^{2}$ and a HERA-331 redundancy gain of $g_{\rm red}=18$.

\subsubsection{Primary Beam Model}
\label{sec:beam_model}

We assign each antenna an identical scalar Stokes~$I$ primary-beam power response, $P(\hat{\boldsymbol{s}},\nu)$, modelled using a frequency-dependent Airy pattern corresponding to a circular aperture of diameter $D=14.2$ m. This provides a first-order approximation to the response of HERA's circular dishes \citep{Neben_2016} with the chromatic sidelobe structure required to fairly study the coupling of wide-field foreground emission into the measured visibilities.

Together, the longest retained baseline and the Fourier support of the primary beam determine the finest angular structure to which the measured visibilities are sensitive. For the adopted configuration, the nominal Nyquist requirement of an angular resolution finer than $\sim1.1^\circ$ is satisfied by a \textsc{HEALPix} grid with $N_{\rm side}=64$. However, adequate angular sampling does not necessarily ensure sufficient accuracy in the discretised visibility integral, as demonstrated by \citet{Kittiwisit2025}. We find that $N_{\rm side}=128$, corresponding to a characteristic pixel scale of $\sim0.46^\circ$, is required for reliable power-spectrum recovery in the configuration considered here and therefore adopt this resolution for the forward model.

In this work, we assume a perfectly calibrated instrument. Ionospheric effects, radio-frequency interference and additional signal-chain systematics are neglected, with their incorporation left to future extensions of the framework.

\subsection{Sky Model}
\label{sec:sky_model}

The simulated high-fidelity sky is represented by the total-intensity brightness $I(\hat{\boldsymbol{s}},\nu,t)$, combining an astrophysical foreground model, $I_{\rm FG}(\hat{\boldsymbol{s}},\nu,t)$, comprising diffuse emission, an extensive population of point sources and a catalogue of bright A-team sources (Section~\ref{sec:foreground_sky_model}) with a cosmological 21-cm brightness field, $I_{21}(\hat{\boldsymbol{s}},\nu,t)$ (Section~\ref{sec:eor_sky_model}). At each time, a sky direction is represented in the topocentric frame by the unit vector $\hat{\boldsymbol{s}}(t)=(l(t),m(t),n(t))$, where $n=(1-l^2-m^2)^{1/2}$ over the visible hemisphere. Consistent with the beam model, we simulate an unpolarised (Stokes $I$) sky, although polarised emission could also be simulated and modelled in this framework. The observation is centred on HERA Field~1, which passes through zenith at the centre of the observation, corresponding to $(\mathrm{RA},\mathrm{Dec})=(2\,\mathrm{h},-30.72^\circ)$.

In order to assess how the angular extent of the foreground sky affects model dimensionality and susceptibility to misspecification, we generate sky realisations with angular diameters $\theta_{\rm FG}=20^\circ,40^\circ,\ldots,180^\circ$. Given the drift-scan observation, each realisation contains all foreground emission passing within $\theta_{\rm FG}/2$ of zenith over the duration of the observation. The simulated sky components are generated at \textsc{HEALPix} $N_{\rm side}=256$, thereby providing a stress test of the $N_{\rm side}=128$ grid adopted by the forward model.

\subsubsection{Foreground Emission}
\label{sec:foreground_sky_model}

The diffuse sky is generated from the 2008 Global Sky Model (GSM2008; \citealt{deOliveiraCosta2008}) using \textsc{pygdsm} \citep{Price2016}, which we select over its 2016 counterpart \citep{Zheng2017}. This choice is motivated by recent absolutely calibrated measurements from single-antenna radiometers that identify offset and scale discrepancies in GSM2016 and indicate that GSM2008 provides a more accurate absolute temperature scale across the observing band considered here (\citealt{McKay2025}; Anstey et al., in prep.).

To introduce realistic compact-source contributions into the simulated sky without inheriting the spatial gaps in the measured GLEAM catalogue, we generate a statistical population of point sources from its 154-MHz differential source counts \citep{Franzen2019}, following the approach adopted in HERA validation simulations \citep{HERA2023,Kittiwisit2025}.\footnote{This implementation follows the HERA \textsc{validation-sim} prescription; see \url{https://github.com/HERA-Team/validation-sim}.} Sources are distributed isotropically, with reference flux densities, $S_{154}$, drawn from these counts and spectra given by
\begin{equation}
    S_\nu =
    S_{154}
    \left(\frac{\nu}{154\,\mathrm{MHz}}\right)^\alpha,
    \qquad
    \alpha\sim\mathcal{N}(-0.8,0.05^2).
\end{equation}

Additionally, the sky's brightest radio sources are represented individually using the A-team catalogue, which provides their positions, reference flux densities and spectral indices \citep{HurleyWalker2017,McKinley2015}. The resulting $180^\circ$ drift-scan field contains 400,125 statistically generated GLEAM-like sources and four A-team sources: 3C~444, Pictor~A, the Crab Nebula and Fornax~A.

\subsubsection{Cosmological 21-cm Signal}
\label{sec:eor_sky_model}

We simulate the cosmological 21-cm contribution as a three-dimensional Gaussian brightness-temperature field, sampled through an independent full-sky map at each frequency channel. Adopting uncorrelated pixel amplitudes with standard deviation $\sigma_{21}=6.4$ mK gives the flat dimensional power spectrum $P_{21}(k)=\sigma_{21}^2V_{\rm vox}$, where the comoving voxel volume is
\begin{equation}
    V_{\rm vox}
    = \Omega_{\rm pix}\Delta\nu\,D_{\rm M}^2(z_{\rm c})
    \frac{c(1+z_{\rm c})^2}{H_0\nu_{21}E(z_{\rm c})},
    \qquad
    \Omega_{\rm pix}=\frac{4\pi}{12N_{\rm side}^2}.
\end{equation}
Here, $D_{\rm M}$ denotes the transverse comoving distance and $E(z)=H(z)/H_0$. Adopting the cosmological parameters from \citet{Planck2020} and evaluating at the central frequency, $\nu_{\rm c}=159.082$\,MHz ($z_{\rm c}=7.929$), gives $V_{\rm vox}=2.159\times10^3\,\mathrm{Mpc}^3$. While $V_{\rm vox}$ is redshift and therefore frequency dependent, across the relatively narrow observing band considered here it varies by only $\sim2.5\%$; we therefore adopt its central-frequency value throughout. The adopted Gaussian field thus corresponds to $P_{21}=8.84\times10^4\,\mathrm{mK}^2\,\mathrm{Mpc}^3$ and the dimensionless power spectrum
\begin{equation}
    \Delta_{21}^2(k)
    = \frac{k^3}{2\pi^2}P_{21}(k)
    = 4.48\left(\frac{k}{0.1\,\mathrm{Mpc}^{-1}}\right)^3\mathrm{mK}^2.
\end{equation}

\subsection{Wide-Field Interferometric Measurement Equation}
\label{sec:measurement_equation}

To motivate the wide-field forward model developed in Section~\ref{sec:Interferometric_Bayesian_Forward_Models}, we first set out the standard interferometric measurement equation, making explicit the full mapping from sky emission to observed visibilities which for the simulations used in this work is evaluated using \textsc{pyuvsim} \citep{pyuvsim}.

At its most basic level, an interferometric visibility is formed by cross-correlating the complex voltage vectors $\boldsymbol{v}_i(\nu,t)$ and $\boldsymbol{v}_j(\nu,t)$ measured by antennas $i$ and $j$, respectively, and averaging the result within each integration and frequency channel to give the visibility coherency matrix,
\begin{equation}
    \mathbf{V}_{ij}(\nu,t)
    =
    \left\langle
        \boldsymbol{v}_i(\nu,t)
        \boldsymbol{v}_j^\dagger(\nu,t)
    \right\rangle.
\end{equation}
The power of radio interferometry lies in the relationship between these voltage cross-correlations and the angular brightness distribution of the sky, formalised by the van Cittert--Zernike theorem \citep{vanCittert1934,Zernike1938} and its generalisation to the full spherical geometry of a wide field of view \citep{CarozziWoan2009}. Under the scalar Stokes~$I$ (unpolarised-sky) approximation adopted here, this relationship is expressed by the wide-field measurement equation

\begin{equation}
    V_{ij}(\nu,t)
    = \int_{\Omega_{\rm vis}(t)}
    P(\hat{\boldsymbol{s}},\nu)
    I(\hat{\boldsymbol{s}},\nu,t)
    \exp\left[-2\pi i
    \boldsymbol{u}_{ij}(\nu)\cdot\hat{\boldsymbol{s}}\right]
    \mathrm{d}\Omega,
\end{equation}
Here, the primary-beam power response $P(\hat{\boldsymbol{s}},\nu)$ weights the direction-, frequency- and time-dependent sky brightness $I(\hat{\boldsymbol{s}},\nu,t)$, as defined in Sections~\ref{sec:instrument_model} and \ref{sec:sky_model}, while the geometric phase $\boldsymbol{u}_{ij}\cdot\hat{\boldsymbol{s}}=u_{ij}l+v_{ij}m+w_{ij}n$ relates the length and orientation of each baseline to the angular structure it samples across the celestial sphere.

To provide intuition for the linear operators adopted by \textsc{BayesEoR} throughout the remainder of this work, we express the same relation for a discretised sky of $N_{\rm pix}$ equal-area pixels,
\begin{equation}
    V_{ij}(\nu,t)
    = \sum_{p=1}^{N_{\rm pix}}
    F^{-1}_{ij,p}(\nu,t)
    P(\hat{\boldsymbol{s}}_p(t),\nu)
    s_p(\nu),
\end{equation}
where $s_p(\nu)$ is the brightness of fixed celestial pixel $p$ and $\hat{\boldsymbol{s}}_p(t)$ is its direction in the topocentric frame at time $t$. The remaining term, $F^{-1}_{ij,p}(\nu,t)$, is the full-sky fringe operator, defined as
\begin{equation}
    F^{-1}_{ij,p}(\nu,t)
    = \Delta\Omega\exp\left[-2\pi i
    \boldsymbol{u}_{ij}(\nu)\cdot\hat{\boldsymbol{s}}_p(t)\right]
\end{equation}
where $\Delta\Omega$ is the solid angle of each pixel. The discretised measurement equation can therefore be written compactly as
\begin{equation}
    \boldsymbol{m}_{\nu t}
    = \mathbf{F}^{-1}_{\nu t}\mathbf{P}_{\nu t}\boldsymbol{s}_{\nu}
    \equiv \mathbf{R}_{\nu t}\boldsymbol{s}_{\nu},
\end{equation}
where $\boldsymbol{m}_{\nu t}$ is the model visibility vector and $\mathbf{R}_{\nu t}\equiv\mathbf{F}^{-1}_{\nu t}\mathbf{P}_{\nu t}$ is the combined sky-to-visibility response. Stacking over frequency and time gives $\boldsymbol{d}=\mathbf{R}\boldsymbol{s}+\boldsymbol{n}$, where $\boldsymbol{n}$ is the simulated thermal-noise realisation defined in Section~\ref{sec:antenna_layout}. This linear model forms the basis of the inference framework developed in Section~\ref{sec:Interferometric_Bayesian_Forward_Models}.

\section{Interferometric Forward Models}
\label{sec:Interferometric_Bayesian_Forward_Models}

\begin{figure*}
    \centering
    \includegraphics[width=\textwidth]{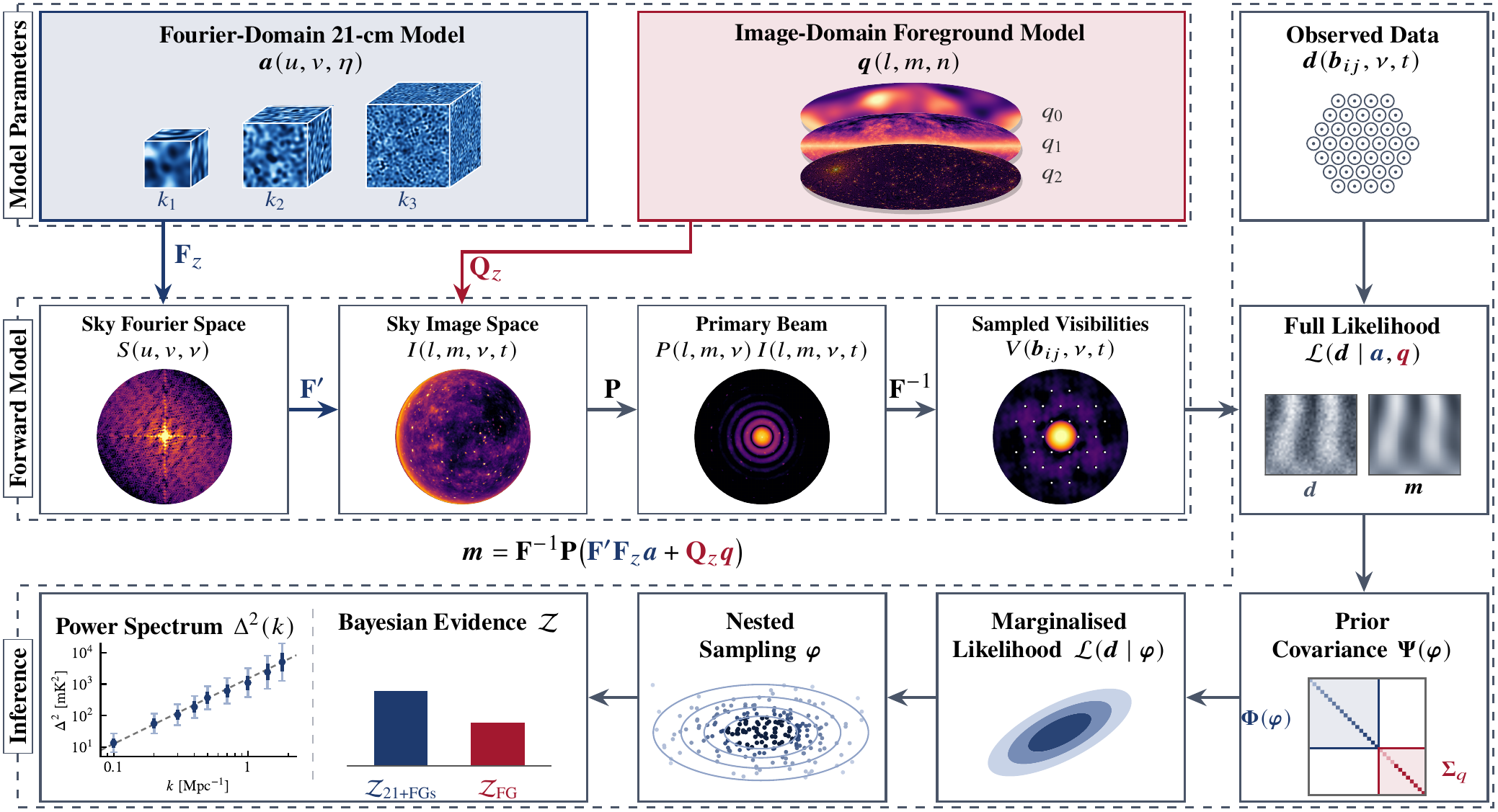}
    \caption{Schematic of \textsc{BayesEoR}'s joint forward model and inference workflow. The Fourier-domain 21-cm coefficients, $\boldsymbol{a}$, and image-domain foreground coefficients, $\boldsymbol{q}$, are transformed into a shared sky model, weighted by the primary beam and mapped to the sampled visibilities for comparison with the observed data. Their covariance priors enable analytical marginalisation of the linear coefficients, leaving only the 21-cm power-spectrum amplitudes, $\boldsymbol{\varphi}$, to be explored with Nested Sampling, which enables simultaneous posterior power-spectrum exploration and the Bayesian evidence evaluation. The illustrative Fourier-domain cubes were generated from a \textsc{21cmSPACE} simulation \citep{Cohen2018}.}
    \label{fig:forward_model_workflow}
\end{figure*}

In this section, we develop the joint Bayesian framework used to infer the cosmological 21-cm signal in the presence of wide-field foreground emission, with the complete forward-modelling and inference workflow summarised in Figure~\ref{fig:forward_model_workflow}. We first introduce the motivation and statistical foundations of physically motivated Bayesian forward modelling in Section~\ref{sec:Bayesian_Forward_Modelling}. Section~\ref{sec:Wide_Field_Foreground_Models} then presents the wide-field foreground model and the construction of the Karhunen--Lo\`eve latent representation introduced in this work, together with a discussion of its computational benefits. We outline the existing \textsc{BayesEoR} model adopted for the cosmological 21-cm brightness field in Section~\ref{sec:21-cm_Brightness_Field_Models}, before combining both contributions within the analytically marginalised likelihood used for posterior sampling and Bayesian-evidence evaluation in Section~\ref{sec:Joint_Inference}. Finally, Section~\ref{sec:Bayesian_Validation} outlines the Bayesian validation framework used to assess the resulting foreground and 21-cm inferences.

\subsection{Bayesian Forward Modelling}
\label{sec:Bayesian_Forward_Modelling}

At its core, physically motivated forward modelling constructs a generative model, $\mathbf{M}$, that transforms a parameterised description of the physical system, $\boldsymbol{\theta}$, into a prediction for the observable data, $\boldsymbol{m}(\boldsymbol{\theta})$. Given this mapping, Bayesian inference uses the observed data to update a prior distribution, $\pi(\boldsymbol{\theta}\mid\mathbf{M})$, describing our initial knowledge, or lack thereof, of the physically realisable parameter values. The resulting joint posterior, $P(\boldsymbol{\theta}\mid\boldsymbol{d},\mathbf{M})$, is given by Bayes' theorem:
\begin{equation}
    P(\boldsymbol{\theta}\mid\boldsymbol{d},\mathbf{M})
    =
    \frac{\mathcal{L}(\boldsymbol{d}\mid\boldsymbol{\theta},\mathbf{M})
    \pi(\boldsymbol{\theta}\mid\mathbf{M})}
    {\mathcal{Z}(\boldsymbol{d}\mid\mathbf{M})},
    \label{eq:bayes_theorem}
\end{equation}
where the likelihood, $\mathcal{L}(\boldsymbol{d}\mid\boldsymbol{\theta},\mathbf{M})$, quantifies the probability of obtaining the data for a given parameter realisation under the assumed noise model. For the Gaussian noise model adopted in Section~\ref{sec:antenna_layout}, the likelihood for the complex visibility data takes the form
\begin{equation}
    \mathcal{L}(\boldsymbol{d}\mid\boldsymbol{\theta},\mathbf{M})
    = \frac{1}{\pi^{N_{\rm d}}\det\mathbf{N}}
    \exp\left[-\left(\boldsymbol{d}-\boldsymbol{m}(\boldsymbol{\theta})\right)^\dagger
    \mathbf{N}^{-1}
    \left(\boldsymbol{d}-\boldsymbol{m}(\boldsymbol{\theta})\right)\right],
    \label{eq:visibility_likelihood}
\end{equation}
where $N_{\rm d}$ is the number of complex visibilities and $\mathbf{N}$ is their noise covariance. Finally, $\mathcal{Z}(\boldsymbol{d}\mid\mathbf{M})$ is the Bayesian evidence, which quantifies the overall support afforded to a model by the observed data:
\begin{equation}
    \mathcal{Z}(\boldsymbol{d}\mid\mathbf{M})
    = \int
    \mathcal{L}(\boldsymbol{d}\mid\boldsymbol{\theta},\mathbf{M})
    \pi(\boldsymbol{\theta}\mid\mathbf{M})
    \mathrm{d}\boldsymbol{\theta}.
    \label{eq:bayesian_evidence}
\end{equation}
Although the measurement operator introduced in Section~\ref{sec:measurement_equation} maps a discretised sky to the measured visibilities, assigning an independent parameter to every pixel and frequency channel produces a prohibitively high-dimensional inverse problem with no intrinsic distinction between foreground and cosmological structure. We therefore seek physics-informed compact parameterisations that preserve each contribution's physical mapping into the data while enabling joint, tractable inference of their structure and degeneracies.

\subsection{Wide-field Foreground Models}
\label{sec:Wide_Field_Foreground_Models}

\subsubsection{Beyond Flat Sky Approximations}
\label{sec:Beyond_Flat_Sky_Approximations}

Previous implementations of \textsc{BayesEoR} have parameterised the intrinsic foreground structure on a rectilinear $uv$ grid, corresponding to Fourier modes defined on a tangent plane. The resulting modes are mapped into the curved-sky image domain through a two-dimensional discrete Fourier transform ($\mathbf{F}^{\prime}$), weighted by the primary-beam operator ($\mathbf{P}$), and finally propagated to the sampled visibilities through a non-uniform Fourier operator ($\mathbf{F}^{-1}$) \citep{sims_2019a,sims_2019b,burba_2023}. This construction is, however, only mathematically valid under the flat-sky approximation, for which the field of view is sufficiently narrow that the non-coplanar phase term can be neglected, $(\sqrt{1-l^2-m^2}-1)w\simeq0$.

To address the wide-field modelling requirements identified by \citetalias{burba_2023}, here we parameterise the foreground brightness directly, pixel by pixel, on a spherical image-domain grid. The primary beam and full three-dimensional fringe response can then be applied directly to the physical foreground sky, removing the initial tangent-plane transform, $\mathbf{F}^{\prime}$, from the foreground model and simplifying the original \textsc{BayesEoR} foreground operator, $\mathbf{T}_{\rm FG}$ (defined in Equation~\ref{eq:image_domain_foreground_model}).

To inform the model of the contrast required to distinguish foreground emission from the more rapidly decorrelating cosmological 21-cm signal, we exploit the smooth spectral structure of low-frequency foreground emission. At the frequencies relevant to the DA, CD and EoR, the foreground sky is dominated by Galactic diffuse and extragalactic synchrotron emission \citep{RybickiLightman1979,Santos_2005,Robins_2026}, both of which vary smoothly across the relatively narrow observing band. Following \citet{sims_2019b} and \citetalias{burba_2023}, we therefore model the foreground brightness in pixel $p$ as
\begin{equation}
        s_{{\rm FG},p}(\nu;\boldsymbol{q}_p)
        =
        q_{0,p}
        +q_{1,p}\left(\frac{\nu}{\nu_0}\right)^{\beta_{\rm GDSE}}
        +q_{2,p}\left(\frac{\nu}{\nu_0}\right)^{\beta_{\rm EGS}},
    \label{eq:foreground_spectral_model}
\end{equation}
Here, $\nu_0$ is the reference frequency, while $\beta_{\rm GDSE}=-2.63$ and $\beta_{\rm EGS}=-2.82$ are spectral indices for Galactic diffuse synchrotron emission and extragalactic radio sources, respectively \citep{Mozdzen2017,Lane2014}. The vector $\boldsymbol{q}_p=(q_{0,p},q_{1,p},q_{2,p})^{\mathsf T}$ contains the corresponding basis amplitudes in pixel $p$. Substituting it into the discretised wide-field measurement equation, the contribution of pixel $p$ to the foreground visibility measured by baseline $ij$ at frequency $\nu$ and time $t$ is
\begin{equation}
    \begin{aligned}
        m_{{\rm FG},ij}^{(p)}(\nu,t;\boldsymbol{q}_p)
        ={}& \Delta\Omega\,
        \exp\left[-2\pi i\boldsymbol{u}_{ij}(\nu)
        \cdot\hat{\boldsymbol{s}}_p(t)\right] \\
        &\times P(\hat{\boldsymbol{s}}_p(t),\nu)
        s_{{\rm FG},p}(\nu;\boldsymbol{q}_p),
    \end{aligned}
    \label{eq:foreground_pixel_visibility}
\end{equation}
The pixel solid angle, primary-beam response and full-sky fringe term are defined in Section~\ref{sec:measurement_equation}. Since both the spectral function and its instrumental mapping are linear in the coefficients, summing over all pixels and stacking the resulting visibilities across baselines, frequencies and times gives the single linear model
\begin{equation}
    \boldsymbol{m}_{\rm FG}(\boldsymbol{q})
    = \mathbf{F}^{-1}\mathbf{P}\mathbf{Q}_z\boldsymbol{q}
    \equiv \mathbf{T}_{\rm FG}\boldsymbol{q}.
    \label{eq:image_domain_foreground_model}
\end{equation}
Here, $\boldsymbol{q}$ concatenates the amplitudes of each spectral component across all $N_{\rm pix}$ image-domain pixels, while $\mathbf{Q}_z$ applies the spectral basis of Equation~\ref{eq:foreground_spectral_model}, such that the full foreground operator has dimensions
\begin{equation}
    \mathbf{T}_{\rm FG}
    \in \mathbb{C}^{N_{\rm d}\times N_{\rm FG,param}},
    \qquad
    N_{\rm FG,param}\equiv3N_{\rm pix},
    \qquad
    N_{\rm d}=N_{\rm bl}N_{\nu}N_t.
\end{equation}
Following the discussion in Section~\ref{sec:beam_model}, the foreground model is evaluated on a \textsc{HEALPix} grid with $N_{\rm side}=128$. Mirroring the simulated foreground skies described in Section~\ref{sec:sky_model}, we construct corresponding models with angular diameters $\theta_{\rm FG}=20^\circ,40^\circ,\ldots,180^\circ$. As shown in the lower panel of Figure~\ref{fig:foreground_parameter_count}, the resulting dimensionality reaches $N_{\rm FG,param}=300,767$ foreground parameters for the full $180^\circ$ drift-scan field. We additionally adopt a broad Gaussian prior,
\begin{equation}
    \pi(\boldsymbol{q})
    =
    \mathcal{N}(\boldsymbol{0},\mathbf{\Sigma}_q),
    \qquad
    \mathbf{\Sigma}_q
    =
    \operatorname{diag}
    \left(
        \sigma_0^2\mathbf{I},
        \sigma_1^2\mathbf{I},
        \sigma_2^2\mathbf{I}
    \right),
\end{equation}
with standard deviations
\begin{equation}
    (\sigma_0,\sigma_1,\sigma_2)
    =
    (8.7,\,2.5\times10^3,\,1.4\times10^3)\ \mathrm{K}.
\end{equation}
We highlight that the prior adopted in this work is spatially uninformative and encodes no knowledge of the physical morphology of the diffuse foreground emission or the locations of bright extragalactic sources. Instead, its width is set by the overall variation of each foreground component across the sky, with this variation treated as uncertainty in every pixel amplitude. This deliberately conservative choice provides a stringent test of the method but is not required by the KL construction, as discussed further in Sections~\ref{sec:KL_Latent_Space} and \ref{sec:Foreground_Dimensionality_Reduction}. Assigning the same prior uncertainty to every pixel does, however, make the resulting basis and latent compression independent of the drift-scan field centre, allowing them to be reused across observations with the same instrumental configuration, modelled foreground extent, temporal and frequency sampling, and noise weighting.

\subsubsection{Karhunen--Lo\`eve Latent Space}
\label{sec:KL_Latent_Space}

\begin{figure*}
    \centering
    \includegraphics[width=\textwidth]{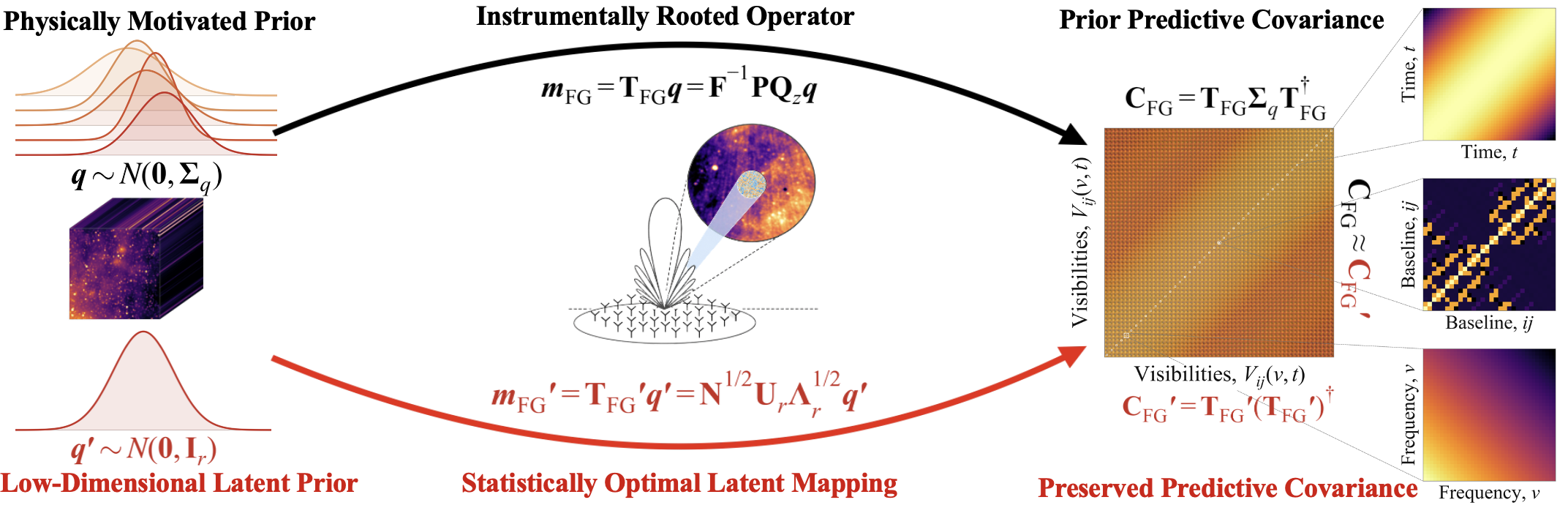}
    \caption{Comparison of the original foreground model and its reduced latent representation, showing how the same noise-relevant prior-predictive covariance is recovered through two different parameterisations. The original model (black) propagates physically motivated foreground priors through the interferometric response, while the reduced model (red) maps a standard-normal latent prior into the corresponding visibility-space uncertainty. Primes denote the reduced latent-space quantities, $\mathbf{T}_{{\rm FG},r}$ and $\boldsymbol{q}_r$, defined in Equation~\ref{eq:reduced_foreground_operator}. The insets isolate the covariance across frequency, baseline and time, with the remaining coordinates held fixed in each case.}
    \label{fig:latent_compression}
\end{figure*}

Given that the foreground amplitudes are analytically marginalised rather than sampled directly, the inference depends on the uncertainty they induce in visibility space rather than their individual values. As formalised in Section~\ref{sec:Joint_Inference}, this dependence is encoded through the prior-predictive visibility covariance
\begin{equation}
    \mathbf{C}_{\rm FG}
    =
    \mathbf{T}_{\rm FG}
    \mathbf{\Sigma}_q
    \mathbf{T}_{\rm FG}^{\dagger}.
    \label{eq:foreground_visibility_covariance}
\end{equation}
Consequently, the original foreground parameterisation need not be retained explicitly during inference; only a basis spanning the foreground covariance must be preserved (Figure~\ref{fig:latent_compression}), with the minimum number of modes set by the covariance rank:
\begin{equation}
    r_{\rm FG}
    \equiv
    \operatorname{rank}(\mathbf{C}_{\rm FG})
    =
    \operatorname{rank}
    \left(
        \mathbf{T}_{\rm FG}\mathbf{\Sigma}_q^{1/2}
    \right)
    \leq
    \min(N_{\rm d},N_{\rm FG,param}).
    \label{eq:foreground_rank_bound}
\end{equation}
An exact latent representation therefore requires no more than $\min(N_{\rm d},N_{\rm FG,param})$ independent modes. Its likelihood-evaluation cost is consequently bounded by that of related covariance-based methods and is typically reduced further by degeneracies in the physical mapping. The resulting computational gains are discussed in Section~\ref{sec:Computational_Considerations}.

These degeneracies are, however, difficult to identify a priori because the chromatic primary beam and fringe response produce a complex mapping from angular and spectral foreground structure across the sky into visibilities sampled over baselines, frequencies and observing times. Compact representations are therefore commonly learned from forward-model simulations. In interferometric analyses, PCA modes have been derived from the frequency covariance of a single simulated visibility realisation \citep{Kennedy2023,Burba2024}. Related global 21-cm methods instead construct bases from ensembles of foreground and instrumental realisations \citep{Tauscher_2018a,Hibbard_2020,Saxena_2023}.

Alternatively, deep generative models such as variational autoencoders \citep{KingmaWelling2019VAE} have been previously utilised to learn nonlinear representations, such as simulation-informed 21-cm covariance kernels for GPR \citep{Acharya2024ML}. Although potentially compact, the ability of both PCA- and VAE-derived representations to span the full foreground uncertainty in visibility space depends on the simulations used in their construction and cannot be quantified analytically. VAEs introduce further dependence on the adopted architecture and optimisation, while their nonlinear mappings do not preserve the structure required for exact analytical marginalisation.

We therefore address this large-scale Bayesian linear inverse problem using a prior- and noise-informed Karhunen--Lo\`eve decomposition, which is optimal in the sense that, for any fixed rank, it minimises the discarded prior-predictive foreground variance in noise-whitened visibility space \citep{Karhunen1947,Loeve1945,Tegmark1997KL,Spantini2015}. We first weight the physical foreground mapping by its prior covariance and noise-whiten its visibility-space response. The KL basis can then be constructed directly through the SVD of the resulting operator,
\begin{equation}
    \mathbf{A}
    \equiv
    \mathbf{N}^{-1/2}
    \mathbf{T}_{\rm FG}
    \mathbf{\Sigma}_q^{1/2}
    =
    \mathbf{U}\mathbf{S}\mathbf{V}^{\dagger},
    \label{eq:foreground_operator_svd}
\end{equation}
where each column of $\mathbf{V}$ describes an orthonormal combination of foreground coefficients scaled by their prior standard deviations, while the corresponding column of $\mathbf{U}$ describes its noise-whitened visibility-space response. The singular values in $\mathbf{S}$ quantify their foreground amplitudes relative to the thermal noise. Alternatively, this can be achieved through an eigendecomposition of the Hermitian positive-semidefinite prior-predictive covariance in noise-whitened visibility space,
\begin{equation}
    \mathbf{C}_{{\rm FG},w}
    \equiv
    \mathbf{N}^{-1/2}
    \mathbf{C}_{\rm FG}
    \mathbf{N}^{-1/2}
    =
    \mathbf{A}\mathbf{A}^{\dagger}
    =
    \mathbf{U}^{\prime}\mathbf{\Lambda}^{\prime}
    \mathbf{U}^{\prime\dagger},
    \label{eq:whitened_foreground_covariance}
\end{equation}
where the columns of $\mathbf{U}^{\prime}$ are the covariance eigenmodes and the non-negative diagonal elements $\lambda_i^{\prime}$ of $\mathbf{\Lambda}^{\prime}$ give their prior-predictive variance relative to the noise.

The mathematical equivalence of the operator and covariance formulations, and hence their visibility-space bases, can be trivially demonstrated by:
\begin{equation}
    \begin{aligned}
        \mathbf{C}_{{\rm FG},w}
        &= \mathbf{A}\mathbf{A}^{\dagger} \\
        &= \mathbf{U}\mathbf{S}\mathbf{V}^{\dagger}
        \mathbf{V}\mathbf{S}\mathbf{U}^{\dagger} \\
        &= \mathbf{U}\mathbf{S}^{2}\mathbf{U}^{\dagger}.
    \end{aligned}
    \label{eq:foreground_kl_equivalence}
\end{equation}
Comparing this expression with Equation~\ref{eq:whitened_foreground_covariance} gives $\mathbf{U}^{\prime}=\mathbf{U}$ and $\mathbf{\Lambda}^{\prime}=\mathbf{S}^{2}$, confirming that both constructions recover the same visibility-space basis. We hereafter drop the primes and denote the common basis and variance matrix by $\mathbf{U}$ and $\mathbf{\Lambda}$. The preferred formulation is determined by the dimensions and associated requirements of keeping the matrix being decomposed in memory. The operator formulation ($N_{\rm d}\times N_{\rm FG,param}$) is generally preferred when $N_{\rm FG,param}<N_{\rm d}$, whereas the covariance formulation ($N_{\rm d}\times N_{\rm d}$) is preferred when $N_{\rm FG,param}>N_{\rm d}$.

Regardless of the formulation adopted, the noise-whitened eigenvalues allow the statistical effect of truncating the basis to be quantified directly \citep{Zhou2018}. With the eigenvalues ordered from largest to smallest, retaining only the first $r$ modes discards a total prior-predictive foreground variance $\sum_{i>r}\lambda_i$ in noise-whitened visibility space. We therefore choose the smallest retained rank satisfying
\begin{equation}
    \epsilon_{\rm RMS}(r)
    =
    \left[
        \frac{1}{N_{\rm d}}
        \sum_{i>r}\lambda_i
    \right]^{1/2}
    \leq f,
    \label{eq:foreground_truncation}
\end{equation}
Here, $N_{\rm retained}\equiv r$, while $f$ specifies the maximum discarded RMS as a fraction of the thermal-noise RMS. We adopt $f=0.1$ throughout, with the resulting dependence of the discarded RMS on retained rank shown in the upper panel of Figure~\ref{fig:foreground_parameter_count}.

Having fixed $r$ through this criterion, the retained modes define the reduced foreground operator
\begin{equation}
    \mathbf{T}_{{\rm FG},r}
    =
    \mathbf{N}^{1/2}
    \mathbf{U}_r
    \mathbf{\Lambda}_r^{1/2},
    \label{eq:reduced_foreground_operator}
\end{equation}
whose latent coefficients have a standard-normal prior. The truncation criterion guarantees that the retained foreground covariance, $\mathbf{T}_{{\rm FG},r}\mathbf{T}_{{\rm FG},r}^{\dagger}=\mathbf{C}_{\rm FG}^{(r)}$, captures the full prior-predictive foreground uncertainty to no greater than $f$ times the thermal-noise level. As illustrated in Figure~\ref{fig:latent_compression}, the physically motivated parameterisation and the standard-normal latent representation therefore provide two routes to the same noise-relevant prior-predictive covariance, such that the reduced operator can reliably replace the original foreground model within the analytically marginalised likelihood. This sensitivity-based truncation can reduce $N_{\rm retained}$ below the algebraic upper bound established in Equation~\ref{eq:foreground_rank_bound}, providing the additional computational gains discussed in Section~\ref{sec:Computational_Considerations}.

We highlight that the spatially uniform foreground prior and homogeneous noise adopted here are not requirements of the construction. Any non-uniform or correlated prior structure, inhomogeneous noise or visibility coverage modified by missing or flagged data can be incorporated directly into the decomposition. The resulting basis therefore can remain truly informed by both degeneracies in the physical mapping and the sensitivity of each measured visibility.

The application of KL decompositions to 21-cm foreground mitigation is itself not new, with previous work using assumed signal and foreground covariances to construct modes for foreground filtering \citep{Shaw2014}. Here, however, both the retained modes and their variances are derived directly from the full prior-predictive covariance generated by the physically motivated sky-to-visibility mapping. This allows foreground uncertainty rooted in its physical sky and instrumental origins to be propagated into posterior inference of the 21-cm signal and Bayesian-evidence evaluation through a compact latent representation.

\subsubsection{Wide-Field Foreground Compression}
\label{sec:Foreground_Dimensionality_Reduction}

\begin{figure}
    \centering
    \includegraphics[width=\columnwidth]{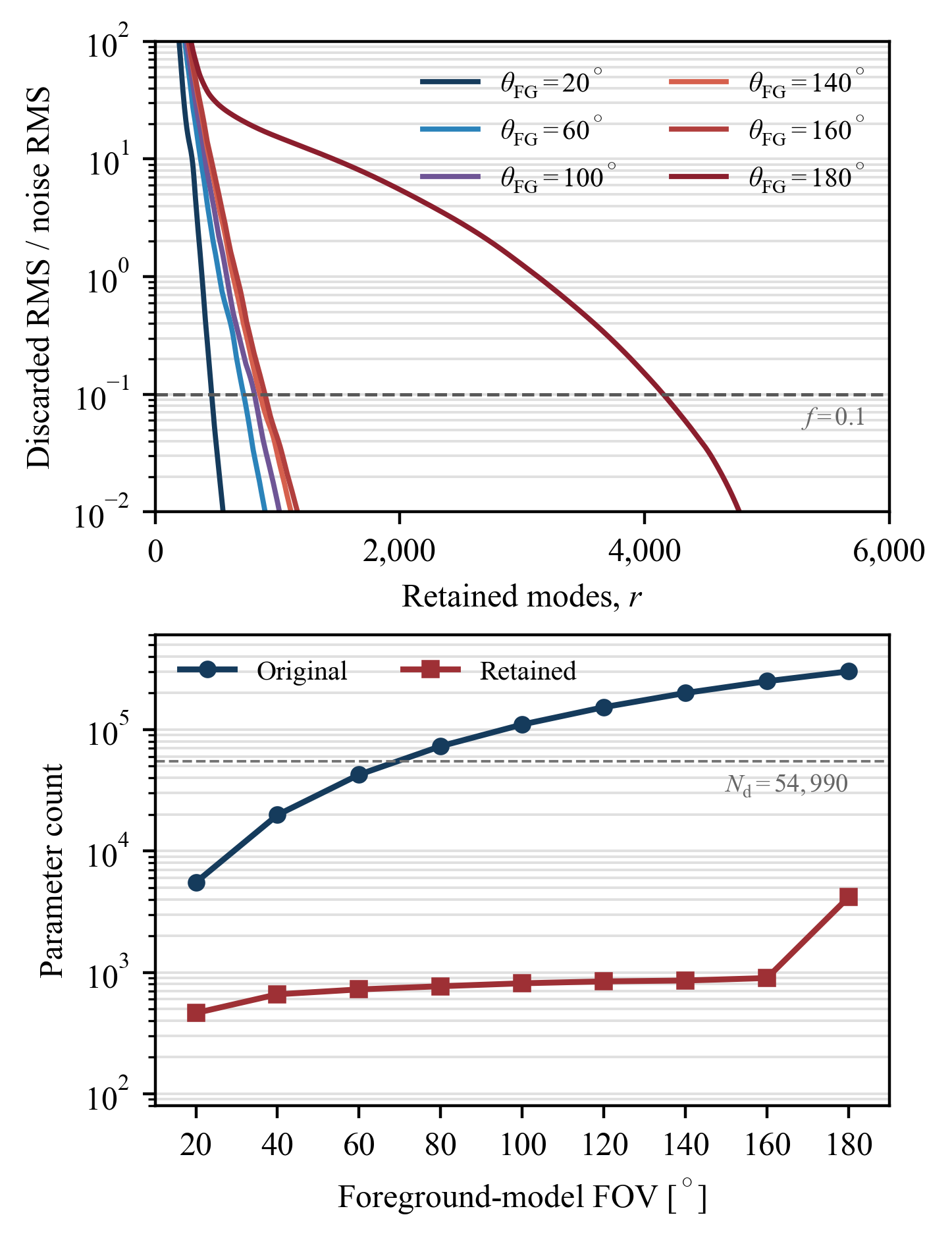}
    \caption{Statistical control of foreground compression through the noise-relative KL truncation. The upper panel shows the discarded foreground RMS relative to the thermal-noise RMS as a function of retained rank for six representative fields of view, with the dashed line marking the adopted threshold, $f=0.1$. The lower panel shows the resulting dimensionality of the original physically rooted pixel basis (blue) and truncated Karhunen--Lo\`eve representation (red) across the foreground-model fields of view. Its dashed line denotes the dimensionality of the measured visibility vector, $N_{\rm d}=54,990$.}
    \label{fig:foreground_parameter_count}
\end{figure}

Figure~\ref{fig:foreground_parameter_count} shows the reduction in foreground dimensionality achieved across the fields of view considered here, conditioned on the physically informed, observation-specific sky-to-visibility mapping and the adopted foreground prior and noise covariance. For the largest $\theta_{\rm FG}=180^\circ$ model, the representation collapses from $N_{\rm FG,param}=300,767$ parameters to $N_{\rm retained}=4,155$ modes, a decrease of $\sim98.6\%$, with the corresponding savings in likelihood-evaluation time and memory discussed in Section~\ref{sec:Computational_Considerations}. We highlight that this compression is achieved despite the broad, spatially uninformative foreground prior adopted here. A more informative construction could introduce pixel-dependent uncertainties informed by existing knowledge of the diffuse foreground morphology and bright-source locations, analogous to the informed sky priors used by \textsc{BayesCal} \citep{Sims2022BayesCal}. By suppressing variance along physically implausible directions, such a prior would be expected to move additional visibility-space modes below the noise-relative truncation threshold and reduce $N_{\rm retained}$ further, an extension left to future work.

A notable feature of Figure~\ref{fig:foreground_parameter_count} is the sharp increase in retained rank from 898 to 4,155 modes as $\theta_{\rm FG}$ is extended from $160^\circ$ to $180^\circ$, far exceeding the gradual growth observed across the smaller fields of view. The horizon response is conventionally characterised through the power it introduces: baseline foreshortening enhances sensitivity to large-scale diffuse emission near the horizon, which the chromatic primary beam and frequency-dependent fringe phase then map to the edge of the foreground wedge \citep{Thyagarajan2015,Pober2016,Lanman2020}. The retained rank instead quantifies the number of independent visibility-space modes required to represent uncertain horizon emission at the adopted noise-relative accuracy. With the same prior uncertainty assigned to every pixel, its growth reflects the additional structure introduced by the sky-to-visibility mapping, conditioned on the adopted prior and noise level, rather than the brightness of a particular sky realisation. The sharp increase therefore indicates that horizon emission requires many additional such modes, which a model truncated below the horizon cannot span, as demonstrated in Section~\ref{sec:Foreground_Only_Results}. This complexity-based effect is distinct from the better-known amplitude-based effect described above, by which it is additionally compounded; to our knowledge, this is its first direct statistical quantification, further motivating rigorous propagation of wide-field foreground uncertainty through cosmological inference.

\subsubsection{Amortised Cost of the Reduced Basis}
\label{sec:Computational_Considerations}

To place the computational advantages of the latent representation in context, we compare its requirements with those of analytical marginalisation over the original basis and GPR, another widely used approach to foreground modelling in 21-cm cosmology. All three ultimately incorporate foreground uncertainty through a covariance contribution to the likelihood, although GPR specifies this covariance phenomenologically rather than deriving it from the physical sky-to-visibility mapping. Figure~\ref{fig:latent_compression} illustrates how this mapping generates covariance across frequency, baseline and observing time. Across the narrow observing band, foreground uncertainty remains highly correlated, with the fade in the frequency inset reflecting the lower expected foreground amplitude at higher frequencies. Between integrations, these correlations weaken gradually as the sky drifts through the beam, while across baselines the strongest correlations link nearest neighbours in the $uv$ plane. GPR implementations commonly adopt phenomenological frequency covariance kernels, often treating individual visibility spectra independently \citep{Mertens2018}. While computationally convenient, such kernels do not explicitly capture this full structure, and their misspecification can lead to signal loss, biased power-spectrum recovery or spurious detections \citep{KernLiu2021,Liu2026GPR}. Indeed, \citet{Liu2026GPR} demonstrate that incorporating wedge-parameterised covariance models within GPR improves 21-cm power-spectrum recovery and enables models to pass Bayesian null-test validation in simulated SKA-Low tracking observations.

Irrespective of how the covariance is constructed, likelihood evaluation in each case is dominated by the factorisation and solution of a dense Hermitian positive-definite system. Analytical marginalisation can be evaluated either in parameter space, through an $N_{\rm FG,param}\times N_{\rm FG,param}$ system, or in data space, through the $N_{\rm d}\times N_{\rm d}$ prior-predictive covariance. The computationally preferable formulation therefore has dimension $\min(N_{\rm FG,param},N_{\rm d})$, while a conventional dense GPR likelihood is evaluated through its $N_{\rm d}\times N_{\rm d}$ data covariance. Since dense Cholesky factorisation scales as $\mathcal{O}(N^3)$, the bound $N_{\rm retained}\leq\min(N_{\rm FG,param},N_{\rm d})$ guarantees that the KL marginalised likelihood requires no larger a factorisation, with degeneracies in the physical mapping and the statistically controlled truncation generally providing significant computational advantages.

For the full $180^\circ$ configuration considered here, $N_{\rm FG,param}=300,767>N_{\rm d}=54,990$, such that analytical marginalisation over the original foreground basis is most efficiently evaluated in data space and requires the same system dimension as a dense GPR likelihood. The KL representation instead retains $N_{\rm retained}=4,155$ modes. The corresponding \texttt{complex128} matrices alone require approximately $48.4$ GB and $276$ MB, respectively, while their cubic scaling implies a nominal reduction in factorisation time of approximately $2.3\times10^3$.

It is important to acknowledge that these gains require the KL basis to be constructed before inference. For the largest configuration considered here, we construct this basis through the covariance formulation, for which forming and eigendecomposing the dense $N_{\rm d}\times N_{\rm d}$ covariance takes only $\sim80$ s on four H100 GPUs using the \textsc{JAXMG} \texttt{syevd} routine, the scaling of which is characterised in \citet{Wiersema_2026}. This modest one-time cost is rapidly amortised over the repeated likelihood evaluations required for posterior sampling and Bayesian-evidence evaluation.

\subsection{21-cm Brightness Field Models}
\label{sec:21-cm_Brightness_Field_Models}

Having defined the image-domain foreground model in Section~\ref{sec:Wide_Field_Foreground_Models}, we now describe the parameterisation adopted for the cosmological 21-cm brightness contribution. Although several physically motivated bases are possible, \textsc{BayesEoR} represents this field on a rectilinear three-dimensional Fourier grid \citep{sims_2019a,sims_2019b,burba_2023}. This representation exposes the line-of-sight spectral structure that distinguishes the 21-cm signal from smooth foreground emission, while providing a direct correspondence between the model coefficients and the cosmological power spectrum we seek to recover.

The complex Fourier amplitudes, $\boldsymbol{a}$, are defined in $(u,v,\eta)$ coordinates, where $u$ and $v$ describe transverse angular Fourier modes and $\eta$ is the Fourier dual of observing frequency, related to cosmological Fourier modes by
\begin{equation}
    \begin{aligned}
        k_x &= \frac{2\pi u}{D_{\rm M}(z_{\rm c})}, \\
        k_y &= \frac{2\pi v}{D_{\rm M}(z_{\rm c})}, \\
        k_z &= \frac{2\pi H_0\nu_{21}E(z_{\rm c})}
        {c(1+z_{\rm c})^2}\eta.
    \end{aligned}
    \label{eq:instrumental_to_cosmological_coordinates}
\end{equation}
Where this conversion is evaluated at the central redshift, $z_{\rm c}$, with $\Delta u$ and $\Delta v$ set by the reciprocal angular dimensions of the 21-cm model field of view and $\Delta\eta=B^{-1}$ by the observing bandwidth, $B$.

The mapping from the Fourier coefficients to the model visibilities can similarly be understood as a sequence of linear operations: first, $\mathbf{F}_z$ transforms the line-of-sight modes from $\eta$ to frequency, before $\mathbf{F}^{\prime}$ maps the transverse $(u,v)$ modes into the image domain. The resulting brightness field is then weighted by the primary-beam operator, $\mathbf{P}$, and propagated to the sampled visibilities by $\mathbf{F}^{-1}$ through the full three-dimensional interferometric response.

For a single coefficient, $a_r$, located at $(u_r,v_r,\eta_r)$, its contribution to the visibility measured by baseline $ij$ at frequency $\nu$ and time $t$ is thus,
\begin{equation}
    \begin{aligned}
        m_{21,ij}^{(r)}(\nu,t;a_r)
        ={}& \sum_{p=1}^{N_{\rm pix,21}}
        \Delta\Omega\,
        \exp\left[-2\pi i\boldsymbol{u}_{ij}(\nu)
        \cdot\hat{\boldsymbol{s}}_p(t)\right] \\
        &\times P(\hat{\boldsymbol{s}}_p(t),\nu) \\
        &\times \Delta u\,\Delta v\,
        \exp\left[2\pi i(u_r l_p+v_r m_p)\right] \\
        &\times \Delta\eta\,
        \exp\left[2\pi i\eta_r(\nu-\nu_{\rm c})\right]
        a_r.
    \end{aligned}
    \label{eq:eor_mode_visibility}
\end{equation}
Summing over the 21-cm coefficients and stacking the resulting visibilities across baselines, frequencies and times gives the linear model
\begin{equation}
    \boldsymbol{m}_{21}(\boldsymbol{a})
    =
    \mathbf{F}^{-1}
    \mathbf{P}
    \mathbf{F}^{\prime}
    \mathbf{F}_z
    \boldsymbol{a}
    \equiv
    \mathbf{T}_{21}\boldsymbol{a}.
    \label{eq:eor_forward_model}
\end{equation}
The total number of independent 21-cm parameters is therefore set by the dimensions of the transverse and line-of-sight Fourier grids. Since the 21-cm field is modelled as mean-zero and its $\eta=0$ mode is described by the foreground spectral model, we exclude the transverse monopole and the $\eta=0$ mode, giving
\begin{equation}
    N_{21,\rm param}
    =
    (N_uN_v-1)(N_\eta-1).
\end{equation}

Whereas bright foreground emission remains significant through the primary-beam sidelobes, sensitivity to the much fainter cosmological 21-cm signal is concentrated near the phase centre, allowing its model to cover a smaller field. We test this approximation using full angular diameters $\theta_{21}=5^\circ,10^\circ,\ldots,25^\circ$, defined over the drift scan in the same manner as the foreground fields in Section~\ref{sec:sky_model}. The drift scan extends these regions in right ascension at fixed declination, giving $N_u>N_v$. The corresponding model dimensions are listed in Table~\ref{tab:eor_model_dimensions}.

\begin{table}
    \centering
    \caption{Dimensions of the cosmological 21-cm models considered in this work as a function of model field of view. Each uses $N_\eta=39$ line-of-sight modes.}
    \label{tab:eor_model_dimensions}
    \begin{tabular}{rrrr}
        \toprule
        $\theta_{21}$ & $N_u$ & $N_v$ & $N_{21,\rm param}$ \\
        \midrule
        $5^\circ$  & 9  & 7  & $2,356$  \\
        $10^\circ$ & 13 & 11 & $5,396$  \\
        $15^\circ$ & 17 & 15 & $9,652$  \\
        $20^\circ$ & 21 & 19 & $15,124$ \\
        $25^\circ$ & 25 & 23 & $21,812$ \\
        \bottomrule
    \end{tabular}
\end{table}

Given that a statistical detection of the 21-cm signal concerns the power within each $k$-space bin rather than a particular brightness-field realisation, we seek to infer the distribution of the Fourier amplitudes rather than their individual values. The cosmological coefficients, $\boldsymbol{a}$, are therefore analytically marginalised rather than sampled directly, while the power-spectrum amplitudes defining their prior are retained as sampled hyperparameters. Assuming that the 21-cm brightness field is statistically homogeneous and isotropic, the prior variance of each coefficient depends only on
\begin{equation}
    k_i
    =
    \sqrt{k_{x,i}^2+k_{y,i}^2+k_{z,i}^2}.
\end{equation}
The modes are therefore grouped into spherical $k$-space bins, with each bin, $s$, assigned a power-spectrum amplitude, $\varphi_s\equiv\Delta_{21}^2(k_s)$, that sets the prior variance of its Fourier coefficients. Denoting the bin containing mode $i$ by $s(i)$ and taking distinct Fourier modes to be uncorrelated, the prior covariance of $\boldsymbol{a}$ is
\begin{equation}
    \left\langle a_i a_j^* \right\rangle
    =
    \left[\mathbf{\Phi}(\boldsymbol{\varphi})\right]_{ij}
    =
    \varphi_{s(i)}\delta_{ij}.
    \label{eq:eor_coefficient_covariance}
\end{equation}

For sampling, we express the power in each bin through the logarithmic amplitude
\begin{equation}
    \rho_s
    \equiv
    \log_{10}
    \left(
        \frac{\varphi_s}{\mathrm{mK}^2}
    \right),
\end{equation}
to which we assign the independent uniform priors listed in Table~\ref{tab:eor_power_priors}.

\begin{table}
    \centering
    \caption{Sampled 21-cm power-spectrum parameters and their adopted prior ranges. Each $k_s$ denotes the mean $|k|$ of the Fourier modes assigned to bin $s$.}
    \label{tab:eor_power_priors}
    \begin{tabular}{ccc}
        \toprule
        Parameter & $k_s\,[\mathrm{Mpc}^{-1}]$ & Prior on $\rho_s$ \\
        \midrule
        $\varphi_0$ & 0.1 & $\mathcal{U}(-2.3,\,3.7)$ \\
        $\varphi_1$ & 0.2 & $\mathcal{U}(-1.5,\,4.5)$ \\
        $\varphi_2$ & 0.3 & $\mathcal{U}(-0.9,\,5.1)$ \\
        $\varphi_3$ & 0.4 & $\mathcal{U}(-0.6,\,5.4)$ \\
        $\varphi_4$ & 0.5 & $\mathcal{U}(-0.1,\,5.9)$ \\
        $\varphi_5$ & 0.7 & $\mathcal{U}(0.3,\,6.3)$ \\
        $\varphi_6$ & 1.0 & $\mathcal{U}(0.7,\,6.7)$ \\
        $\varphi_7$ & 1.4 & $\mathcal{U}(1.1,\,7.1)$ \\
        $\varphi_8$ & 1.8 & $\mathcal{U}(1.4,\,7.4)$ \\
        \bottomrule
    \end{tabular}
\end{table}

For the configurations considered here, the 21-cm model does not represent a significant computational bottleneck, and we therefore retain its full physically motivated basis during inference. Future analyses incorporating longer baselines will require finer transverse Fourier sampling and substantially larger 21-cm parameter spaces, for which the KL decomposition can be applied independently within each $k$-space bin. This would compress the prior-predictive 21-cm covariance while retaining the power-spectrum amplitudes, $\boldsymbol{\varphi}$, as sampled hyperparameters, extending the latent representation to all sky components within the joint inference. The numerical implementation of this approach is left for future work.

\subsection{Joint Inference}
\label{sec:Joint_Inference}

Having defined the foreground and 21-cm contributions independently, their combined propagation to the measured visibilities within the joint model, $\mathbf{M}_{\rm 21+FGs}$, can simply be expressed as the sum of the two linear models,
\begin{equation}
    \boldsymbol{m}
    =
    \mathbf{T}_{21}\boldsymbol{a}
    +
    \mathbf{T}_{\rm FG}\boldsymbol{q}
    =
    \mathbf{F}^{-1}\mathbf{P}
    \left(
        \mathbf{F}^{\prime}\mathbf{F}_z\boldsymbol{a}
        +
        \mathbf{Q}_z\boldsymbol{q}
    \right).
    \label{eq:joint_physical_forward_model}
\end{equation}

For the purposes of inference, the foreground contribution can be represented using either the original operator and coefficients, $(\mathbf{T}_{\rm FG},\boldsymbol{q})$, or their compressed KL counterparts, $(\mathbf{T}_{{\rm FG},r},\boldsymbol{q}_r)$. Denoting either pair by $(\mathbf{T}_{\rm FG}^{\prime},\boldsymbol{q}^{\prime})$, the joint forward model can then be written as a single linear operator over the concatenated coefficient vector, $\boldsymbol{b}^{\prime}$:
\begin{equation}
    \boldsymbol{m}
    =
    \mathbf{T}_{21}\boldsymbol{a}
    +
    \mathbf{T}_{\rm FG}^{\prime}\boldsymbol{q}^{\prime}
    \equiv
    \underbrace{
        \vphantom{
            \begin{pmatrix}
                \boldsymbol{a} \\
                \boldsymbol{q}^{\prime}
            \end{pmatrix}
        }
        \begin{bmatrix}
            \mathbf{T}_{21} & \mathbf{T}_{\rm FG}^{\prime}
        \end{bmatrix}
    }_{\mathbf{T}^{\prime}}
    \underbrace{
        \begin{pmatrix}
            \boldsymbol{a} \\
            \boldsymbol{q}^{\prime}
        \end{pmatrix}
    }_{\boldsymbol{b}^{\prime}}.
    \label{eq:joint_forward_model}
\end{equation}
The mathematical form of the analytically marginalised likelihood remains unchanged between these representations, which differ only in dimensionality and in the foreground block of the block-diagonal Gaussian prior covariance,

\begin{equation}
    \mathbf{\Psi}^{\prime}(\boldsymbol{\varphi})
    =
    \begin{pmatrix}
        \mathbf{\Phi}(\boldsymbol{\varphi}) & \mathbf{0} \\
        \mathbf{0} & \mathbf{\Sigma}_{\rm FG}^{\prime}
    \end{pmatrix},
    \label{eq:joint_prior_covariance}
\end{equation}

For the original representation, $\mathbf{\Sigma}_{\rm FG}^{\prime}=\mathbf{\Sigma}_q$, as defined in Section~\ref{sec:Beyond_Flat_Sky_Approximations}, whereas the retained coefficients in the compressed KL representation have a standard-normal prior, $\mathbf{\Sigma}_{\rm FG}^{\prime}=\mathbf{I}_{N_{\rm retained}}$, by construction through Equation~\ref{eq:reduced_foreground_operator}. The 21-cm prior covariance, $\mathbf{\Phi}(\boldsymbol{\varphi})$, is common to both and remains defined by the power-spectrum amplitudes, $\boldsymbol{\varphi}$.

The foundation of this approach is the marginalisation of the individual foreground and 21-cm coefficients, $\boldsymbol{b}^{\prime}$, under their joint Gaussian prior with covariance $\mathbf{\Psi}^{\prime}(\boldsymbol{\varphi})$. Integrating over these coefficients propagates their uncertainty and degeneracies into the inference without requiring their individual values to be sampled:
\begin{equation}
    \begin{aligned}
        \mathcal{L}
        (\boldsymbol{d}\mid\boldsymbol{\varphi},\mathbf{M}_{\rm 21+FGs})
        ={}&
        \int
        \mathcal{L}
        (\boldsymbol{d}\mid\boldsymbol{b}^{\prime},\mathbf{M}_{\rm 21+FGs}) \\
        &\times
        \pi
        (\boldsymbol{b}^{\prime}\mid\boldsymbol{\varphi},\mathbf{M}_{\rm 21+FGs})
        \mathrm{d}\boldsymbol{b}^{\prime}.
    \end{aligned}
    \label{eq:joint_marginalisation}
\end{equation}

Because the forward model depends linearly on $\boldsymbol{b}^{\prime}$ and both the prior and visibility likelihood are Gaussian, this integral can be evaluated analytically \citep{Luger2017,Greengard2022,sims_2019a,sims_2019b,burba_2023} through:
\begin{equation}
    \mathcal{L}
    (\boldsymbol{d}\mid\boldsymbol{\varphi},\mathbf{M}_{\rm 21+FGs})
    =
    \frac{
        \exp\left[
            -\boldsymbol{d}^{\dagger}\mathbf{N}^{-1}\boldsymbol{d}
            +
            \overline{\boldsymbol{d}}^{\dagger}
            \mathbf{\Sigma}^{-1}(\boldsymbol{\varphi})
            \overline{\boldsymbol{d}}
        \right]
    }{
        \pi^{N_{\rm d}}
        \det\mathbf{N}\,
        \det\mathbf{\Psi}^{\prime}(\boldsymbol{\varphi})\,
        \det\mathbf{\Sigma}(\boldsymbol{\varphi})
    },
    \label{eq:joint_marginal_likelihood}
\end{equation}
where
\begin{equation}
    \mathbf{\Sigma}(\boldsymbol{\varphi})
    =
    \mathbf{T}^{\prime\dagger}\mathbf{N}^{-1}\mathbf{T}^{\prime}
    +
    \left[\mathbf{\Psi}^{\prime}(\boldsymbol{\varphi})\right]^{-1},
    \qquad
    \overline{\boldsymbol{d}}
    =
    \mathbf{T}^{\prime\dagger}\mathbf{N}^{-1}\boldsymbol{d}.
    \label{eq:joint_marginal_system}
\end{equation}
Although the foreground and 21-cm coefficients no longer enter the sampled parameter space, each marginal-likelihood evaluation is dominated by the dense linear system
\begin{equation}
    \mathbf{\Sigma}(\boldsymbol{\varphi})
    \widehat{\boldsymbol{b}}^{\prime}(\boldsymbol{\varphi})
    =
    \overline{\boldsymbol{d}},
    \label{eq:joint_marginal_solve}
\end{equation}
The factorisation required to evaluate its determinant and the associated quadratic form in Equation~\ref{eq:joint_marginal_likelihood} constitutes the principal computational cost. We use the \textsc{MultiNest} implementation \citep{Feroz2009MultiNest} of Nested Sampling \citep{Skilling_2006} to explore the posterior over the logarithmic power-spectrum amplitudes, $\boldsymbol{\rho}$, adopting the priors listed in Table~\ref{tab:eor_power_priors}, while simultaneously evaluating the Bayesian evidence,
\begin{equation}
    \mathcal{Z}_{\rm 21+FGs}
    =
    \int
    \mathcal{L}
    (\boldsymbol{d}\mid\boldsymbol{\rho},\mathbf{M}_{\rm 21+FGs})
    \pi(\boldsymbol{\rho}\mid\mathbf{M}_{\rm 21+FGs})
    \mathrm{d}\boldsymbol{\rho}.
    \label{eq:joint_model_evidence}
\end{equation}

Throughout this work, we also evaluate a foreground-only model, $\mathbf{M}_{\rm FG}$, both to investigate the foreground models developed here in isolation and to provide the null hypothesis against which the joint analyses are assessed within the Bayesian validation framework described in Section~\ref{sec:Bayesian_Validation}. Marginalising over its foreground coefficients leaves no remaining hyperparameters to be sampled, such that the evidence is given directly by the fully marginalised likelihood,
\begin{equation}
    \mathcal{Z}_{\rm FG}
    =
    \int
    \mathcal{L}
    (\boldsymbol{d}\mid\boldsymbol{q}^{\prime},
    \mathbf{M}_{\rm FG})
    \pi
    (\boldsymbol{q}^{\prime}\mid\mathbf{M}_{\rm FG})
    \mathrm{d}\boldsymbol{q}^{\prime}.
    \label{eq:foreground_only_evidence_integral}
\end{equation}
Applying the same mathematical construction used to obtain Equation~\ref{eq:joint_marginal_likelihood} gives
\begin{equation}
    \mathcal{Z}_{\rm FG}
    =
    \frac{
        \exp\left[
            -\boldsymbol{d}^{\dagger}
            \mathbf{N}^{-1}\boldsymbol{d}
            +
            \overline{\boldsymbol{d}}_{\rm FG}^{\dagger}
            \mathbf{\Sigma}_{\rm FG}^{-1}
            \overline{\boldsymbol{d}}_{\rm FG}
        \right]
    }{
        \pi^{N_{\rm d}}
        \det\mathbf{N}\,
        \det\mathbf{\Sigma}_{\rm FG}^{\prime}\,
        \det\mathbf{\Sigma}_{\rm FG}
    },
    \label{eq:foreground_only_evidence}
\end{equation}
where
\begin{equation}
    \mathbf{\Sigma}_{\rm FG}
    =
    \mathbf{T}_{\rm FG}^{\prime\dagger}
    \mathbf{N}^{-1}
    \mathbf{T}_{\rm FG}^{\prime}
    +
    \left(\mathbf{\Sigma}_{\rm FG}^{\prime}\right)^{-1},
    \qquad
    \overline{\boldsymbol{d}}_{\rm FG}
    =
    \mathbf{T}_{\rm FG}^{\prime\dagger}
    \mathbf{N}^{-1}\boldsymbol{d}.
    \label{eq:foreground_only_marginal_system}
\end{equation}
Although no posterior sampling is required for this model, the maximum-a-posteriori foreground coefficients and corresponding model visibilities can still be recovered as
\begin{equation}
    \widehat{\boldsymbol{q}}^{\prime}
    =
    \mathbf{\Sigma}_{\rm FG}^{-1}
    \overline{\boldsymbol{d}}_{\rm FG},
    \qquad
    \widehat{\boldsymbol{m}}_{\rm FG}
    =
    \mathbf{T}_{\rm FG}^{\prime}
    \widehat{\boldsymbol{q}}^{\prime}.
    \label{eq:foreground_only_map}
\end{equation}

\subsection{Bayesian Validation}
\label{sec:Bayesian_Validation}

We finally briefly summarise the Bayesian validation framework adopted in this work to assess the wide-field foreground model developed in Section~\ref{sec:Wide_Field_Foreground_Models} alongside the 21-cm model described in Section~\ref{sec:21-cm_Brightness_Field_Models}. Such validation is essential for a trusted detection in 21-cm cosmology, where a faint cosmological signal must be distinguished from far brighter and structurally degenerate foreground and instrumental contributions. Model misspecification can otherwise leave residual structure that is absorbed by the cosmological component, producing spurious detections. For a more detailed discussion of the BaNTER framework and its application to 21-cm inference, we refer the reader to \citet{Sims_2025}, \citet{sims_2023}, \citet{Liu2026GPR} and \citet{Tutt_2026}.

The framework combines three complementary checks: statistical support for a signal, susceptibility to spurious detection and consistency of the fitted residuals with the assumed thermal-noise model. The first two use Bayesian model comparison, for which, assuming equal prior model probabilities, the relative support for $\mathbf{M}_1$ over $\mathbf{M}_2$ is quantified by the logarithmic Bayes factor
\begin{equation}
    \ln B_{12}(\boldsymbol{d})
    =
    \ln\left(
        \frac{
            \mathcal{Z}(\boldsymbol{d}\mid\mathbf{M}_1)
        }{
            \mathcal{Z}(\boldsymbol{d}\mid\mathbf{M}_2)
        }
    \right),
    \label{eq:general_bayes_factor}
\end{equation}
where positive values favour $\mathbf{M}_1$ and negative values favour $\mathbf{M}_2$ \citep{Kass_1995}. We denote the simulated foreground-plus-21-cm and foreground-only datasets by $\boldsymbol{d}_{\rm 21+FGs}$ and $\boldsymbol{d}_{\rm FG}$, respectively.

\subsubsection{Statistical Detection}

Firstly, the statistical preference for a 21-cm signal is evaluated on $\boldsymbol{d}_{\rm 21+FGs}$ through the detection Bayes factor
\begin{equation}
    \ln B_{\rm det}
    =
    \ln\left(
        \frac{
            \mathcal{Z}(\boldsymbol{d}_{\rm 21+FGs}
            \mid\mathbf{M}_{\rm 21+FGs})
        }{
            \mathcal{Z}(\boldsymbol{d}_{\rm 21+FGs}
            \mid\mathbf{M}_{\rm FG})
        }
    \right),
    \label{eq:detection_bayes_factor}
\end{equation}
such that $\ln B_{\rm det}>0$ favours the joint foreground and 21-cm model over the foreground-only hypothesis.

\subsubsection{Null-test Validation}

Secondly, the susceptibility to spurious detection is assessed by repeating this comparison on the foreground-only validation data, $\boldsymbol{d}_{\rm FG}$, for which the validation Bayes factor is
\begin{equation}
    \ln B_{\rm val}
    =
    \ln\left(
        \frac{
            \mathcal{Z}(\boldsymbol{d}_{\rm FG}
            \mid\mathbf{M}_{\rm 21+FGs})
        }{
            \mathcal{Z}(\boldsymbol{d}_{\rm FG}
            \mid\mathbf{M}_{\rm FG})
        }
    \right).
    \label{eq:validation_bayes_factor}
\end{equation}
Here, $\ln B_{\rm val}<0$ is required to favour the foreground-only model; $\ln B_{\rm val}\geq0$ instead indicates that the 21-cm component can absorb residual foreground structure and therefore identifies a susceptibility to spurious detection.

\subsubsection{Goodness of Fit}

Evidence ratios quantify the relative support between competing models but do not establish whether the preferred model provides an adequate description of the data. We therefore also test whether the total residual is consistent with the assumed thermal-noise model. Because the linear coefficients are analytically marginalised, we reconstruct their conditional maximum-a-posteriori values for each equally weighted posterior sample, $\boldsymbol{\varphi}_j$. Using the quantities defined in Equation~\ref{eq:joint_marginal_system}, these are given by
\begin{equation}
    \widehat{\boldsymbol{b}}_j^{\prime}
    =
    \mathbf{\Sigma}^{-1}(\boldsymbol{\varphi}_j)
    \overline{\boldsymbol{d}},
    \label{eq:conditional_map_coefficients}
\end{equation}
where $\boldsymbol{d}$ denotes the dataset associated with the fit. For each reconstructed coefficient vector, we calculate the whitened residual statistic
\begin{equation}
    \chi_j^2
    =
    \left(\boldsymbol{d}-\mathbf{T}^{\prime}
    \widehat{\boldsymbol{b}}_j^{\prime}\right)^{\dagger}
    \mathbf{N}^{-1}
    \left(\boldsymbol{d}-\mathbf{T}^{\prime}
    \widehat{\boldsymbol{b}}_j^{\prime}\right).
    \label{eq:residual_statistic}
\end{equation}
This produces a distribution of residual statistics across the posterior, which we summarise through its median,
\begin{equation}
    \widetilde{\chi}_{\rm res}^2
    =
    \operatorname{median}_j\chi_j^2.
    \label{eq:median_residual_statistic}
\end{equation}
To test whether the residuals are consistent with the adopted noise model, we compare this statistic with the corresponding noise-only distribution, which for $N_{\rm d}$ independent complex Gaussian noise samples follows $\chi_{\rm noise}^2\sim\operatorname{Gamma}(N_{\rm d},1)$. We therefore estimate the upper-tail probability
\begin{equation}
    q
    =
    P\!\left(
        \chi_{\rm noise}^2
        \geq
        \widetilde{\chi}_{\rm res}^2
    \right)
    \label{eq:noise_consistency}
\end{equation}
from 1,000 draws of this distribution and require $q\geq q_{\rm threshold}=0.01$.

Overall, a validated detection must simultaneously satisfy all three criteria: the signal-injected data must favour the joint model, the foreground-only validation data must favour the foreground-only model and the fitted residuals must be consistent with the assumed thermal-noise model.

\begin{figure}
    \centering
    \includegraphics[width=\columnwidth]{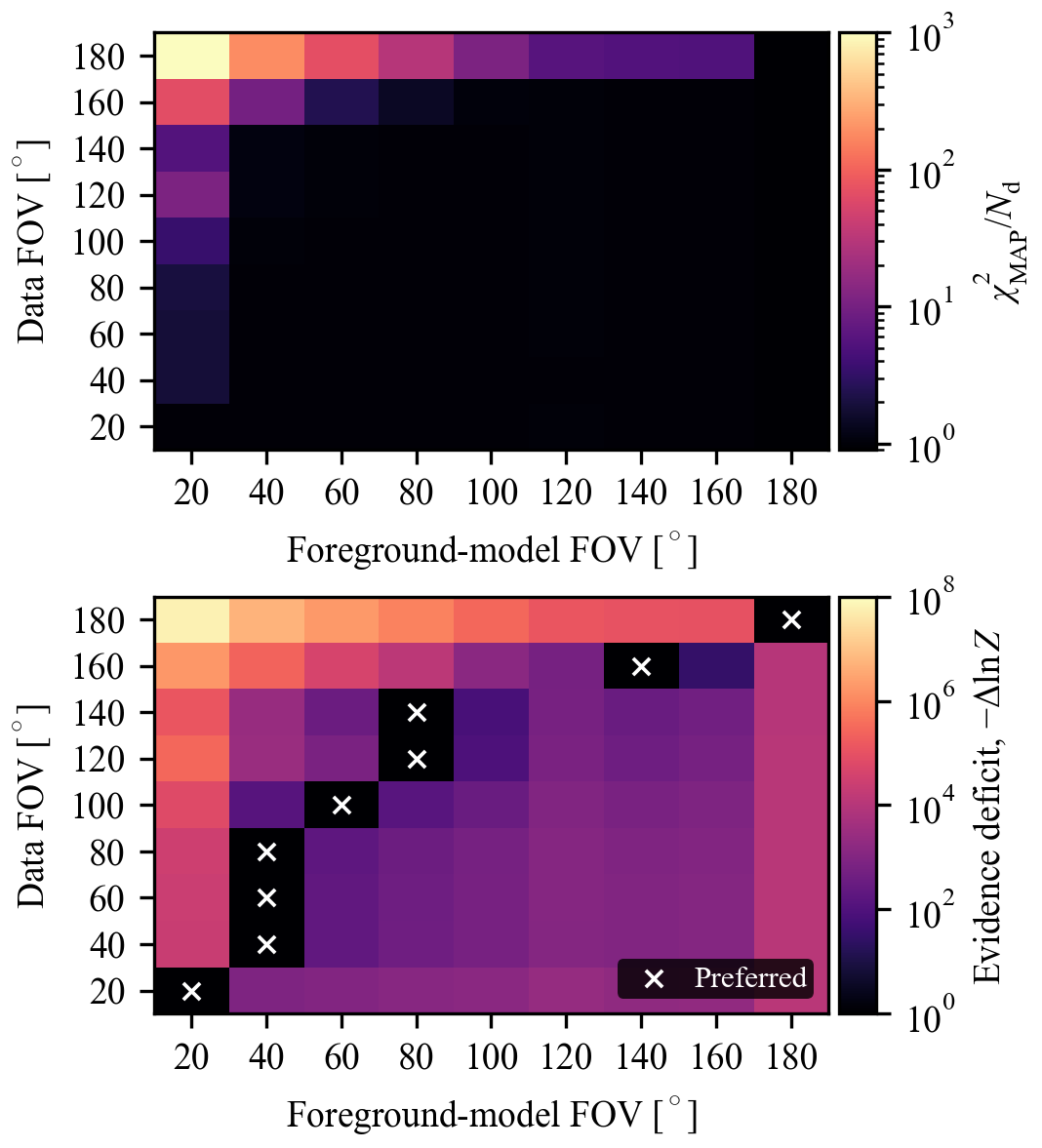}
    \caption{Cross-comparison of the foreground-only simulations and models as a function of their respective fields of view. The upper panel shows the noise-weighted residual statistic for the maximum-a-posteriori foreground reconstruction, $\chi_{\rm MAP}^2/N_{\rm d}$, while the lower panel shows the Bayesian-evidence ratio of each model relative to the best-supported model for each simulated dataset. Each row is therefore normalised independently, with the white cross marking its preferred model.}
    \label{fig:foreground_fov_cross_comparison}
\end{figure}

\begin{figure*}
    \centering
    \includegraphics[width=\textwidth]{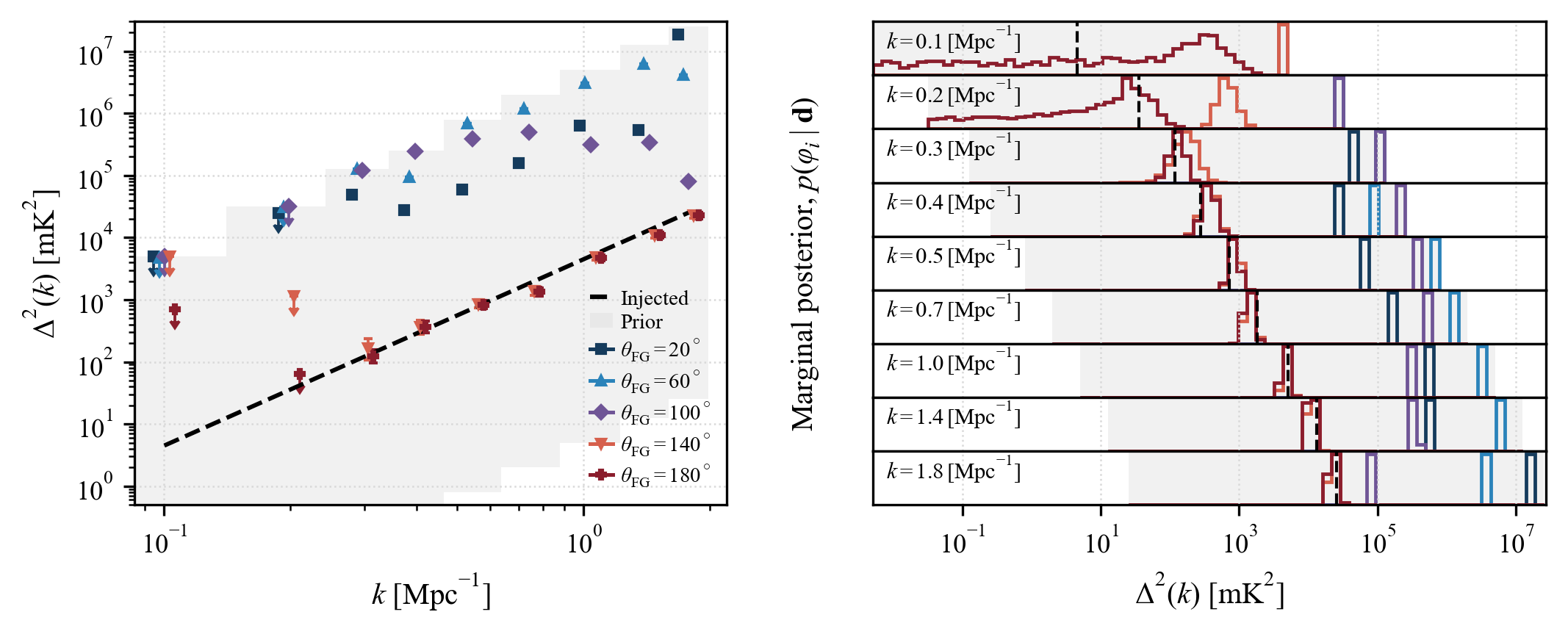}
    \caption{Recovery of the cosmological 21-cm power spectrum as a function of foreground-model field of view, $\theta_{\rm FG}$, with the cosmological-model extent fixed at $\theta_{21}=25^\circ$. Five of the nine foreground extents are shown for clarity. The left panel presents the recovered power-spectrum amplitudes, with the different models offset horizontally about each central $k$ value to distinguish overlapping constraints, reporting central $68$ per cent credible intervals for constrained bins and $95$ per cent upper limits for the two lowest-$k$ bins; the dashed line shows the injected spectrum. The right-hand panels show the corresponding marginal posterior distributions within each spherical $k$-space bin, with shaded regions denoting the adopted prior support.}
    \label{fig:fg_fov_posteriors}
\end{figure*}

\begin{figure}
    \centering
    \includegraphics[width=\columnwidth]{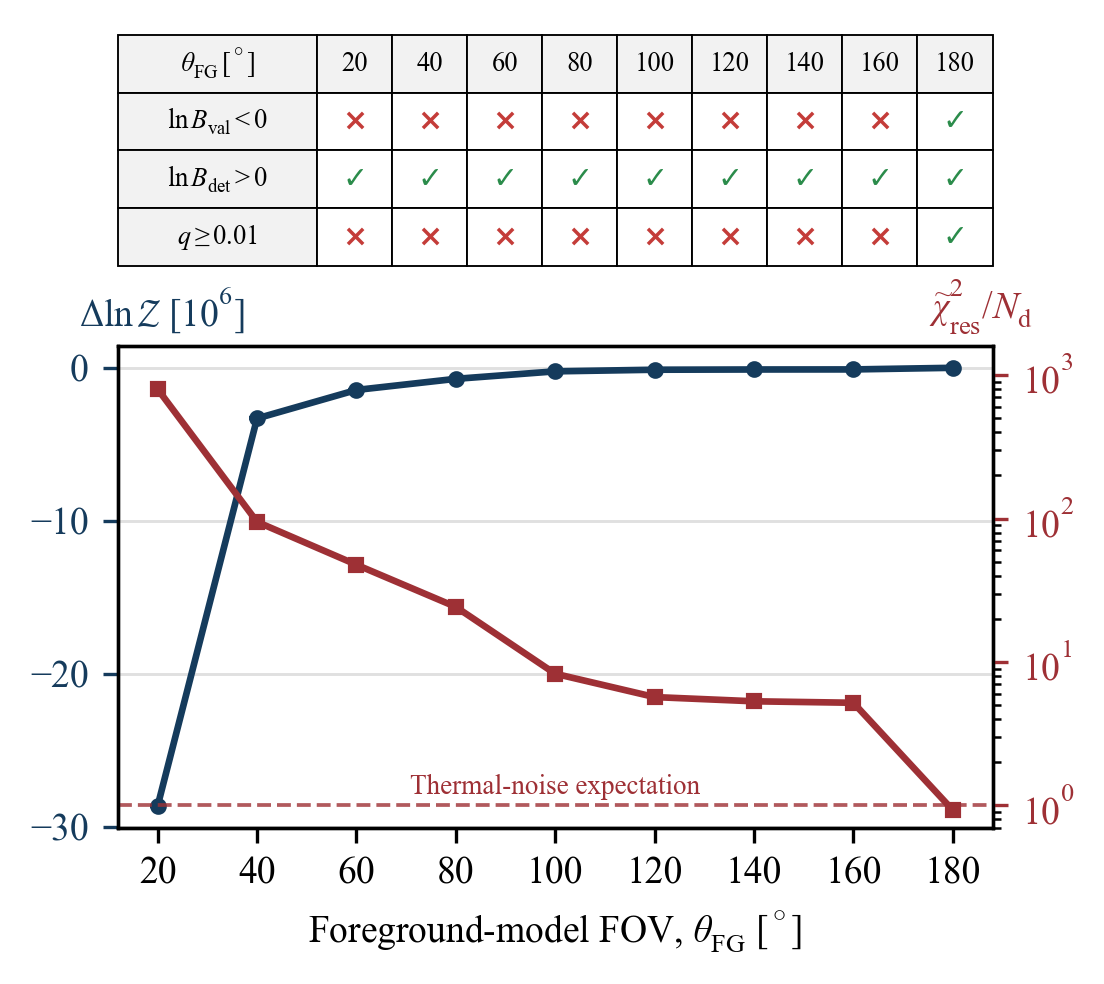}
    \caption{Bayesian validation diagnostics for the joint foreground and cosmological 21-cm inference as a function of foreground-model field of view, $\theta_{\rm FG}$, with $\theta_{21}=25^\circ$. The upper panel summarises the foreground-only validation, signal-detection and residual-consistency outcomes defined in Section~\ref{sec:Bayesian_Validation}. The lower panel shows the joint-model log evidence relative to the best-supported configuration (navy; left axis) and the median noise-weighted residual statistic (red; right axis), with the dashed red line marking the thermal-noise expectation.}
    \label{fig:fg_fov_banter_summary}
\end{figure}

\begin{figure*}
    \centering
    \includegraphics[width=\textwidth]{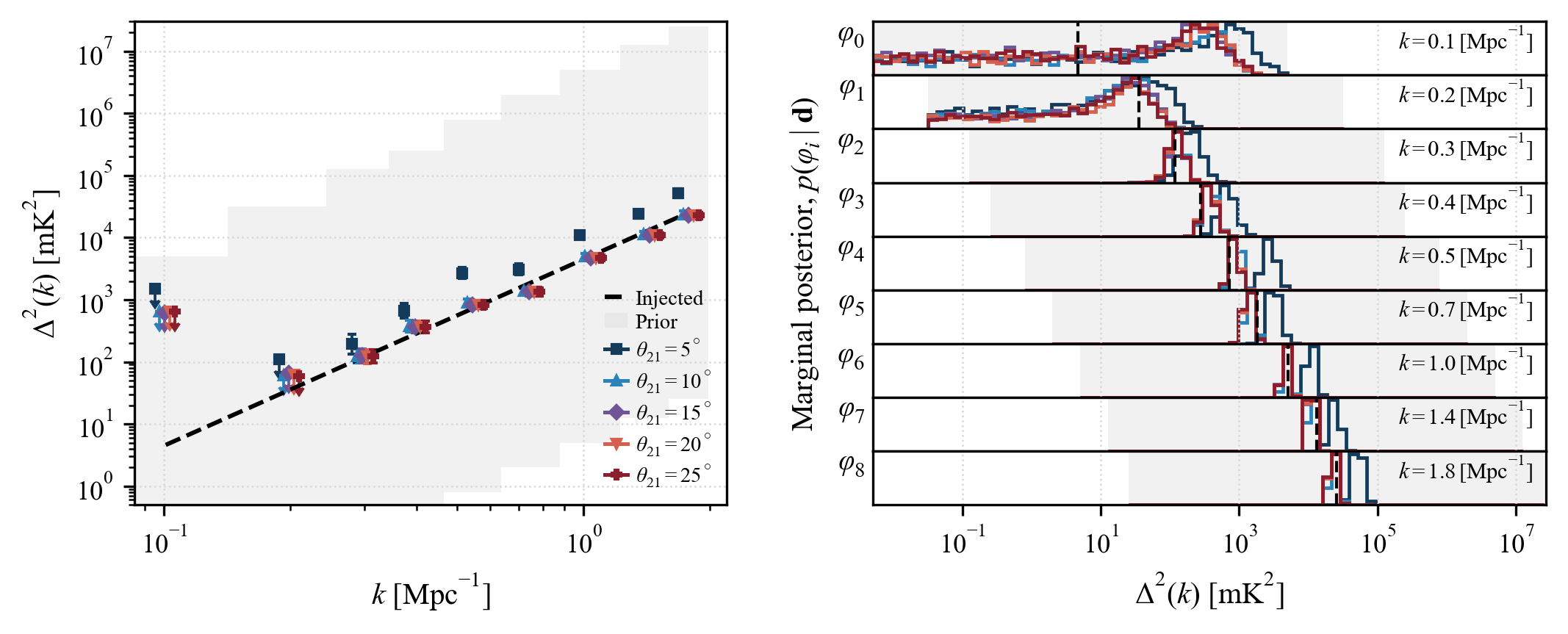}
    \caption{Recovery of the cosmological 21-cm power spectrum as a function of cosmological-model field of view, $\theta_{21}$, with the foreground-model extent fixed at $\theta_{\rm FG}=180^\circ$. The left panel presents the recovered power-spectrum amplitudes, with the different models offset horizontally about each central $k$ value to distinguish overlapping constraints, reporting central $68$ per cent credible intervals for constrained bins and $95$ per cent upper limits for the two lowest-$k$ bins; the dashed line shows the injected spectrum. The right-hand panels show the corresponding marginal posterior distributions within each spherical $k$-space bin, with shaded regions denoting the adopted prior support.}
    \label{fig:eor_fov_posteriors}
\end{figure*}

\section{Results and Discussion}
\label{sec:results}

We now evaluate the performance of the KL foreground basis across both foreground-only and joint cosmological analyses. Building on \citetalias{burba_2023}, we begin in Section~\ref{sec:Foreground_Only_Results} by cross-comparing the foreground simulations and models introduced in Sections~\ref{sec:simulated_observations} and \ref{sec:Wide_Field_Foreground_Models}, isolating the effects of sky extent and model misspecification. We then introduce the cosmological component in Section~\ref{sec:Joint_Recovery_Results}, presenting the recovered 21-cm power spectrum together with the corresponding Bayesian validation results. Having established a validated recovery, Section~\ref{sec:Effect_of_EoR_Field} examines its sensitivity to the adopted 21-cm model field. Section~\ref{sec:Computational_Gains} then quantifies the computational gains enabled by the reduced basis. Finally, Section~\ref{sec:Future_Directions} sets out a path towards broader systematic studies and application to real observations.

\subsection{Foreground-only Inference}
\label{sec:Foreground_Only_Results}

We begin by examining how the angular extent of the foreground model affects inference in the absence of a cosmological component. For the foreground-only model, $\mathbf{M}_{\rm FG}$, marginalising the foreground coefficients leaves no remaining parameters to sample, allowing both the Bayesian evidence and maximum-a-posteriori reconstruction to be evaluated analytically, as described in Section~\ref{sec:Joint_Inference}. Figure~\ref{fig:foreground_fov_cross_comparison} presents these metrics across all pairings of simulated and modelled foreground fields of view (FOV), showing the residual statistic in the upper panel and the log-evidence ratio between each model and the best-supported model for that dataset in the lower panel. The diagonal of each panel therefore represents matching simulated and modelled fields of view; above it, the foreground simulation extends beyond the model coverage, whereas below it the model encompasses a wider field than is present in the data.

Before discussing the results, we first establish the \textit{a priori} expectation for these two diagnostics. Given that the models form a nested sequence, each field of view encompasses all smaller fields. The statistically controlled truncation should therefore allow the matched and larger models to yield residuals consistent with the thermal noise. In contrast, a smaller model should fail wherever emission beyond its angular extent introduces structure in the visibilities outside the space spanned by its basis. At the same time, the Bayesian evidence balances this goodness of fit against the expansion of the prior volume through the Occam penalty \citep{MacKay_1992}. We therefore expect the evidence to peak along the diagonal, with smaller models disfavoured through poorer fits and larger models through unnecessary complexity.

Figure~\ref{fig:foreground_fov_cross_comparison} confirms that all models whose fields of view match or exceed the simulated foreground extent produce residuals consistent with the assumed noise, while the evidence disfavours expansions of the modelled field of view, and hence of the foreground basis, that do not produce a corresponding improvement in fit. More notably, several smaller-field models also provide noise-consistent reconstructions. This preference is largely confined to $\theta_{\rm FG}\sim60^\circ$--$140^\circ$, where increasing the foreground extent introduces weakly beam-weighted emission without yet adding the distinct visibility structure associated with the horizon. Although the KL truncation removes visibility-space structure that is not statistically required, the conservative $f=0.1$ threshold preserves the foreground covariance to below the thermal-noise level, leaving each retained basis marginally broader than required. This additional flexibility allows some smaller-field bases to span the weak visibility structure contributed by emission beyond their nominal angular extent and, because they achieve this with fewer retained modes, they are consequently preferred by the Bayesian evidence.

Crucially, the preference for smaller models does not persist once the foreground reaches the horizon, establishing the need to model the full visible sky. For the $180^\circ$ dataset, the $160^\circ$ model fails decisively, yielding $\chi_{\rm MAP}^2/N_{\rm d}=5.23$, whereas the matched $180^\circ$ model produces noise-consistent residuals and is overwhelmingly favoured by an evidence ratio of $\ln(\mathcal{Z}_{180}/\mathcal{Z}_{160})=1.06\times10^5$. This transition coincides with the sharp rise in the number of required modes identified in Figure~\ref{fig:foreground_parameter_count}, indicating that the preference is driven by the distinct visibility structure introduced by horizon emission.

\subsection{Joint Inference}
\label{sec:Joint_Recovery_Results}

Having established the performance of the foreground model in isolation, we now test whether the parameterised cosmological and KL foreground representations can simultaneously span the structure present in full-fidelity wide-field simulations while remaining sufficiently informed for their contributions to be separated. We assess this through joint recovery of the cosmological 21-cm power spectrum, with the resulting posterior distributions and corresponding validation metrics shown in Figures~\ref{fig:fg_fov_posteriors} and \ref{fig:fg_fov_banter_summary}, respectively. To isolate the effects of foreground misspecification, we analyse paired datasets sharing the same full-sky foreground realisation, with one containing foreground emission alone and the other additionally containing the cosmological signal described in Section~\ref{sec:eor_sky_model}. We analyse each dataset using the complete range of foreground-model fields while fixing the cosmological-model field at $\theta_{21}=25^\circ$. The effect of cosmological-model field of view is then studied independently in Section~\ref{sec:Effect_of_EoR_Field}.

Given the results established in Sections~\ref{sec:Foreground_Dimensionality_Reduction} and \ref{sec:Foreground_Only_Results}, it is perhaps unsurprising that every model with $\theta_{\rm FG}<180^\circ$ fails to recover the injected 21-cm power spectrum accurately. More importantly, however, the correspondence between the biased posteriors in Figure~\ref{fig:fg_fov_posteriors} and the validation metrics in Figure~\ref{fig:fg_fov_banter_summary} provides a clear demonstration of the need for rigorous, evidence-based validation in 21-cm cosmology. In each misspecified model, unmodelled foreground structure is absorbed by the cosmological component, producing significantly biased power-spectrum constraints and a statistical preference for a cosmological signal despite not being present in the data, $\ln B_{\rm val}\geq0$. Together, these results demonstrate the susceptibility of 21-cm inference to spurious detection under foreground misspecification. Reassuringly, the full-field model recovers the injected spectrum and satisfies all three criteria, thereby providing end-to-end validation of the joint inference framework developed in this work.

For the validated full-field model, we obtain direct detections of the injected power across $k=0.3$--$1.8\,\mathrm{Mpc}^{-1}$, while placing a stringent upper limit at $k=0.2\,\mathrm{Mpc}^{-1}$ and a less constraining upper limit at $k=0.1\,\mathrm{Mpc}^{-1}$. The reduced sensitivity in these two lowest-$k$ bins exposes how the chromatic primary beam and fringe response couple angular and spectral foreground structure into the measured visibilities, creating complex degeneracies with the cosmological signal. Although more informative foreground priors could further tighten these constraints, recovering statistically well-founded upper limits rather than spuriously attributing unresolved foreground structure to the 21-cm signal demonstrates the strength of the physically motivated joint modelling and analytical marginalisation developed here.

\subsection{Effect of the 21-cm Model Field of View}
\label{sec:Effect_of_EoR_Field}

Having validated the wide-field foreground model using a conservatively large cosmological field of view, we next investigate the extent to which the 21-cm model field of view can be reduced without compromising recovery of the injected spectrum. We repeat the joint inference with a fixed $\theta_{\rm FG}=180^\circ$ foreground model while varying $\theta_{21}$ from $5^\circ$ to $25^\circ$. Figure~\ref{fig:eor_fov_posteriors} shows that the recovered power spectra are statistically indistinguishable for $\theta_{21}=10^\circ$--$25^\circ$ and accurately recover the injected signal, whereas the $5^\circ$ model produces biased constraints. The Bayesian evidence in Table~\ref{tab:eor_fov_evidence} reveals the same threshold, assigning substantially less support to the $5^\circ$ model while remaining largely unchanged across the larger fields, therefore further supporting its evaluation through providing a direct diagnostic of misspecification when the resulting posterior might otherwise appear credible.

For the observational configuration considered here, a cosmological-model field of $\theta_{21}=10^\circ$ is therefore sufficient, reducing the number of marginalised 21-cm coefficients to just $5,396$. More generally, the minimum field required will depend on the amplitude of the cosmological signal, the instrumental response and the observational noise level. Nevertheless, at the central frequency, this field contains $92.3$ per cent of the total beam-squared response over the visible sky, providing a useful indication of the angular coverage required for instruments with different primary beams. This angular restriction therefore provides one route to controlling cosmological-model dimensionality; for future longer-baseline analyses requiring finer transverse Fourier sampling, it could be combined with the within-$k$-bin KL compression noted in Section~\ref{sec:21-cm_Brightness_Field_Models}.

\begin{table}
    \centering
    \caption{Relative Bayesian evidence for the joint foreground and cosmological 21-cm inference as a function of cosmological-model field of view, $\theta_{21}$, with the foreground-model extent fixed at $\theta_{\rm FG}=180^\circ$. Values are relative to the best-supported configuration, $\theta_{21}=20^\circ$, such that $\Delta\ln\mathcal{Z}_{\rm 21+FGs}=0$ denotes the preferred model.}
    \label{tab:eor_fov_evidence}
    \begin{tabular}{cr}
        \toprule
        $\theta_{21}\,[^\circ]$ & $\Delta\ln\mathcal{Z}_{\rm 21+FGs}$ \\
        \midrule
        5  & $-327.03\pm0.42$ \\
        10 & $-1.77\pm0.43$ \\
        15 & $-0.24\pm0.43$ \\
        20 & $0.00$ \\
        25 & $-0.46\pm0.43$ \\
        \bottomrule
    \end{tabular}
\end{table}

\subsection{End-to-End Computational Performance}
\label{sec:Computational_Gains}

Overall, the framework developed in this work provides a computationally scalable route to physically motivated Bayesian inference of the cosmological 21-cm power spectrum in the presence of wide-field foreground contamination. For the $\theta_{\rm FG}=180^\circ$ and $\theta_{21}=10^\circ$ configuration validated here, the KL representation collapses the original $300,767$ foreground parameters to $4,155$ retained modes. Combined with the $5,396$ cosmological coefficients, the joint linear model totals just 9,551 parameters, all of which are analytically marginalised, leaving only the nine power-spectrum amplitudes in the sampled parameter space.

Within the marginalised likelihood of Equation~\ref{eq:joint_marginal_system}, the principal computational cost is the factorisation and solution of the $N_{\rm marg}\times N_{\rm marg}$ system $\mathbf{\Sigma}(\boldsymbol{\varphi})$. For the configuration considered here, this corresponds to a $9,551\times9,551$ \texttt{complex128} matrix occupying $1.46$ GB, with each likelihood evaluation taking $\sim47$ ms. Using 225 live points, \textsc{MultiNest} required $17,403$ likelihood evaluations, completing posterior sampling and Bayesian-evidence evaluation in $13.6$ min on a single H100 GPU.

Without the KL reduction, the same marginal likelihood can be evaluated through the $N_{\rm d}\times N_{\rm d}$ data-space covariance, a $54,990\times54,990$ \texttt{complex128} matrix occupying $48.4$ GB. The unreduced implementation has an estimated working-space memory requirement of $\sim539$ GB, requiring six 96-GB H100 GPUs. At an assumed $\sim9$ s per likelihood evaluation, completing the same inference would require $\sim261$ GPU-hours. Including the one-time KL construction described in Section~\ref{sec:Computational_Considerations}, the reduced analysis requires only $\sim0.32$ GPU-hours in total, giving an estimated computational saving of $\sim830$ relative to this implementation. Under these assumptions, the upfront construction is amortised after only $\sim6$ likelihood evaluations.

\subsection{Future Directions}
\label{sec:Future_Directions}

Having established a scalable framework for the joint recovery and validation of the 21-cm power spectrum, we now consider how it can be extended beyond the analysis presented here. These directions encompass quantifying the impact of instrumental uncertainties and identifying those requiring explicit modelling (Section~\ref{sec:Instrumental_Systematics_Validation}), exploring likelihood-free approaches to compressing and marginalising physically motivated nuisance models (Section~\ref{sec:Learned_Compression_SBI}), and adapting the framework for application to real interferometric observations (Section~\ref{sec:Real_Data_Applications}). Although motivated by 21-cm cosmology, the challenge of propagating nuisance uncertainty is shared across a broad range of science cases using interferometric visibility data.

\subsubsection{Instrumental Systematics and Validation}
\label{sec:Instrumental_Systematics_Validation}

While this work has focused on foreground-model misspecification under the assumption of a perfectly calibrated instrument and known primary beam, a natural extension is to apply the same validation framework to datasets containing controlled misspecification throughout the instrumental signal chain. Relevant effects include calibration errors, primary-beam perturbations, cable reflections and mutual coupling, all of which can introduce spectral structure that is degenerate with the cosmological signal \citep{Sims2022BayesCal,sims_2022b,O_Hara_2024,Murphy2024,Rath2025,O_Hara_2025}.

Through a systematic exploration of how these effects propagate through to the cosmological recovery in end-to-end inference, the framework can establish the instrument- and observation-specific tolerances required for reliable signal recovery, which is a primary motivation of the \textsc{ValSKA} validation toolkit.\footnote{\url{https://github.com/uksrc/ValSKA}} Where a contribution cannot reliably be known to the required accuracy, as is the case for the foreground structure motivating this work, the same analysis can identify which uncertainties must instead be explicitly parameterised within the physical forward model and marginalised during inference \citep{Sims2022BayesCal,wilensky_2024,Wilensky_2025,kern_2025}.

\subsubsection{Learned Compression and Simulation-Based Inference}
\label{sec:Learned_Compression_SBI}

The KL construction developed here shows that the prior-predictive uncertainty of a high-dimensional, physically motivated nuisance model can be compressed into a compact visibility-space basis with directly controlled truncation error. The resulting reduction renders repeated evaluation of the marginalised likelihood computationally tractable.

Simulation-based inference (SBI) offers a complementary route to inference with high-dimensional nuisance models \citep{Cranmer2020}. Although the visibility likelihood can be written explicitly, the challenge demonstrated here lies not in defining it but in marginalising it over a large nuisance-parameter space. SBI instead learns the posterior distribution of the parameters of interest directly from end-to-end realisations drawn from the full prior-predictive model, marginalising implicitly over all nuisance contributions \citep{Alsing2019,Miller2021,Bhardwaj2023,Alvey2023,saxena_2024}. For interferometric data, this requires an informative low-dimensional summary of the visibilities to be learned jointly with the inference network \citep{Charnock2018,Makinen2021,Lehman2024,TuttSim2Sci2026}, a task that may benefit from recent, more flexible SBI architectures \citep{Gloeckler2024}, with the simulation and training costs amortised across subsequent analyses. Developments in neural evidence estimation \citep{Jeffrey_2024,Gessey_2024,leeney_2026} and misspecification tests for SBI \citep{AnauMontel2024} would further allow such approaches to be incorporated within the Bayesian validation framework adopted here.

\subsubsection{Application to Data}
\label{sec:Real_Data_Applications}

The developments presented here provide a route towards applying physically motivated, wide-field Bayesian inference to real interferometric observations. A natural next step is their application to HERA visibility data, extending the idealised instrumental and observational configuration considered in this work. This will require incorporating observation-specific baseline, frequency and time sampling, realistic primary-beam responses, data flagging and appropriately characterised noise covariance, alongside a sufficiently accurate treatment of the instrumental uncertainties discussed in Section~\ref{sec:Instrumental_Systematics_Validation}.

An important advantage of the KL construction is that the compressed foreground representation is derived from the prior-predictive visibility covariance, rather than from an individual foreground realisation. The basis can therefore be constructed using the instrumental response, foreground prior and noise characteristics appropriate to a particular observation. Where these quantities and the visibility sampling remain unchanged, the same basis can be reused across subsequent analyses, amortising its construction cost. For larger or more heterogeneous datasets, the resulting dimensionality and computational requirements will need to be assessed explicitly. More informative foreground priors, incorporating existing knowledge of diffuse emission and bright-source populations, may also further reduce the number of retained modes \citep{Sims_2025}.

Looking ahead, the same framework offers a foundation for extending physically motivated Bayesian inference to larger HERA datasets and, ultimately, SKA-Low observations. Establishing how the computational gains demonstrated here scale to larger and more complex observational configurations will be an important next step. The combination of observation-informed compression, analytical marginalisation and Bayesian evidence evaluation provides a promising approach to making statistically rigorous cosmological inference computationally tractable at these scales.

\section{Conclusions}
\label{sec:conclusions}

In this work, we have presented a scalable extension of \textsc{BayesEoR} that enables statistically rigorous recovery and validation of the cosmological 21-cm power spectrum in the presence of wide-field foreground contamination. The principal methodological developments are:

\begin{itemize}
    \item \textbf{A wide-field foreground model:} We replace the tangent-plane $uv$ parameterisation used by previous implementations with a spherical image-domain representation in physical brightness-temperature units, allowing foreground emission across the full visible sky to be propagated through the primary beam and three-dimensional fringe response and thereby accurately capturing wide-field effects at the horizon.

    \item \textbf{A statistically optimal latent representation:} A prior- and noise-informed Karhunen--Lo\`eve decomposition compresses the physically generated prior-predictive foreground covariance into its noise-relevant visibility-space modes. Its exact rank is bounded by $r_{\rm FG}\leq\min(N_{\rm d},N_{\rm FG,param})$, with the noise-relative truncation reducing the retained dimensionality further while providing direct statistical control over the omitted foreground uncertainty.

    \item \textbf{Scalable joint inference and validation:} Incorporating the reduced representation within the analytically marginalised likelihood propagates the same physically motivated foreground uncertainty while allowing a far smaller system to be solved. This enables efficient posterior recovery of the 21-cm power spectrum alongside the Bayesian-evidence evaluation required for rigorous end-to-end validation.
\end{itemize}

We first show that the constructed basis' retained rank provides a direct statistical measure of the dimensionality of foreground uncertainty induced in visibility space. Expanding the model across intermediate fields of view, where the additional emission is strongly downweighted by the primary beam, produces only modest growth in the retained rank. Extending the model to the horizon ($160^\circ-180^\circ$), however, increases the retained rank from 898 to 4,155 modes, demonstrating the substantial additional structure introduced by the horizon response. To our knowledge, this provides the first direct statistical quantification of this noise-relevant visibility-space complexity, a distinct effect that is additionally compounded by the better-known amplification of large-scale emission near the horizon on short projected baselines. This quantification could provide a metric to inform future instrument design by assessing the foreground uncertainty introduced by the near-horizon response.

The importance of accurately modelling this additional horizon structure becomes clear in the joint inference, for which every foreground model restricted to $\theta_{\rm FG}<180^\circ$ produces biased power-spectrum constraints and spuriously favours a 21-cm component when applied to foreground-only validation data. By contrast, the full-field model both recovers the injected spectrum and passes all three validation criteria. This agreement between the accuracy of the recovered power spectrum and the Bayesian validation outcome demonstrates how the evidence can distinguish a robust recovery from an apparently plausible but ultimately spurious detection.

Having established the required foreground extent, we then investigate how far the cosmological model can be reduced without compromising recovery. For the configuration considered here, a field of $\theta_{21}=10^\circ$, containing $92.3$ per cent of the total beam-squared response over the visible sky at the central frequency, is sufficient to provide detections across $0.3\leq k\leq1.8\,\mathrm{Mpc}^{-1}$ and informative upper limits on the two largest-scale bins. These upper limits reflect the genuine degeneracy between foreground and 21-cm structure on the largest scales after coupling through the instrumental response. They therefore caution against interpreting constraints on these modes without explicitly propagating the physical foreground--instrument coupling, since unresolved foreground structure may otherwise be attributed to the cosmological signal.

For this validated configuration, the KL construction reduces the full $300,767$-parameter foreground representation to $4,155$ retained modes. Together with the $5,396$ cosmological coefficients, the joint inference therefore marginalises over $9,551$ parameters rather than $306,163$. This allows the complete posterior and Bayesian evidence to be evaluated in $13.6$ min on a single H100 GPU, corresponding to an estimated computational saving of $\sim830$ relative to the unreduced GPU-resident implementation considered here once construction of the KL basis is included. Crucially, this reduction makes repeated evidence evaluations across competing models and validation datasets practical, enabling systematic Bayesian validation alongside power-spectrum recovery.

Overall, this work establishes that the physical fidelity required for full-sky foreground modelling need not come at prohibitive computational cost. By combining statistically optimal compression with rigorous Bayesian validation, the framework provides a scalable foundation for robust cosmological inference from next-generation interferometric observations.

\section*{Acknowledgements}

The authors thank Dominic Anstey and Oscar S.~D. O'Hara for insightful discussions during the preparation of this manuscript. The authors acknowledge the use of resources provided by the Isambard-AI National AI Research Resource (AIRR). Isambard-AI \citep{Isamabrd_2024} is operated by the University of Bristol and is funded by the UK Government's Department for Science, Innovation and Technology (DSIT) via UK Research and Innovation; and the Science and Technology Facilities Council [ST/AIRR/I-A-I/1023]. JT is supported by the Harding Distinguished Postgraduate Scholars Programme (HDPSP) and the Science and Technology Facilities Council (STFC) DTP Studentship. EdLA acknowledges the support of STFC via an Ernest Rutherford Fellowship.

\section*{Data Availability}

The data that support the findings of this study are available from the authors upon reasonable request.

{\renewcommand{\baselinestretch}{0.96}\selectfont
\bibliographystyle{mnras}
\bibliography{references}

@misc{jax2018github,
  author = {James Bradbury and Roy Frostig and Peter Hawkins and Matthew James Johnson and Yash Katariya and Chris Leary and Dougal Maclaurin and George Necula and Adam Paszke and Jake Vander{P}las and Skye Wanderman-{M}ilne and Qiao Zhang},
  title = {{JAX}: composable transformations of {P}ython+{N}um{P}y programs},
  url = {https://github.com/jax-ml/jax},
  version = {0.3.13},
  year = {2018},
}

@inproceedings{Paszke2019,
  author = {Paszke, Adam and Gross, Sam and Massa, Francisco and Lerer, Adam and Bradbury, James and Chanan, Gregory and Killeen, Trevor and Lin, Zeming and Gimelshein, Natalia and Antiga, Luca and Desmaison, Alban and Kopf, Andreas and Yang, Edward and DeVito, Zachary and Raison, Martin and Tejani, Alykhan and Chilamkurthy, Sasank and Steiner, Benoit and Fang, Lu and Bai, Junjie and Chintala, Soumith},
  title = {{PyTorch}: An Imperative Style, High-Performance Deep Learning Library},
  booktitle = {Advances in Neural Information Processing Systems},
  volume = {32},
  pages = {8024--8035},
  publisher = {Curran Associates, Inc.},
  url = {https://proceedings.neurips.cc/paper_files/paper/2019/file/bdbca288fee7f92f2bfa9f7012727740-Paper.pdf},
  year = {2019}
}

@ARTICLE{Planck2020,
       author = {{Planck Collaboration} and {Aghanim}, N. and {Akrami}, Y. and {Ashdown}, M. and {Aumont}, J. and {Baccigalupi}, C. and {Ballardini}, M. and {Banday}, A.~J. and {Barreiro}, R.~B. and {Bartolo}, N. and {Basak}, S. and {Battye}, R. and {Benabed}, K. and {Bernard}, J.-P. and {Bersanelli}, M. and {Bielewicz}, P. and {Bock}, J.~J. and {Bond}, J.~R. and {Borrill}, J. and {Bouchet}, F.~R. and {Boulanger}, F. and {Bucher}, M. and {Burigana}, C. and {Butler}, R.~C. and {Calabrese}, E. and {Cardoso}, J.-F. and {Carron}, J. and {Challinor}, A. and {Chiang}, H.~C. and {Chluba}, J. and {Colombo}, L.~P.~L. and {Combet}, C. and {Contreras}, D. and {Crill}, B.~P. and {Cuttaia}, F. and {de Bernardis}, P. and {de Zotti}, G. and {Delabrouille}, J. and {Delouis}, J.-M. and {Di Valentino}, E. and {Diego}, J.~M. and {Dor{\'e}}, O. and {Douspis}, M. and {Ducout}, A. and {Dupac}, X. and {Dusini}, S. and {Efstathiou}, G. and {Elsner}, F. and {En{\ss}lin}, T.~A. and {Eriksen}, H.~K. and {Fantaye}, Y. and {Farhang}, M. and {Fergusson}, J. and {Fernandez-Cobos}, R. and {Finelli}, F. and {Forastieri}, F. and {Frailis}, M. and {Fraisse}, A.~A. and {Franceschi}, E. and {Frolov}, A. and {Galeotta}, S. and {Galli}, S. and {Ganga}, K. and {G{\'e}nova-Santos}, R.~T. and {Gerbino}, M. and {Ghosh}, T. and {Gonz{\'a}lez-Nuevo}, J. and {G{\'o}rski}, K.~M. and {Gratton}, S. and {Gruppuso}, A. and {Gudmundsson}, J.~E. and {Hamann}, J. and {Handley}, W. and {Hansen}, F.~K. and {Herranz}, D. and {Hildebrandt}, S.~R. and {Hivon}, E. and {Huang}, Z. and {Jaffe}, A.~H. and {Jones}, W.~C. and {Karakci}, A. and {Keih{\"a}nen}, E. and {Keskitalo}, R. and {Kiiveri}, K. and {Kim}, J. and {Kisner}, T.~S. and {Knox}, L. and {Krachmalnicoff}, N. and {Kunz}, M. and {Kurki-Suonio}, H. and {Lagache}, G. and {Lamarre}, J.-M. and {Lasenby}, A. and {Lattanzi}, M. and {Lawrence}, C.~R. and {Le Jeune}, M. and {Lemos}, P. and {Lesgourgues}, J. and {Levrier}, F. and {Lewis}, A. and {Liguori}, M. and {Lilje}, P.~B. and {Lilley}, M. and {Lindholm}, V. and {L{\'o}pez-Caniego}, M. and {Lubin}, P.~M. and {Ma}, Y.-Z. and {Mac{\'\i}as-P{\'e}rez}, J.~F. and {Maggio}, G. and {Maino}, D. and {Mandolesi}, N. and {Mangilli}, A. and {Marcos-Caballero}, A. and {Maris}, M. and {Martin}, P.~G. and {Martinelli}, M. and {Mart{\'\i}nez-Gonz{\'a}lez}, E. and {Matarrese}, S. and {Mauri}, N. and {McEwen}, J.~D. and {Meinhold}, P.~R. and {Melchiorri}, A. and {Mennella}, A. and {Migliaccio}, M. and {Millea}, M. and {Mitra}, S. and {Miville-Desch{\^e}nes}, M.-A. and {Molinari}, D. and {Montier}, L. and {Morgante}, G. and {Moss}, A. and {Natoli}, P. and {N{\o}rgaard-Nielsen}, H.~U. and {Pagano}, L. and {Paoletti}, D. and {Partridge}, B. and {Patanchon}, G. and {Peiris}, H.~V. and {Perrotta}, F. and {Pettorino}, V. and {Piacentini}, F. and {Polastri}, L. and {Polenta}, G. and {Puget}, J.-L. and {Rachen}, J.~P. and {Reinecke}, M. and {Remazeilles}, M. and {Renzi}, A. and {Rocha}, G. and {Rosset}, C. and {Roudier}, G. and {Rubi{\~n}o-Mart{\'\i}n}, J.~A. and {Ruiz-Granados}, B. and {Salvati}, L. and {Sandri}, M. and {Savelainen}, M. and {Scott}, D. and {Shellard}, E.~P.~S. and {Sirignano}, C. and {Sirri}, G. and {Spencer}, L.~D. and {Sunyaev}, R. and {Suur-Uski}, A.-S. and {Tauber}, J.~A. and {Tavagnacco}, D. and {Tenti}, M. and {Toffolatti}, L. and {Tomasi}, M. and {Trombetti}, T. and {Valenziano}, L. and {Valiviita}, J. and {Van Tent}, B. and {Vibert}, L. and {Vielva}, P. and {Villa}, F. and {Vittorio}, N. and {Wandelt}, B.~D. and {Wehus}, I.~K. and {White}, M. and {White}, S.~D.~M. and {Zacchei}, A. and {Zonca}, A.},
        title = "{Planck 2018 results. VI. Cosmological parameters}",
      journal = {\aap},
         year = 2020,
        month = sep,
       volume = {641},
          eid = {A6},
        pages = {A6},
          doi = {10.1051/0004-6361/201833910},
archivePrefix = {arXiv},
       eprint = {1807.06209},
 primaryClass = {astro-ph.CO},
       adsurl = {https://ui.adsabs.harvard.edu/abs/2020A&A...641A...6P}
}

@ARTICLE{perturbation,
       author = {{Bernardeau}, F. and {Colombi}, S. and {Gazta{\~n}aga}, E. and {Scoccimarro}, R.},
        title = "{Large-scale structure of the Universe and cosmological perturbation theory}",
      journal = {\physrep},
         year = 2002,
        month = sep,
       volume = {367},
       number = {1-3},
        pages = {1-248},
          doi = {10.1016/S0370-1573(02)00135-7},
archivePrefix = {arXiv},
       eprint = {astro-ph/0112551},
 primaryClass = {astro-ph},
       adsurl = {https://ui.adsabs.harvard.edu/abs/2002PhR...367....1B}
}

@ARTICLE{BarkanaLoeb2001,
       author = {{Barkana}, Rennan and {Loeb}, Abraham},
        title = "{In the Beginning: The First Sources of Light and the Reionization of the Universe}",
      journal = {Physics Reports},
         year = 2001,
        month = jul,
       volume = {349},
       number = {2},
        pages = {125--238},
          doi = {10.1016/S0370-1573(01)00019-9},
archivePrefix = {arXiv},
       eprint = {astro-ph/0010468},
 primaryClass = {astro-ph}
}

@ARTICLE{McQuinn2016,
       author = {{McQuinn}, Matthew},
        title = "{The Evolution of the Intergalactic Medium}",
      journal = {Annual Review of Astronomy and Astrophysics},
         year = 2016,
        month = sep,
       volume = {54},
       number = {1},
        pages = {313--362},
          doi = {10.1146/annurev-astro-082214-122355},
archivePrefix = {arXiv},
       eprint = {1512.00086},
 primaryClass = {astro-ph.CO}
}

@article{Furlanetto_2006,
  author = {Furlanetto, Steven R. and Oh, S. Peng and Briggs, Frank H.},
  title = {Cosmology at low frequencies: The 21 cm transition and the high-redshift Universe},
  journal = {Physics Reports},
  volume = {433},
  number = {4--6},
  pages = {181--301},
  year = {2006},
  doi = {10.1016/j.physrep.2006.08.002},
  eprint = {astro-ph/0608032},
  archivePrefix = {arXiv},
  primaryClass = {astro-ph},
  url = {https://doi.org/10.1016/j.physrep.2006.08.002}
}

@article{Pritchard_2012,
   title={21 cm cosmology in the 21st century},
   volume={75},
   ISSN={1361-6633},
   url={http://dx.doi.org/10.1088/0034-4885/75/8/086901},
   DOI={10.1088/0034-4885/75/8/086901},
   number={8},
   journal={Reports on Progress in Physics},
   publisher={IOP Publishing},
   author={Pritchard, Jonathan R and Loeb, Abraham},
   year={2012},
   month=jul, pages={086901} }

@ARTICLE{Barkana_2016,
       author = {{Barkana}, Rennan},
        title = "{The rise of the first stars: Supersonic streaming, radiative feedback, and 21-cm cosmology}",
      journal = {\physrep},
         year = 2016,
        month = jul,
       volume = {645},
        pages = {1-59},
          doi = {10.1016/j.physrep.2016.06.006},
       adsurl = {https://ui.adsabs.harvard.edu/abs/2016PhR...645....1B}
}

@ARTICLE{Naidu2026,
       author = {{Naidu}, Rohan P. and {Oesch}, Pascal A. and {Brammer}, Gabriel and others},
        title = "{A Cosmic Miracle: A Remarkably Luminous Galaxy at $z_{\rm spec}=14.44$ Confirmed with JWST}",
      journal = {The Open Journal of Astrophysics},
         year = 2026,
       volume = {9},
          doi = {10.33232/001c.156033},
archivePrefix = {arXiv},
       eprint = {2505.11263},
 primaryClass = {astro-ph.GA}
}

@ARTICLE{Bevins_2026,
       author = {{Bevins}, Harry T. J.},
        title = "{The Magnitude of the Dark Ages 21-cm Signal in the Context of Existing Early and Late Time Constraints on $\Lambda$CDM}",
      journal = {The Astrophysical Journal Letters},
         year = 2026,
       volume = {997},
       number = {2},
        pages = {L35},
          doi = {10.3847/2041-8213/ae356b},
archivePrefix = {arXiv},
       eprint = {2512.11568},
 primaryClass = {astro-ph.CO}
}

@ARTICLE{Hogan1979,
       author = {{Hogan}, C. J. and {Rees}, M. J.},
        title = "{Spectral appearance of non-uniform gas at high z}",
      journal = {Monthly Notices of the Royal Astronomical Society},
         year = 1979,
       volume = {188},
       number = {4},
        pages = {791-798},
          doi = {10.1093/mnras/188.4.791}
}

@ARTICLE{Scott1990,
       author = {{Scott}, Douglas and {Rees}, Martin J.},
        title = "{The 21-cm line at high redshift: a diagnostic for the origin of large-scale structure}",
      journal = {Monthly Notices of the Royal Astronomical Society},
         year = 1990,
       volume = {247},
       number = {3},
        pages = {510-516}
}

@ARTICLE{Madau1997,
       author = {{Madau}, Piero and {Meiksin}, Avery and {Rees}, Martin J.},
        title = "{21 Centimeter Tomography of the Intergalactic Medium at High Redshift}",
      journal = {\apj},
         year = 1997,
        month = feb,
       volume = {475},
       number = {2},
        pages = {429-444},
          doi = {10.1086/303549},
archivePrefix = {arXiv},
       eprint = {astro-ph/9608010},
 primaryClass = {astro-ph},
       adsurl = {https://ui.adsabs.harvard.edu/abs/1997ApJ...475..429M}
}

@ARTICLE{HERA,
       author = {{DeBoer}, David R. and {Parsons}, Aaron R. and {Aguirre}, James E. and {Alexander}, Paul and {Ali}, Zaki S. and {Beardsley}, Adam P. and {Bernardi}, Gianni and {Bowman}, Judd D. and {Bradley}, Richard F. and {Carilli}, Chris L. and {Cheng}, Carina and {de Lera Acedo}, Eloy and {Dillon}, Joshua S. and {Ewall-Wice}, Aaron and {Fadana}, Gcobisa and {Fagnoni}, Nicolas and {Fritz}, Randall and {Furlanetto}, Steve R. and {Glendenning}, Brian and {Greig}, Bradley and {Grobbelaar}, Jasper and {Hazelton}, Bryna J. and {Hewitt}, Jacqueline N. and {Hickish}, Jack and {Jacobs}, Daniel C. and {Julius}, Austin and {Kariseb}, MacCalvin and {Kohn}, Saul A. and {Lekalake}, Telalo and {Liu}, Adrian and {Loots}, Anita and {MacMahon}, David and {Malan}, Lourence and {Malgas}, Cresshim and {Maree}, Matthys and {Martinot}, Zachary and {Mathison}, Nathan and {Matsetela}, Eunice and {Mesinger}, Andrei and {Morales}, Miguel F. and {Neben}, Abraham R. and {Patra}, Nipanjana and {Pieterse}, Samantha and {Pober}, Jonathan C. and {Razavi-Ghods}, Nima and {Ringuette}, Jon and {Robnett}, James and {Rosie}, Kathryn and {Sell}, Raddwine and {Smith}, Craig and {Syce}, Angelo and {Tegmark}, Max and {Thyagarajan}, Nithyanandan and {Williams}, Peter K.~G. and {Zheng}, Haoxuan},
        title = "{Hydrogen Epoch of Reionization Array (HERA)}",
      journal = {\pasp},
         year = 2017,
        month = apr,
       volume = {129},
       number = {974},
        pages = {045001},
          doi = {10.1088/1538-3873/129/974/045001},
archivePrefix = {arXiv},
       eprint = {1606.07473},
 primaryClass = {astro-ph.IM},
       adsurl = {https://ui.adsabs.harvard.edu/abs/2017PASP..129d5001D}
}

@article{LOFAR,
	author = {van Haarlem, M. P. and others},
	title = {LOFAR: The LOw-Frequency ARray},
	DOI= "10.1051/0004-6361/201220873",
	url= "https://doi.org/10.1051/0004-6361/201220873",
	journal = {A&A},
	year = 2013,
	volume = 556,
	pages = "A2",
	month = "",
}

@ARTICLE{MWA,
       author = {{Tingay}, S.~J. and {Goeke}, R. and {Bowman}, J.~D. and {Emrich}, D. and {Ord}, S.~M. and {Mitchell}, D.~A. and {Morales}, M.~F. and {Booler}, T. and {Crosse}, B. and {Wayth}, R.~B. and {Lonsdale}, C.~J. and {Tremblay}, S. and {Pallot}, D. and {Colegate}, T. and {Wicenec}, A. and {Kudryavtseva}, N. and {Arcus}, W. and {Barnes}, D. and {Bernardi}, G. and {Briggs}, F. and {Burns}, S. and {Bunton}, J.~D. and {Cappallo}, R.~J. and {Corey}, B.~E. and {Deshpande}, A. and {Desouza}, L. and {Gaensler}, B.~M. and {Greenhill}, L.~J. and {Hall}, P.~J. and {Hazelton}, B.~J. and {Herne}, D. and {Hewitt}, J.~N. and {Johnston-Hollitt}, M. and {Kaplan}, D.~L. and {Kasper}, J.~C. and {Kincaid}, B.~B. and {Koenig}, R. and {Kratzenberg}, E. and {Lynch}, M.~J. and {Mckinley}, B. and {Mcwhirter}, S.~R. and {Morgan}, E. and {Oberoi}, D. and {Pathikulangara}, J. and {Prabu}, T. and {Remillard}, R.~A. and {Rogers}, A.~E.~E. and {Roshi}, A. and {Salah}, J.~E. and {Sault}, R.~J. and {Udaya-Shankar}, N. and {Schlagenhaufer}, F. and {Srivani}, K.~S. and {Stevens}, J. and {Subrahmanyan}, R. and {Waterson}, M. and {Webster}, R.~L. and {Whitney}, A.~R. and {Williams}, A. and {Williams}, C.~L. and {Wyithe}, J.~S.~B.},
        title = "{The Murchison Widefield Array: The Square Kilometre Array Precursor at Low Radio Frequencies}",
      journal = {\pasa},
         year = 2013,
        month = jan,
       volume = {30},
          eid = {e007},
        pages = {e007},
          doi = {10.1017/pasa.2012.007},
archivePrefix = {arXiv},
       eprint = {1206.6945},
 primaryClass = {astro-ph.IM},
       adsurl = {https://ui.adsabs.harvard.edu/abs/2013PASA...30....7T}
}

@INPROCEEDINGS{Koopmans2015,
       author = {{Koopmans}, L.~V.~E. and others},
        title = "{The Cosmic Dawn and Epoch of Reionisation with SKA}",
    booktitle = {Advancing Astrophysics with the Square Kilometre Array (AASKA14)},
         year = 2015,
        month = may,
          eid = {001},
        pages = {001},
          doi = {10.22323/1.215.0001},
archivePrefix = {arXiv},
       eprint = {1505.07568},
 primaryClass = {astro-ph.CO}
}

@ARTICLE{HERA2026,
       author = {{HERA Collaboration} and others},
        title = "{First Results from HERA Phase II}",
      journal = {\apj},
         year = 2026,
        month = feb,
       volume = {998},
       number = {1},
          eid = {33},
        pages = {33},
          doi = {10.3847/1538-4357/ae2d54},
archivePrefix = {arXiv},
       eprint = {2511.21289},
 primaryClass = {astro-ph.CO}
}

@ARTICLE{Mertens2025,
       author = {{Mertens}, F.~G. and others},
        title = "{Deeper multi-redshift upper limits on the epoch of reionisation 21 cm signal power spectrum from LOFAR between z = 8.3 and z = 10.1}",
      journal = {\aap},
         year = 2025,
        month = jun,
       volume = {698},
          eid = {A186},
        pages = {A186},
          doi = {10.1051/0004-6361/202554158},
archivePrefix = {arXiv},
       eprint = {2503.05576},
 primaryClass = {astro-ph.CO}
}

@ARTICLE{Trott2025,
       author = {{Trott}, C.~M. and others},
        title = "{Improved Limits on the 21 cm Signal at z = 6.5--7.0 with the Murchison Widefield Array Using Gaussian Information}",
      journal = {\apj},
         year = 2025,
        month = oct,
       volume = {991},
       number = {2},
          eid = {211},
        pages = {211},
          doi = {10.3847/1538-4357/adff80},
archivePrefix = {arXiv},
       eprint = {2508.04164},
 primaryClass = {astro-ph.CO}
}

@ARTICLE{HERA2023,
       author = {{HERA Collaboration} and others},
        title = "{Improved Constraints on the 21-cm EoR Power Spectrum and the X-Ray Heating of the IGM with HERA Phase I Observations}",
      journal = {\apj},
         year = 2023,
        month = mar,
       volume = {945},
       number = {2},
          eid = {124},
        pages = {124},
          doi = {10.3847/1538-4357/acaf50},
archivePrefix = {arXiv},
       eprint = {2210.04912},
 primaryClass = {astro-ph.CO}
}

@ARTICLE{Greig2021,
       author = {{Greig}, B. and {Mesinger}, A. and {Koopmans}, L.~V.~E. and {Ciardi}, B. and {Mellema}, G. and {Zaroubi}, S. and {Giri}, S.~K. and {Ghara}, R. and {Ghosh}, A. and {Iliev}, I.~T. and {Mertens}, F.~G. and {Mondal}, R. and {Offringa}, A.~R. and {Pandey}, V.~N.},
        title = "{Interpreting LOFAR 21-cm signal upper limits at $z \approx 9.1$ in the context of high-z galaxy and reionization observations}",
      journal = {\mnras},
         year = 2021,
        month = feb,
       volume = {501},
       number = {1},
        pages = {1-13},
          doi = {10.1093/mnras/staa3593},
archivePrefix = {arXiv},
       eprint = {2006.03203},
 primaryClass = {astro-ph.CO}
}

@ARTICLE{Bevins2024,
       author = {{Bevins}, H.~T.~J. and {Heimersheim}, S. and {Abril-Cabezas}, I. and {Fialkov}, A. and {de Lera Acedo}, E. and {Handley}, W. and {Singh}, S. and {Barkana}, R.},
        title = "{Joint analysis constraints on the physics of the first galaxies with low-frequency radio astronomy data}",
      journal = {\mnras},
         year = 2024,
        month = jan,
       volume = {527},
       number = {1},
        pages = {813-827},
          doi = {10.1093/mnras/stad3194},
archivePrefix = {arXiv},
       eprint = {2301.03298},
 primaryClass = {astro-ph.CO}
}

@ARTICLE{Pochinda2024,
       author = {{Pochinda}, S. and {Gessey-Jones}, T. and {Bevins}, H.~T.~J. and {Fialkov}, A. and {Heimersheim}, S. and {Abril-Cabezas}, I. and {de Lera Acedo}, E. and {Singh}, S. and {Sikder}, S. and {Barkana}, R.},
        title = "{Constraining the properties of Population III galaxies with multiwavelength observations}",
      journal = {\mnras},
         year = 2024,
        month = jun,
       volume = {531},
       number = {1},
        pages = {1113-1132},
          doi = {10.1093/mnras/stae1185},
archivePrefix = {arXiv},
       eprint = {2312.08095},
 primaryClass = {astro-ph.CO}
}

@ARTICLE{Dhandha2025,
       author = {{Dhandha}, J. and {Fialkov}, A. and {Gessey-Jones}, T. and {Bevins}, H.~T.~J. and {Tacchella}, S. and {Pochinda}, S. and {de Lera Acedo}, E. and {Singh}, S. and {Barkana}, R.},
        title = "{Exploiting synergies between JWST and cosmic 21-cm observations to uncover star formation in the early Universe}",
      journal = {\mnras},
         year = 2025,
        month = sep,
       volume = {542},
       number = {3},
        pages = {2292-2322},
          doi = {10.1093/mnras/staf1359},
archivePrefix = {arXiv},
       eprint = {2503.21687},
 primaryClass = {astro-ph.CO}
}

@ARTICLE{Sims2025EoR,
       author = {{Sims}, P.~H. and {Bevins}, H.~T.~J. and {Fialkov}, A. and {Anstey}, D. and {Handley}, W.~J. and {Heimersheim}, S. and {de Lera Acedo}, E. and {Mondal}, R. and {Barkana}, R.},
        title = "{Rapid and late cosmic reionization driven by massive galaxies: a joint analysis of constraints from 21-cm, Lyman line, and CMB data sets}",
      journal = {\mnras},
         year = 2025,
        month = dec,
       volume = {544},
       number = {4},
        pages = {3856-3882},
          doi = {10.1093/mnras/staf1864},
archivePrefix = {arXiv},
       eprint = {2504.09725},
 primaryClass = {astro-ph.CO}
}

@article{Bowman_2018,
   title={An absorption profile centred at 78 megahertz in the sky-averaged spectrum},
   volume={555},
   ISSN={1476-4687},
   url={http://dx.doi.org/10.1038/nature25792},
   DOI={10.1038/nature25792},
   number={7694},
   journal={Nature},
   publisher={Springer Science and Business Media LLC},
   author={Bowman, Judd D. and Rogers, Alan E. E. and Monsalve, Raul A. and Mozdzen, Thomas J. and Mahesh, Nivedita},
   year={2018},
   month=mar, pages={67–70} }

@article{Acedo_2022,
   title={The REACH radiometer for detecting the 21-cm hydrogen signal from redshift z ≈ 7.5–28},
   volume={6},
   ISSN={2397-3366},
   url={http://dx.doi.org/10.1038/s41550-022-01709-9},
   DOI={10.1038/s41550-022-01709-9},
   number={8},
   journal={Nature Astronomy},
   publisher={Springer Science and Business Media LLC},
   author={de Lera Acedo, E. and de Villiers, D. I. L. and Razavi-Ghods, N. and Handley, W. and Fialkov, A. and Magro, A. and Anstey, D. and Bevins, H. T. J. and Chiello, R. and Cumner, J. and Josaitis, A. T. and Roque, I. L. V. and Sims, P. H. and Scheutwinkel, K. H. and Alexander, P. and Bernardi, G. and Carey, S. and Cavillot, J. and Croukamp, W. and Ely, J. A. and Gessey-Jones, T. and Gueuning, Q. and Hills, R. and Kulkarni, G. and Maiolino, R. and Meerburg, P. D. and Mittal, S. and Pritchard, J. R. and Puchwein, E. and Saxena, A. and Shen, E. and Smirnov, O. and Spinelli, M. and Zarb-Adami, K.},
   year={2022},
   month=jul, pages={984–998} }

@ARTICLE{Singh_2022,
       author = {{Singh}, Saurabh and {Jishnu}, Nambissan T. and {Subrahmanyan}, Ravi and {Udaya Shankar}, N. and {Girish}, B.~S. and {Raghunathan}, A. and {Somashekar}, R. and {Srivani}, K.~S. and {Sathyanarayana Rao}, Mayuri},
        title = "{On the detection of a cosmic dawn signal in the radio background}",
      journal = {Nature Astronomy},
         year = 2022,
        month = feb,
       volume = {6},
        pages = {607-617},
          doi = {10.1038/s41550-022-01610-5},
archivePrefix = {arXiv},
       eprint = {2112.06778},
 primaryClass = {astro-ph.CO},
       adsurl = {https://ui.adsabs.harvard.edu/abs/2022NatAs...6..607S}
}

@article{Cohen2018,
    author = {Cohen, Aviad and Fialkov, Anastasia and Barkana, Rennan},
    title = {Charting the parameter space of the 21-cm power spectrum},
    journal = {Monthly Notices of the Royal Astronomical Society},
    volume = {478},
    number = {2},
    pages = {2193--2217},
    year = {2018},
    doi = {10.1093/mnras/sty1094},
}

@article{Sims_2019,
    author = {Sims, Peter H and Pober, Jonathan C},
    title = {Testing for calibration systematics in the EDGES low-band data using Bayesian model selection},
    journal = {Monthly Notices of the Royal Astronomical Society},
    volume = {492},
    number = {1},
    pages = {22--38},
    year = {2020},
    month = {feb},
    issn = {0035-8711},
    doi = {10.1093/mnras/stz3388},
    url = {https://doi.org/10.1093/mnras/stz3388},
    eprint = {1910.03165},
    archivePrefix = {arXiv},
    primaryClass = {astro-ph.CO},
}

@article{Sims2022BayesCal,
    author = {Sims, Peter H. and Pober, Jonathan C. and Sievers, Jonathan L.},
    title = {A Bayesian approach to high-fidelity interferometric calibration -- I. Mathematical formalism},
    journal = {Monthly Notices of the Royal Astronomical Society},
    volume = {517},
    number = {1},
    pages = {910--934},
    year = {2022},
    doi = {10.1093/mnras/stac1861},
    eprint = {2206.13554},
    archivePrefix = {arXiv},
    primaryClass = {astro-ph.IM}
}

@ARTICLE{Shaver_1999,
       author = {{Shaver}, P.~A. and {Windhorst}, R.~A. and {Madau}, P. and {de Bruyn}, A.~G.},
        title = "{Can the reionization epoch be detected as a global signature in the cosmic background?}",
      journal = {\aap},
         year = 1999,
        month = may,
       volume = {345},
       number = {2},
        pages = {380--390},
archivePrefix = {arXiv},
       eprint = {astro-ph/9901320},
 primaryClass = {astro-ph},
       adsurl = {https://ui.adsabs.harvard.edu/abs/1999A&A...345..380S}
}

@article{Santos_2005,
doi = {10.1086/429857},
url = {https://doi.org/10.1086/429857},
year = {2005},
month = {jun},
publisher = {},
volume = {625},
number = {2},
pages = {575--587},
author = {Santos, Mário G. and Cooray, Asantha and Knox, Lloyd},
title = {Multifrequency Analysis of 21 Centimeter Fluctuations from the Era of Reionization},
journal = {The Astrophysical Journal}
}

@article{Anstey_2021,
    author = {Anstey, Dominic and {de Lera Acedo}, Eloy and Handley, Will},
    title = {A general Bayesian framework for foreground modelling and chromaticity correction for global 21 cm experiments},
    journal = {Monthly Notices of the Royal Astronomical Society},
    volume = {506},
    number = {2},
    pages = {2041--2058},
    year = {2021},
    month = {06},
    issn = {0035-8711},
    doi = {10.1093/mnras/stab1765},
    url = {https://doi.org/10.1093/mnras/stab1765},
    eprint = {2010.09644},
    archivePrefix = {arXiv},
    primaryClass = {astro-ph.IM},
}

@misc{TuttBeam2026,
    author = {Tutt, Jacob L. and Anstey, Dominic J. and Cumner, John and Bevins, Harry T. J. and Cavillot, Jean and {de Lera Acedo}, Eloy},
    title = {Towards end-to-end Bayesian forward models in global 21-cm cosmology: surrogate modelling and marginalisation of beam uncertainty},
    year = {2026},
    eprint = {2608.18962},
    archivePrefix = {arXiv},
    primaryClass = {astro-ph.CO},
    doi = {10.48550/arXiv.2608.18962},
    url = {https://arxiv.org/abs/2608.18962},
}

@unpublished{TuttSim2Sci2026,
    author = {Tutt, Jacob L. and Bevins, Harry T. J. and Alvey, James and Cumner, John and Anstey, Dominic J. and Fialkov, Anastasia and {de Lera Acedo}, Eloy},
    title = {A Cross-Domain Simulator and Benchmark for Uncertainty Quantification in Global 21-cm Inference},
    year = {2026},
    note = {in prep.},
}

@ARTICLE{deOliveiraCosta2008,
       author = {{de Oliveira-Costa}, Ang{\'e}lica and {Tegmark}, Max and {Gaensler}, B.~M. and {Jonas}, Justin and {Landecker}, T.~L. and {Reich}, Patricia},
        title = "{A model of diffuse Galactic radio emission from 10 MHz to 100 GHz}",
      journal = {\mnras},
         year = 2008,
        month = jul,
       volume = {388},
       number = {1},
        pages = {247-260},
          doi = {10.1111/j.1365-2966.2008.13376.x},
archivePrefix = {arXiv},
       eprint = {0802.1525},
 primaryClass = {astro-ph},
       adsurl = {https://ui.adsabs.harvard.edu/abs/2008MNRAS.388..247D}
}

@ARTICLE{Franzen2019,
       author = {{Franzen}, T.~M.~O. and {Vernstrom}, T. and {Jackson}, C.~A. and {Hurley-Walker}, N. and {Ekers}, R.~D. and {Heald}, G. and {Seymour}, N. and {White}, S.~V.},
        title = "{Source counts and confusion at 72--231 MHz in the MWA GLEAM survey}",
      journal = {Publications of the Astronomical Society of Australia},
         year = 2019,
       volume = {36},
          eid = {e004},
        pages = {e004},
          doi = {10.1017/pasa.2018.52},
archivePrefix = {arXiv},
       eprint = {1812.00666},
 primaryClass = {astro-ph.IM}
}

@ARTICLE{HurleyWalker2017,
       author = {{Hurley-Walker}, N. and {Callingham}, J.~R. and {Hancock}, P.~J. and {Franzen}, T.~M.~O. and {Hindson}, L. and others},
        title = "{GaLactic and Extragalactic All-sky Murchison Widefield Array (GLEAM) survey -- I. A low-frequency extragalactic catalogue}",
      journal = {\mnras},
         year = 2017,
       volume = {464},
       number = {1},
        pages = {1146--1167},
          doi = {10.1093/mnras/stw2337},
archivePrefix = {arXiv},
       eprint = {1610.08318},
 primaryClass = {astro-ph.IM}
}

@ARTICLE{McKinley2015,
       author = {{McKinley}, B. and {Yang}, R. and {L{\'o}pez-Caniego}, M. and {Briggs}, F. and {Hurley-Walker}, N. and others},
        title = "{Modelling of the spectral energy distribution of Fornax A: leptonic and hadronic production of high-energy emission from the radio lobes}",
      journal = {\mnras},
         year = 2015,
       volume = {446},
       number = {4},
        pages = {3478--3491},
          doi = {10.1093/mnras/stu2310},
archivePrefix = {arXiv},
       eprint = {1411.1487},
 primaryClass = {astro-ph.HE}
}

@article{McKay2025,
  author = {McKay, Luke and Subrahmanyan, Ravi and Chippendale, Aaron P. and Bolli, Pietro and Kyriakou, Georgios and Dunning, Alex and Ekers, Ronald},
  title = {Precise measurement of the absolute sky brightness at 60--350 MHz},
  journal = {Nature Astronomy},
  year = {2026},
  volume = {10},
  number = {9},
  pages = {1398--1410},
  doi = {10.1038/s41550-026-02888-5},
  eprint = {2509.11846},
  archivePrefix = {arXiv},
  primaryClass = {astro-ph.CO}
}

@ARTICLE{Zheng2017,
       author = {{Zheng}, H. and {Tegmark}, M. and {Dillon}, J.~S. and {Kim}, D.~A. and {Liu}, A. and {Neben}, A.~R. and {Jonas}, J. and {Reich}, P. and {Reich}, W.},
        title = "{An improved model of diffuse Galactic radio emission from 10 MHz to 5 THz}",
      journal = {\mnras},
         year = 2017,
        month = jan,
       volume = {464},
       number = {3},
        pages = {3486--3497},
          doi = {10.1093/mnras/stw2525},
archivePrefix = {arXiv},
       eprint = {1605.04920},
 primaryClass = {astro-ph.CO}
}

@MISC{Price2016,
       author = {{Price}, D.~C.},
        title = "{PyGDSM: Python interface to Global Diffuse Sky Models}",
 howpublished = {Astrophysics Source Code Library, record ascl:1603.013},
         year = 2016,
        month = mar,
          eid = {ascl:1603.013},
        pages = {ascl:1603.013},
       adsurl = {https://ui.adsabs.harvard.edu/abs/2016ascl.soft03013P}
}

@article{Sims_2025,
   title={A general Bayesian model-validation framework based on null-test evidence ratios, with an example application to global 21-cm cosmology},
   volume={541},
   ISSN={1365-2966},
   url={http://dx.doi.org/10.1093/mnras/staf1109},
   DOI={10.1093/mnras/staf1109},
   number={3},
   journal={Monthly Notices of the Royal Astronomical Society},
   publisher={Oxford University Press (OUP)},
   author={Sims, Peter H and Bowman, Judd D and Murray, Steven G and Barrett, John P and Cappallo, Rigel C and Lonsdale, Colin J and Mahesh, Nivedita and Monsalve, Raul A and Rogers, Alan E E and Samson, Titu and Vydula, Akshatha K},
   year={2025},
   month=jul, pages={2262–2281} }

@article{polychord,
    author = {Handley, W. J. and Hobson, M. P. and Lasenby, A. N.},
    title = {polychord: next-generation nested sampling},
    journal = {Monthly Notices of the Royal Astronomical Society},
    volume = {453},
    number = {4},
    pages = {4384--4398},
    year = {2015},
    month = {09},
    issn = {0035-8711},
    doi = {10.1093/mnras/stv1911},
    url = {https://doi.org/10.1093/mnras/stv1911},
    eprint = {1506.00171},
    archivePrefix = {arXiv},
    primaryClass = {astro-ph.IM},
}

@article{Skilling_2006,
    author = "Skilling, John",
    title = "{Nested sampling for general Bayesian computation}",
    doi = "10.1214/06-BA127",
    journal = "Bayesian Analysis",
    volume = "1",
    number = "4",
    pages = "833--859",
    year = "2006"
}

@article{Feroz2009MultiNest,
    author = {Feroz, Farhan and Hobson, Michael P. and Bridges, Mike},
    title = {{MultiNest}: an efficient and robust Bayesian inference tool for cosmology and particle physics},
    journal = {Monthly Notices of the Royal Astronomical Society},
    year = {2009},
    volume = {398},
    number = {4},
    pages = {1601--1614},
    doi = {10.1111/j.1365-2966.2009.14548.x},
    eprint = {0809.3437},
    archivePrefix = {arXiv},
    primaryClass = {astro-ph}
}

@article{Kass_1995,
    author = "Kass, Robert E. and Raftery, Adrian E.",
    title = "{Bayes Factors}",
    doi = "10.1080/01621459.1995.10476572",
    journal = "J. Am. Statist. Assoc.",
    volume = "90",
    number = "430",
    pages = "773--795",
    year = "1995"
}

@ARTICLE{Duane_1987,
       author = {{Duane}, Simon and {Kennedy}, A.~D. and {Pendleton}, Brian J. and {Roweth}, Duncan},
        title = "{Hybrid Monte Carlo}",
      journal = {Physics Letters B},
         year = 1987,
        month = sep,
       volume = {195},
       number = {2},
        pages = {216-222},
          doi = {10.1016/0370-2693(87)91197-X},
       adsurl = {https://ui.adsabs.harvard.edu/abs/1987PhLB..195..216D}
}

@incollection{Neal2011,
    author = {Neal, Radford M.},
    title = {{MCMC} Using Hamiltonian Dynamics},
    booktitle = {Handbook of Markov Chain Monte Carlo},
    editor = {Brooks, Steve and Gelman, Andrew and Jones, Galin L. and Meng, Xiao-Li},
    publisher = {Chapman and Hall/CRC},
    address = {Boca Raton, FL},
    year = {2011},
    pages = {113--162},
    doi = {10.1201/b10905-6},
    url = {https://doi.org/10.1201/b10905-6}
}

@article{saxena_2024, title={Simulation-based inference of the sky-averaged 21-cm signal from CD-EoR with REACH}, volume={3}, ISSN={2752-8200}, url={https://doi.org/10.1093/rasti/rzae047}, DOI={10.1093/rasti/rzae047}, number={1}, journal={RAS Techniques and Instruments}, publisher={Oxford University Press (OUP)}, author={Saxena, Anchal and Meerburg, P. Daniel and Weniger, Christoph and {de Lera Acedo}, Eloy and Handley, Will}, year={2024}, month={Jan}, pages={724--736} }

@article{Charnock2018,
  author = {Charnock, Tom and Lavaux, Guilhem and Wandelt, Benjamin D.},
  title = {Automatic physical inference with information maximizing neural networks},
  journal = {Physical Review D},
  volume = {97},
  number = {8},
  pages = {083004},
  year = {2018},
  doi = {10.1103/PhysRevD.97.083004},
  eprint = {1802.03537},
  archivePrefix = {arXiv}
}

@article{Alsing2019,
  author = {Alsing, Justin and Wandelt, Benjamin},
  title = {Nuisance hardened data compression for fast likelihood-free inference},
  journal = {Monthly Notices of the Royal Astronomical Society},
  volume = {488},
  number = {4},
  pages = {5093--5103},
  year = {2019},
  doi = {10.1093/mnras/stz1900},
  eprint = {1903.01473},
  archivePrefix = {arXiv}
}

@article{Makinen2021,
  author = {Makinen, T. Lucas and Charnock, Tom and Alsing, Justin and Wandelt, Benjamin D.},
  title = {Lossless, scalable implicit likelihood inference for cosmological fields},
  journal = {Journal of Cosmology and Astroparticle Physics},
  volume = {2021},
  number = {11},
  pages = {049},
  year = {2021},
  doi = {10.1088/1475-7516/2021/11/049},
  eprint = {2107.07405},
  archivePrefix = {arXiv},
  primaryClass = {astro-ph.CO}
}

@misc{Lehman2024,
  author = {Lehman, Kai and Krippendorf, Sven and Weller, Jochen and Dolag, Klaus},
  title = {Learning Optimal and Interpretable Summary Statistics of Galaxy Catalogs with {SBI}},
  year = {2024},
  eprint = {2411.08957},
  archivePrefix = {arXiv},
  primaryClass = {astro-ph.CO}
}

@inproceedings{Miller2021,
  author = {Miller, Benjamin Kurt and Cole, Alex and Forr{\'e}, Patrick and Louppe, Gilles and Weniger, Christoph},
  title = {Truncated Marginal Neural Ratio Estimation},
  booktitle = {Advances in Neural Information Processing Systems},
  series = {Advances in Neural Information Processing Systems},
  editor = {Ranzato, M. and Beygelzimer, A. and Dauphin, Y. and Liang, P. S. and Wortman Vaughan, J.},
  volume = {34},
  pages = {129--143},
  publisher = {Curran Associates, Inc.},
  year = {2021},
  url = {https://proceedings.neurips.cc/paper_files/paper/2021/file/01632f7b7a127233fa1188bd6c2e42e1-Paper.pdf},
  eprint = {2107.01214},
  archivePrefix = {arXiv},
  primaryClass = {stat.ML}
}

@article{Alvey2023,
  author = {Alvey, James and Bhardwaj, Uddipta and Domcke, Valerie and Pieroni, Mauro and Weniger, Christoph},
  title = {Simulation-based inference for stochastic gravitational wave background data analysis},
  journal = {Physical Review D},
  volume = {109},
  number = {8},
  pages = {083008},
  year = {2024},
  doi = {10.1103/PhysRevD.109.083008},
  eprint = {2309.07954},
  archivePrefix = {arXiv},
  primaryClass = {gr-qc}
}

@article{Cranmer2020,
  author = {Cranmer, Kyle and Brehmer, Johann and Louppe, Gilles},
  title = {The frontier of simulation-based inference},
  journal = {Proceedings of the National Academy of Sciences},
  volume = {117},
  number = {48},
  pages = {30055--30062},
  year = {2020},
  doi = {10.1073/pnas.1912789117},
  eprint = {1911.01429},
  archivePrefix = {arXiv}
}

@inproceedings{Gloeckler2024,
  author = {Gloeckler, Manuel and Deistler, Michael and Weilbach, Christian Dietrich and Wood, Frank and Macke, Jakob H.},
  title = {All-in-one simulation-based inference},
  booktitle = {Proceedings of the 41st International Conference on Machine Learning},
  pages = {15735--15766},
  editor = {Salakhutdinov, Ruslan and Kolter, Zico and Heller, Katherine and Weller, Adrian and Oliver, Nuria and Scarlett, Jonathan and Berkenkamp, Felix},
  series = {Proceedings of Machine Learning Research},
  volume = {235},
  publisher = {PMLR},
  year = {2024},
  url = {https://proceedings.mlr.press/v235/gloeckler24a.html},
  eprint = {2404.09636},
  archivePrefix = {arXiv}
}

@article{Saxena_2023,
   title={Sky-averaged 21-cm signal extraction using multiple antennas with an SVD framework: the REACH case},
   volume={522},
   ISSN={1365-2966},
   url={http://dx.doi.org/10.1093/mnras/stad1047},
   DOI={10.1093/mnras/stad1047},
   number={1},
   journal={Monthly Notices of the Royal Astronomical Society},
   publisher={Oxford University Press (OUP)},
   author={Saxena, Anchal and Meerburg, P Daniel and de Lera Acedo, Eloy and Handley, Will and Koopmans, Léon V E},
   year={2023},
   month=Apr, pages={1022–1032} }

@article{MacKay_1992,
    author = {MacKay, David J. C.},
    title = {Bayesian Interpolation},
    journal = {Neural Computation},
    volume = {4},
    number = {3},
    pages = {415-447},
    year = {1992},
    month = {05},
    issn = {0899-7667},
    doi = {10.1162/neco.1992.4.3.415},
    url = {https://doi.org/10.1162/neco.1992.4.3.415},
}

@article{Liu2026GPR,
      title={Bayesian model comparison and validation with Gaussian Process Regression for interferometric 21-cm signal recovery},
      author={Liu, Yuchen and de Lera Acedo, Eloy and Sims, Peter H.},
      journal={Monthly Notices of the Royal Astronomical Society},
      volume={549},
      number={1},
      pages={stag878},
      year={2026},
      doi={10.1093/mnras/stag878},
      eprint={2511.10499},
      archivePrefix={arXiv},
      primaryClass={astro-ph.CO}
}

@article{Gessey_2024,
  title = {Fully Bayesian forecasts with evidence networks},
  author = {Gessey-Jones, T. and Handley, W. J.},
  journal = {Phys. Rev. D},
  volume = {109},
  issue = {12},
  pages = {123541},
  numpages = {8},
  year = {2024},
  month = {Jun},
  publisher = {American Physical Society},
  doi = {10.1103/PhysRevD.109.123541},
  url = {https://link.aps.org/doi/10.1103/PhysRevD.109.123541}
}

@article{Jeffrey_2024,
   title={Evidence Networks: simple losses for fast, amortized, neural Bayesian model comparison},
   volume={5},
   ISSN={2632-2153},
   url={http://dx.doi.org/10.1088/2632-2153/ad1a4d},
   DOI={10.1088/2632-2153/ad1a4d},
   number={1},
   journal={Machine Learning: Science and Technology},
   publisher={IOP Publishing},
   author={Jeffrey, Niall and Wandelt, Benjamin D},
   year={2024},
   month=jan, pages={015008} }

@article{kern_2025,
    author = {Kern, Nicholas},
    title = {A differentiable, end-to-end forward model for 21 cm cosmology: estimating the foreground, instrument, and signal joint posterior},
    journal = {Monthly Notices of the Royal Astronomical Society},
    volume = {541},
    number = {2},
    pages = {687-713},
    year = {2025},
    month = {06},
    issn = {0035-8711},
    doi = {10.1093/mnras/staf1007},
    url = {https://doi.org/10.1093/mnras/staf1007},
}

@article{Wilensky_2025,
    author = {Wilensky, Michael J and Bull, Philip and Fagnoni, Nicolas},
    title = {High dimensional beam inference II: inference of a perturbed HERA beam from simulated visibility data},
    journal = {RAS Techniques and Instruments},
    volume = {4},
    pages = {rzaf042},
    year = {2025},
    month = {09},
    issn = {2752-8200},
    doi = {10.1093/rasti/rzaf042},
    url = {https://doi.org/10.1093/rasti/rzaf042},
    eprint = {2506.20712},
    archivePrefix = {arXiv},
    primaryClass = {astro-ph.IM},
}

@article{Sims_2016,
   title={Contamination of the Epoch of Reionization power spectrum in the presence of foregrounds},
   volume={462},
   ISSN={1365-2966},
   url={http://dx.doi.org/10.1093/mnras/stw1768},
   DOI={10.1093/mnras/stw1768},
   number={3},
   journal={Monthly Notices of the Royal Astronomical Society},
   publisher={Oxford University Press (OUP)},
   author={Sims, Peter H. and Lentati, Lindley and Alexander, Paul and Carilli, Chris L.},
   year={2016},
   month=jul, pages={3069–3093} }

@article{Sims2024,
    doi = {10.21105/joss.06667},
    url = {https://doi.org/10.21105/joss.06667},
    year = {2024},
    publisher = {The Open Journal},
    volume = {9},
    number = {103},
    pages = {6667},
    author = {Sims, Peter H. and Burba, Jacob and Pober, Jonathan C.},
    title = {{BayesEoR}: Bayesian 21-cm Power Spectrum Estimation from Interferometric Visibilities},
    journal = {Journal of Open Source Software}
}

@ARTICLE{sims_2019a,
       author = {{Sims}, P.~H. and {Lentati}, L. and {Pober}, J.~C. and {Carilli}, C. and {Hobson}, M.~P. and {Alexander}, P. and {Sutter}, P.~M.},
        title = "{Bayesian power spectrum estimation at the Epoch of Reionization}",
      journal = {\mnras},
         year = 2019,
        month = apr,
       volume = {484},
       number = {3},
        pages = {4152-4166},
          doi = {10.1093/mnras/stz153},
       adsurl = {https://ui.adsabs.harvard.edu/abs/2019MNRAS.484.4152S}
}

@ARTICLE{sims_2019b,
       author = {{Sims}, Peter H. and {Pober}, Jonathan C.},
        title = "{Joint estimation of the Epoch of Reionization power spectrum and foregrounds}",
      journal = {\mnras},
         year = 2019,
        month = sep,
       volume = {488},
       number = {2},
        pages = {2904-2916},
          doi = {10.1093/mnras/stz1888},
archivePrefix = {arXiv},
       eprint = {1907.02608},
 primaryClass = {astro-ph.CO},
       adsurl = {https://ui.adsabs.harvard.edu/abs/2019MNRAS.488.2904S}
}

@ARTICLE{burba_2023,
       author = {{Burba}, Jacob and {Sims}, Peter H. and {Pober}, Jonathan C.},
        title = "{All-sky modelling requirements for Bayesian 21 cm power spectrum estimation with BAYESEOR}",
      journal = {\mnras},
         year = 2023,
        month = apr,
       volume = {520},
       number = {3},
        pages = {4443-4455},
          doi = {10.1093/mnras/stad401},
archivePrefix = {arXiv},
       eprint = {2302.04058},
 primaryClass = {astro-ph.IM},
       adsurl = {https://ui.adsabs.harvard.edu/abs/2023MNRAS.520.4443B}
}

@article{sims_2022b,
   title={A Bayesian approach to high fidelity interferometric calibration − II: demonstration with simulated data},
   volume={517},
   ISSN={1365-2966},
   url={http://dx.doi.org/10.1093/mnras/stac1749},
   DOI={10.1093/mnras/stac1749},
   number={1},
   journal={Monthly Notices of the Royal Astronomical Society},
   publisher={Oxford University Press (OUP)},
   author={Sims, Peter H and Pober, Jonathan C and Sievers, Jonathan L},
   year={2022},
   month=jul, pages={935–961} }

@article{Tauscher_2018a,
   title={Global 21 cm Signal Extraction from Foreground and Instrumental Effects. I. Pattern Recognition Framework for Separation Using Training Sets},
   volume={853},
   ISSN={1538-4357},
   url={http://dx.doi.org/10.3847/1538-4357/aaa41f},
   DOI={10.3847/1538-4357/aaa41f},
   number={2},
   journal={The Astrophysical Journal},
   publisher={American Astronomical Society},
   author={Tauscher, Keith and Rapetti, David and Burns, Jack O. and Switzer, Eric},
   year={2018},
   month=feb,
   pages={187},
   adsurl={https://ui.adsabs.harvard.edu/abs/2018ApJ...853..187T/abstract}
}

@article{Hibbard_2020,
   title={Modeling the Galactic Foreground and Beam Chromaticity for Global 21 cm Cosmology},
   volume={905},
   ISSN={1538-4357},
   url={http://dx.doi.org/10.3847/1538-4357/abc3c5},
   DOI={10.3847/1538-4357/abc3c5},
   number={2},
   journal={The Astrophysical Journal},
   publisher={American Astronomical Society},
   author={Hibbard, Joshua J. and Tauscher, Keith and Rapetti, David and Burns, Jack O.},
   year={2020},
   month=dec,
   pages={113},
   adsurl={https://ui.adsabs.harvard.edu/abs/2020ApJ...905..113H/abstract}
}

@article{Liu_2014a,
   title={Epoch of reionization window. I. Mathematical formalism},
   volume={90},
   number={2},
   journal={Physical Review D},
   publisher={American Physical Society},
   author={Liu, Adrian and Parsons, Aaron R. and Trott, Cathryn M.},
   year={2014},
   month=jul,
   pages={023018},
   doi={10.1103/PhysRevD.90.023018},
   url={https://doi.org/10.1103/PhysRevD.90.023018}
}

@article{Liu_2014b,
   title={Epoch of reionization window. II. Statistical methods for foreground wedge reduction},
   volume={90},
   number={2},
   journal={Physical Review D},
   publisher={American Physical Society},
   author={Liu, Adrian and Parsons, Aaron R. and Trott, Cathryn M.},
   year={2014},
   month=jul,
   pages={023019},
   doi={10.1103/PhysRevD.90.023019},
   url={https://doi.org/10.1103/PhysRevD.90.023019}
}

@article{Neben_2016,
   title={The Hydrogen Epoch of Reionization Array dish. I. Beam pattern measurements and science implications},
   volume={826},
   number={2},
   journal={The Astrophysical Journal},
   publisher={American Astronomical Society},
   author={Neben, Abraham R. and Bradley, Richard F. and Hewitt, Jacqueline N. and DeBoer, David R. and Parsons, Aaron R. and Aguirre, James E. and Ali, Zaki S. and others},
   year={2016},
   month=jul,
   pages={199},
   doi={10.3847/0004-637X/826/2/199},
   url={https://doi.org/10.3847/0004-637X/826/2/199}
}

@article{O_Hara_2024,
   title={Understanding spectral artefacts in {SKA-Low} 21-cm cosmology experiments: the impact of cable reflections},
   volume={533},
   number={3},
   journal={Monthly Notices of the Royal Astronomical Society},
   author={O'Hara, Oscar S. D. and Dulwich, Fred and de Lera Acedo, Eloy and Dhandha, Jiten and Gessey-Jones, Thomas and Anstey, Dominic and Fialkov, Anastasia},
   year={2024},
   pages={2876--2892},
   doi={10.1093/mnras/stae1952}
}

@article{Rath2025,
   title={Investigating mutual coupling in the Hydrogen Epoch of Reionization Array and mitigating its effects on the 21-cm power spectrum},
   volume={541},
   number={2},
   journal={Monthly Notices of the Royal Astronomical Society},
   author={Rath, E. and Pascua, R. and Josaitis, A. T. and others},
   year={2025},
   pages={1125--1144},
   doi={10.1093/mnras/staf1012}
}

@article{O_Hara_2025,
   title={Uncovering the effects of array mutual coupling in 21-cm experiments with the SKA-Low radio telescope},
   volume={538},
   number={1},
   journal={Monthly Notices of the Royal Astronomical Society},
   publisher={Oxford University Press},
   author={O'Hara, Oscar S. D. and Gueuning, Quentin and de Lera Acedo, Eloy and Dulwich, Fred and Cumner, John and Anstey, Dominic and Brown, Anthony and Fialkov, Anastasia and Dhandha, Jiten and Faulkner, Andrew and Liu, Yuchen},
   year={2025},
   month=feb,
   pages={31--48},
   doi={10.1093/mnras/staf264},
   url={https://doi.org/10.1093/mnras/staf264}
}

@inproceedings{nenufar,
   title={{NenuFAR}: Instrument description and science case},
   author={Zarka, Philippe and Tagger, Michel and Denis, L. and Girard, J. N. and Konovalenko, A. and others},
   booktitle={2015 International Conference on Antenna Theory and Techniques (ICATT)},
   address={Kharkiv, Ukraine},
   pages={1--6},
   publisher={IEEE},
   year={2015},
   month=apr,
   doi={10.1109/ICATT.2015.7136773},
   url={https://hal.science/hal-01196457},
   eprint={hal-01196457}
}

@article{Munshi2025NenuFAR,
   author={Munshi, S. and Mertens, F. G. and Chege, J. K. and Koopmans, L. V. E. and Offringa, A. R. and Semelin, B. and Barkana, R. and Dhandha, J. and Fialkov, A. and M{\'e}riot, R. and Sikder, S. and Bracco, A. and Brackenhoff, S. A. and Ceccotti, E. and Ghara, R. and Ghosh, S. and Hothi, I. and Mevius, M. and Ocvirk, P. and Shaw, A. K. and Yatawatta, S. and Zarka, P.},
   title={Improved upper limits on the 21-cm signal power spectrum at $z = 17.0$ and $z = 20.3$ from an optimal field observed with {NenuFAR}},
   journal={Monthly Notices of the Royal Astronomical Society},
   volume={542},
   number={4},
   pages={2785--2807},
   year={2025},
   doi={10.1093/mnras/staf1386},
   eprint={2507.10533},
   archivePrefix={arXiv},
   primaryClass={astro-ph.CO}
}

@article{wilensky_2024,
      title={High-dimensional Inference of Radio Interferometer Beam Patterns I: Parametric Model of the {HERA} Beams},
      author={Wilensky, Michael J. and Burba, Jacob and Bull, Philip and Garsden, Hugh and Glasscock, Katrine A. and Fagnoni, Nicolas and de Lera Acedo, Eloy and DeBoer, David R. and Razavi-Ghods, Nima},
      journal={RAS Techniques and Instruments},
      volume={3},
      number={1},
      pages={400--414},
      year={2024},
      doi={10.1093/rasti/rzae029},
}

@article{sims_2023,
    author = {Sims, Peter H and Bowman, Judd D and Murray, Steven G and Barrett, John P and Cappallo, Rigel C and Lonsdale, Colin J and Mahesh, Nivedita and Monsalve, Raul A and Rogers, Alan E E and Samson, Titu and Vydula, Akshatha K},
    title = {A Bayesian approach to modelling spectrometer data chromaticity corrected using beam factors – II. Model priors and posterior odds},
    journal = {Monthly Notices of the Royal Astronomical Society},
    volume = {544},
    number = {2},
    pages = {2340-2364},
    year = {2025},
    month = {12},
    issn = {0035-8711},
    doi = {10.1093/mnras/staf1767},
    url = {https://doi.org/10.1093/mnras/staf1767},
    eprint = {https://academic.oup.com/mnras/article-pdf/544/2/2340/64711504/staf1767.pdf},
}

@article{Tutt_2026,
   title={Optimizing foreground modelling for global 21-cm cosmology with GPU-accelerated nested sampling},
   volume={550},
   ISSN={1365-2966},
   url={http://dx.doi.org/10.1093/mnras/stag1101},
   DOI={10.1093/mnras/stag1101},
   number={1},
   pages={stag1101},
   eid={stag1101},
   journal={Monthly Notices of the Royal Astronomical Society},
   publisher={Oxford University Press (OUP)},
   author={Tutt, Jacob L and Sims, Peter H and Pattison, Joe H N and Anstey, Dominic J and Leeney, Samuel A K and de Lera Acedo, Eloy},
   year={2026},
   month=June,
   eprint={2603.13196},
   archivePrefix={arXiv},
   primaryClass={astro-ph.IM} }

@article{Robins_2026,
  author = {Robins, Daniel and Anstey, Dominic and Bevins, Harry and {de Lera Acedo}, Eloy and Irfan, Melis O.},
  title = {Synchrotron and free--free mapping with simulated {REACH} observations between 50 and 170 MHz},
  journal = {Monthly Notices of the Royal Astronomical Society},
  year = {2026},
  volume = {552},
  number = {4},
  pages = {stag1804},
  doi = {10.1093/mnras/stag1804},
  url = {https://doi.org/10.1093/mnras/stag1804},
  eprint = {2607.00299},
  archivePrefix = {arXiv},
  primaryClass = {astro-ph.CO}
}

@article{Bull_2025,
   title={RHINO: a large horn antenna for detecting the 21 cm global signal},
   volume={4},
   pages={rzaf046},
   ISSN={2752-8200},
   url={https://doi.org/10.1093/rasti/rzaf046},
   DOI={10.1093/rasti/rzaf046},
   journal={RAS Techniques and Instruments},
   publisher={Oxford University Press (OUP)},
   author={Bull, Philip and El-Makadema, Ahmed and Garsden, Hugh and Edgley, John and Roddis, Neil and Chluba, Jens and Conselice, Christopher J and Dutta, Sohini and Glasscock, Katrine A and Nasirudin, Ainulnabilah and Norris, Jordan and Wilensky, Michael J and Ye, Isabelle and Zhang, Zheng},
   year={2025} }

@misc{Bye2026,
   title={The Electromagnetically Isolated Global Signal Estimation Platform (EIGSEP)},
   author={Bye, Christian H. and DeBoer, David R. and Dexter, Matt and Ewall-Wice, Aaron and Fahs, Adam and Karthik, Pranav and Kaur, Komal and Khalichi, Bahram and Liu, Wei and Monsalve, Raul A. and Parsons, Aaron R. and Parsons, Reid and Rodriguez, Richard R. and Saeed, Richard J. and Tolley, Charlie G. and Vazquez, Dominic and Wright, Dirk},
   year={2026},
   eprint={2602.02661},
   archivePrefix={arXiv},
   primaryClass={astro-ph.IM},
   url={https://arxiv.org/abs/2602.02661}
}

@misc{Wiersema_2026,
  author = {Tutt, Jacob and Wiersema, Roeland},
  title = {{JAXMg}: A multi-{GPU} linear solver in {JAX}},
  year = {2026},
  eprint = {2601.14466},
  archivePrefix = {arXiv},
  primaryClass = {cs.DC},
  doi = {10.48550/arXiv.2601.14466},
  url = {https://arxiv.org/abs/2601.14466}
}

@misc{lovick_2026,
      title={Automatic Laplace Collapsed Sampling: Scalable Marginalisation of Latent Parameters via Automatic Differentiation}, 
      author={Toby Lovick and David Yallup and Will Handley},
      year={2026},
      eprint={2603.26644},
      archivePrefix={arXiv},
      primaryClass={cs.LG},
      url={https://arxiv.org/abs/2603.26644}, 
}

@misc{leeney_2026,
      title={Conditional Neural Bayes Ratio Estimation for Experimental Design Optimisation}, 
      author={S. A. K. Leeney and T. Gessey-Jones and W. J. Handley and E. de Lera Acedo and H. T. J. Bevins and J. L. Tutt},
      year={2026},
      eprint={2603.26489},
      archivePrefix={arXiv},
      primaryClass={astro-ph.IM},
      url={https://arxiv.org/abs/2603.26489}, 
}

@inproceedings{Isamabrd_2024,
      title={Isambard-{AI}: a leadership-class supercomputer optimised specifically for Artificial Intelligence},
      author={McIntosh-Smith, Simon and Alam, Sadaf R. and Woods, Christopher J.},
      booktitle={CUG 2024 Proceedings},
      pages={44--54},
      year={2024},
      eprint={2410.11199},
      archivePrefix={arXiv},
      primaryClass={cs.DC},
      url={https://cug.org/proceedings/cug2024_proceedings/includes/files/pap130s2-file1.pdf}
}

@article{LiuShaw2020,
   author={Liu, Adrian and Shaw, J. Richard},
   title={Data Analysis for Precision 21 cm Cosmology},
   journal={Publications of the Astronomical Society of the Pacific},
   volume={132},
   number={1012},
   pages={062001},
   year={2020},
   doi={10.1088/1538-3873/ab5bfd}
}

@article{Morales2012,
   author={Morales, Miguel F. and Hazelton, Bryna and Sullivan, Ian and Beardsley, Adam},
   title={Four Fundamental Foreground Power Spectrum Shapes for 21 cm Cosmology Observations},
   journal={The Astrophysical Journal},
   volume={752},
   number={2},
   pages={137},
   year={2012},
   doi={10.1088/0004-637X/752/2/137}
}

@article{Shaw2014,
   author={Shaw, J. Richard and Sigurdson, Kris and Pen, Ue-Li and Stebbins, Albert and Sitwell, Michael},
   title={All-Sky Interferometry with Spherical Harmonic Transit Telescopes},
   journal={The Astrophysical Journal},
   volume={781},
   number={2},
   pages={57},
   year={2014},
   doi={10.1088/0004-637X/781/2/57}
}

@article{Parsons2012,
   author={Parsons, Aaron R. and Pober, Jonathan C. and Aguirre, James E. and Carilli, Chris L. and Jacobs, Daniel C. and Moore, David F.},
   title={A Per-baseline, Delay-spectrum Technique for Accessing the 21 cm Cosmic Reionization Signature},
   journal={The Astrophysical Journal},
   volume={756},
   number={2},
   pages={165},
   year={2012},
   doi={10.1088/0004-637X/756/2/165}
}

@article{Pober2014,
   author={Pober, Jonathan C. and Liu, Adrian and Dillon, Joshua S. and Aguirre, James E. and Bowman, Judd D. and Bradley, Richard F. and Carilli, Chris L. and DeBoer, David R. and Hewitt, Jacqueline N. and Jacobs, Daniel C. and McQuinn, Matthew and Morales, Miguel F. and Parsons, Aaron R. and Tegmark, Max and Werthimer, Dan J.},
   title={What Next-Generation 21 cm Power Spectrum Measurements Can Teach Us About the Epoch of Reionization},
   journal={The Astrophysical Journal},
   volume={782},
   number={2},
   pages={66},
   year={2014},
   doi={10.1088/0004-637X/782/2/66}
}

@article{Thyagarajan2015,
   author={Thyagarajan, Nithyanandan and Jacobs, Daniel C. and Bowman, Judd D. and Barry, N. and Beardsley, Adam P. and Bernardi, Gianni and Briggs, Frank and others},
   title={Foregrounds in Wide-field Redshifted 21 cm Power Spectra},
   journal={The Astrophysical Journal},
   volume={804},
   number={1},
   pages={14},
   year={2015},
   doi={10.1088/0004-637X/804/1/14}
}

@article{Datta2010,
   author={Datta, Abhirup and Bowman, Judd D. and Carilli, Chris L.},
   title={Bright Source Subtraction Requirements for Redshifted 21 cm Measurements},
   journal={The Astrophysical Journal},
   volume={724},
   number={1},
   pages={526--538},
   year={2010},
   doi={10.1088/0004-637X/724/1/526}
}

@article{Chapman2016,
   author={Chapman, Emma and Zaroubi, Saleem and Abdalla, Filipe B. and Dulwich, Fred and Jeli{\'c}, Vibor and Mort, Benjamin},
   title={The effect of foreground mitigation strategy on {EoR} window recovery},
   journal={Monthly Notices of the Royal Astronomical Society},
   volume={458},
   number={3},
   pages={2928--2939},
   year={2016},
   doi={10.1093/mnras/stw161}
}

@article{Kern2019,
   author={Kern, Nicholas S. and Parsons, Aaron R. and Dillon, Joshua S. and Lanman, Adam E. and Fagnoni, Nicolas and de Lera Acedo, Eloy},
   title={Mitigating Internal Instrument Coupling for 21 cm Cosmology. I. Temporal and Spectral Modeling in Simulations},
   journal={The Astrophysical Journal},
   volume={884},
   number={2},
   pages={105},
   year={2019},
   doi={10.3847/1538-4357/ab3e73}
}

@article{Murphy2024,
   author={Murphy, Geoff G. and Bull, Philip and Santos, Mario G. and others},
   title={Bayesian estimation of cross-coupling and reflection systematics in 21cm array visibility data},
   journal={Monthly Notices of the Royal Astronomical Society},
   volume={534},
   number={3},
   pages={2653--2673},
   year={2024},
   doi={10.1093/mnras/stae2242}
}

@article{Kennedy2023,
   author={Kennedy, Fraser and Bull, Philip and Wilensky, Michael J. and Burba, Jacob and Choudhuri, Samir},
   title={Statistical Recovery of 21 cm Visibilities and Their Power Spectra with Gaussian-constrained Realizations and Gibbs Sampling},
   journal={The Astrophysical Journal Supplement Series},
   volume={266},
   number={2},
   pages={23},
   year={2023},
   doi={10.3847/1538-4365/acc324},
   eprint={2211.05088},
   archivePrefix={arXiv},
   primaryClass={astro-ph.CO}
}

@article{Glasscock2024,
   author={Glasscock, Katrine A. and Bull, Philip and Burba, Jacob and Garsden, Hugh and Wilensky, Michael J.},
   title={Statistical estimation of full-sky radio maps from 21 cm array visibility data using Gaussian constrained realizations},
   journal={RAS Techniques and Instruments},
   volume={3},
   number={1},
   pages={607--624},
   year={2024},
   doi={10.1093/rasti/rzae041}
}

@article{Dutta2026,
  author = {Dutta, Sohini and Bull, Philip and Burba, Jacob and Wilensky, Michael J. and Zhang, Zheng and Nasirudin, Ainulnabilah},
  title = {Bayesian power spectrum estimation with modelling of systematic effects in delay-fringe rate space},
  journal = {RAS Techniques and Instruments},
  volume = {5},
  pages = {rzag074},
  year = {2026},
  doi = {10.1093/rasti/rzag074},
  eprint = {2604.26885},
  archivePrefix = {arXiv},
  primaryClass = {astro-ph.CO},
  url = {https://doi.org/10.1093/rasti/rzag074}
}

@article{Liu2009Foreground,
   author={Liu, Adrian and Tegmark, Max and Bowman, Judd D. and Hewitt, Jacqueline N. and Zaldarriaga, Matias},
   title={An improved method for 21-cm foreground removal},
   journal={Monthly Notices of the Royal Astronomical Society},
   volume={398},
   number={1},
   pages={401--406},
   year={2009},
   doi={10.1111/j.1365-2966.2009.15156.x}
}

@article{Mertens2018,
   author={Mertens, F. G. and Ghosh, A. and Koopmans, L. V. E.},
   title={Statistical 21-cm signal separation via Gaussian Process Regression analysis},
   journal={Monthly Notices of the Royal Astronomical Society},
   volume={478},
   number={3},
   pages={3640--3652},
   year={2018},
   doi={10.1093/mnras/sty1207}
}

@article{KernLiu2021,
   author={Kern, Nicholas S. and Liu, Adrian},
   title={Gaussian process foreground subtraction and power spectrum estimation for 21 cm cosmology},
   journal={Monthly Notices of the Royal Astronomical Society},
   volume={501},
   number={1},
   pages={1463--1480},
   year={2021},
   doi={10.1093/mnras/staa3736}
}

@article{Acharya2024ML,
   author={Acharya, Anshuman and Mertens, Florent and Ciardi, Benedetta and Ghara, Raghunath and Koopmans, L. V. E. and Giri, Sambit K. and Hothi, Ian and Ma, Qing-Bo and Mellema, Garrelt and Munshi, Satyapan},
   title={21-cm signal from the Epoch of Reionization: a machine learning upgrade to foreground removal with Gaussian process regression},
   journal={Monthly Notices of the Royal Astronomical Society},
   volume={527},
   number={3},
   pages={7835--7846},
   year={2024},
   doi={10.1093/mnras/stad3701}
}

@article{KingmaWelling2019VAE,
   author={Kingma, Diederik P. and Welling, Max},
   title={An Introduction to Variational Autoencoders},
   journal={Foundations and Trends in Machine Learning},
   volume={12},
   number={4},
   pages={307--392},
   year={2019},
   doi={10.1561/2200000056},
   eprint={1906.02691},
   archivePrefix={arXiv},
   primaryClass={cs.LG}
}

@article{Burba2024,
   author={Burba, Jacob and Bull, Philip and Wilensky, Michael J. and Kennedy, Fraser and Garsden, Hugh and Glasscock, Katrine A.},
   title={Sensitivity of Bayesian 21 cm power spectrum estimation to foreground model errors},
   journal={Monthly Notices of the Royal Astronomical Society},
   volume={535},
   number={1},
   pages={793--806},
   year={2024},
   doi={10.1093/mnras/stae2334}
}

@article{Stark2025,
  author = {Stark, Daniel P. and Topping, Michael W. and Endsley, Ryan and Tang, Mengtao},
  title = {Observations of the first galaxies in the Era of {JWST}},
  journal = {Encyclopedia of Astrophysics},
  publisher = {Elsevier},
  year = {2026},
  pages = {453--499},
  isbn = {9780443214400},
  doi = {10.1016/B978-0-443-21439-4.00128-0},
  url = {https://doi.org/10.1016/B978-0-443-21439-4.00128-0},
  eprint = {2501.17078},
  archivePrefix = {arXiv},
  primaryClass = {astro-ph.GA}
}

@article{CarozziWoan2009,
    author = {Carozzi, T. D. and Woan, G.},
    title = {A generalized measurement equation and van Cittert--Zernike theorem for wide-field radio astronomical interferometry},
    journal = {Monthly Notices of the Royal Astronomical Society},
    volume = {395},
    number = {3},
    pages = {1558--1568},
    year = {2009},
    doi = {10.1111/j.1365-2966.2009.14642.x},
    eprint = {0812.0141},
    archivePrefix = {arXiv},
    primaryClass = {astro-ph.IM}
}

@article{vanCittert1934,
    author = {van Cittert, P. H.},
    title = {Die wahrscheinliche Schwingungsverteilung in einer von einer Lichtquelle direkt oder mittels einer Linse beleuchteten Ebene},
    journal = {Physica},
    volume = {1},
    number = {1--6},
    pages = {201--210},
    year = {1934},
    doi = {10.1016/S0031-8914(34)90026-4}
}

@article{Zernike1938,
    author = {Zernike, F.},
    title = {The concept of degree of coherence and its application to optical problems},
    journal = {Physica},
    volume = {5},
    number = {8},
    pages = {785--795},
    year = {1938},
    doi = {10.1016/S0031-8914(38)80203-2}
}

@article{pyuvsim,
  author    = {Lanman, Adam E. and Hazelton, Bryna J. and Jacobs, Daniel C. and Kolopanis, Matthew J. and Pober, Jonathan C. and Aguirre, James E. and Thyagarajan, Nithyanandan},
  title     = {pyuvsim: A comprehensive simulation package for radio interferometers in python},
  journal   = {Journal of Open Source Software},
  year      = {2019},
  volume    = {4},
  number    = {37},
  pages     = {1234},
  doi       = {10.21105/joss.01234}
}

@article{Lanman2020,
  author    = {Lanman, Adam E. and Pober, Jonathan C. and Kern, Nicholas S. and de Lera Acedo, Eloy and DeBoer, David R. and Fagnoni, Nicolas},
  title     = {Quantifying {EoR} delay spectrum contamination from diffuse radio emission},
  journal   = {Monthly Notices of the Royal Astronomical Society},
  year      = {2020},
  volume    = {494},
  number    = {3},
  pages     = {3712--3727},
  doi       = {10.1093/mnras/staa987}
}

@book{RybickiLightman1979,
  author    = {Rybicki, George B. and Lightman, Alan P.},
  title     = {Radiative Processes in Astrophysics},
  publisher = {Wiley-Interscience},
  address   = {New York},
  year      = {1979}
}

@article{Karhunen1947,
  author  = {Karhunen, Kari},
  title   = {{\"U}ber lineare Methoden in der Wahrscheinlichkeitsrechnung},
  journal = {Annales Academiae Scientiarum Fennicae. Series A I. Mathematica-Physica},
  number  = {37},
  pages   = {1--79},
  year    = {1947}
}

@article{Loeve1945,
  author  = {Lo{\`e}ve, Michel},
  title   = {Analyse harmonique g{\'e}n{\'e}rale d'une fonction al{\'e}atoire},
  journal = {Comptes Rendus de l'Acad{\'e}mie des Sciences},
  volume  = {220},
  pages   = {380--382},
  year    = {1945}
}

@article{Tegmark1997KL,
  author        = {Tegmark, Max and Taylor, Andy N. and Heavens, Alan F.},
  title         = {Karhunen--Lo{\`e}ve Eigenvalue Problems in Cosmology: How Should We Tackle Large Data Sets?},
  journal       = {The Astrophysical Journal},
  volume        = {480},
  number        = {1},
  pages         = {22--35},
  year          = {1997},
  doi           = {10.1086/303939},
  eprint        = {astro-ph/9603021},
  archivePrefix = {arXiv}
}

@article{Mozdzen2017,
  author        = {Mozdzen, Thomas J. and Bowman, Judd D. and Monsalve, Raul A. and Rogers, Alan E. E.},
  title         = {Improved Measurement of the Spectral Index of the Diffuse Radio Background Between 90 and 190 MHz},
  journal       = {Monthly Notices of the Royal Astronomical Society},
  volume        = {464},
  number        = {4},
  pages         = {4995--5002},
  year          = {2017},
  doi           = {10.1093/mnras/stw2696},
  eprint        = {1609.08705},
  archivePrefix = {arXiv}
}

@article{Lane2014,
  author        = {Lane, W. M. and Cotton, W. D. and van Velzen, S. and Clarke, T. E. and Kassim, N. E. and Helmboldt, J. F. and Lazio, T. J. W. and Cohen, A. S.},
  title         = {The Very Large Array Low-frequency Sky Survey Redux ({VLSSr})},
  journal       = {Monthly Notices of the Royal Astronomical Society},
  volume        = {440},
  number        = {1},
  pages         = {327--338},
  year          = {2014},
  doi           = {10.1093/mnras/stu256},
  eprint        = {1404.0694},
  archivePrefix = {arXiv}
}

@article{Luger2017,
  author        = {Luger, Rodrigo and Foreman-Mackey, Daniel and Hogg, David W.},
  title         = {Linear Models for Systematics and Nuisances},
  journal       = {Research Notes of the American Astronomical Society},
  volume        = {1},
  number        = {1},
  pages         = {7},
  year          = {2017},
  doi           = {10.3847/2515-5172/aa96b5},
  eprint        = {1710.11136},
  archivePrefix = {arXiv},
  primaryClass  = {astro-ph.IM}
}

@article{Greengard2022,
  author        = {Greengard, Philip and Gelman, Andrew and Vehtari, Aki},
  title         = {A fast regression via {SVD} and marginalization},
  journal       = {Computational Statistics},
  volume        = {37},
  number        = {2},
  pages         = {701--720},
  year          = {2022},
  doi           = {10.1007/s00180-021-01135-x},
  eprint        = {2011.04829},
  archivePrefix = {arXiv},
  primaryClass  = {stat.CO}
}

@article{Spantini2015,
  author        = {Spantini, Alessio and Solonen, Antti and Cui, Tiangang and Martin, James and Tenorio, Luis and Marzouk, Youssef M.},
  title         = {Optimal Low-Rank Approximations of Bayesian Linear Inverse Problems},
  journal       = {SIAM Journal on Scientific Computing},
  volume        = {37},
  number        = {6},
  pages         = {A2451--A2487},
  year          = {2015},
  doi           = {10.1137/140977308},
  eprint        = {1407.3463},
  archivePrefix = {arXiv},
  primaryClass  = {math.NA}
}

@article{Kittiwisit2025,
  author        = {Kittiwisit, Piyanat and Murray, Steven G. and Garsden, Hugh and others},
  title         = {{matvis}: a matrix-based visibility simulator for fast forward modelling of many-element 21 cm arrays},
  journal       = {RAS Techniques and Instruments},
  volume        = {4},
  pages         = {rzaf001},
  year          = {2025},
  doi           = {10.1093/rasti/rzaf001}
}

@article{Zhou2018,
  author        = {Zhou, Qingping and Liu, Wenqing and Li, Jinglai and Marzouk, Youssef M.},
  title         = {An Approximate Empirical Bayesian Method for Large-Scale Linear-{Gaussian} Inverse Problems},
  journal       = {Inverse Problems},
  volume        = {34},
  number        = {9},
  pages         = {095001},
  year          = {2018},
  doi           = {10.1088/1361-6420/aac287},
  eprint        = {1705.07646},
  archivePrefix = {arXiv},
  primaryClass  = {math.NA}
}

@article{Bhardwaj2023,
  author = {Bhardwaj, Uddipta and Alvey, James and Miller, Benjamin Kurt and Nissanke, Samaya and Weniger, Christoph},
  title = {Peregrine: Sequential simulation-based inference for gravitational wave signals},
  journal = {arXiv e-prints},
  year = {2023},
  eprint = {2304.02035},
  archivePrefix = {arXiv}
}

@article{AnauMontel2024,
  author = {{Anau Montel}, Noemi and Alvey, James and Weniger, Christoph},
  title = {Tests for model misspecification in simulation-based inference: from local distortions to global model checks},
  journal = {arXiv e-prints},
  year = {2024},
  eprint = {2412.15100},
  archivePrefix = {arXiv}
}

@ARTICLE{Pober2016,
       author = {{Pober}, J.~C. and others},
        title = "{The Importance of Wide-field Foreground Removal for 21 cm Cosmology: A Demonstration with Early MWA Epoch of Reionization Observations}",
      journal = {\apj},
         year = 2016,
       volume = {819},
       number = {1},
          eid = {8},
        pages = {8},
          doi = {10.3847/0004-637X/819/1/8},
}
}

\label{lastpage}
\end{document}